\documentclass{aa}  

\usepackage{graphicx}
\usepackage{array}
\usepackage{txfonts}
\usepackage{hyperref}
\usepackage{color}
\usepackage{placeins}
\usepackage{multicol}
\newcommand{\glycinn}{\texttt{GlycINN}}
\newcommand{\Zlwr}{\ensuremath{Z_\mathrm{lw,r}}}
\newcommand{\agelwr}{\ensuremath{\mathit{age}_\mathrm{lw,r}}}
\newcommand{\ageX}{\ensuremath{\mathit{age}_{10}}}
\newcommand{\ageXXV}{\ensuremath{\mathit{age}_{25}}}
\newcommand{\ageL}{\ensuremath{\mathit{age}_{50}}}
\newcommand{\ageLXXV}{\ensuremath{\mathit{age}_{75}}}
\newcommand{\ageXC}{\ensuremath{\mathit{age}_{90}}}
\newcommand{\dagen}{\ensuremath{\Delta \mathit{age}_{n}}}
\newcommand{\HdHg}{\ensuremath{\mathrm{H\delta}_\mathrm{A}\,+\,\mathrm{H\gamma}_\mathrm{A}}}
\newcommand{\MgtwoFe}{\ensuremath{[\mathrm{Mg}_{2}\mathrm{Fe}]}}
\newcommand{\Dfourthn}{\ensuremath{\mathrm{D4000}_{\mathrm{n}}}}
\newcommand{\CaHK}{\ion{Ca}{ii}~H\&K}
\newcommand{\NaD}{\ion{Na}{i}~D}

\begin{document}

   \title{\glycinn: Stellar Population Inference from Optical Spectra with Conditional Invertible Neural Networks}

\titlerunning{\glycinn\ Stellar Population Inference}

   % \subtitle{Conditional Invertible Neural Networks for Stellar Population Parameter and Uncertainty Estimation}

   \author{N.~Candebat
          \inst{\ref{arcetri}, \ref{ita}}
          \and
          S.~Zibetti\inst{\ref{arcetri}}
          \and
          G.~G. Sacco\inst{\ref{arcetri}}
          \and 
          F.~Belfiore \inst{\ref{arcetri}}
          \and
           E.~Rossi \inst{\ref{arcetri}}
          }

   \institute{INAF -- Arcetri Astrophysical Observatory, Largo E. Fermi 5, I-50125, Florence, Italy\label{arcetri}\\
              \email{nils.candebat@inaf.it}
               \and
               Zentrum für Astronomie der Universität Heidelberg, Institut für Theoretische Astrophysik, Albert-Ueberle-Str. 2, 69120 Heidelberg,\label{ita}}

   \date{Received \today}

% \abstract{}{}{}{}{} 
% 5 {} token are mandatory
 \abstract  
{Understanding the stellar populations of galaxies is crucial for tracing their evolution. With upcoming large spectroscopic surveys poised to generate a deluge of data, fast and accurate inference methods are increasingly necessary.}
{We aim to develop and validate \glycinn, a novel conditional Invertible Neural Network (cINN) trained via Simulation-Based Inference, to rapidly infer stellar population parameters and their associated uncertainties from SDSS-like galaxy spectra.}
{\glycinn\ was trained on synthetic SDSS-like spectra with a perturbation strategy designed to ensure robust performance across a wide range of signal-to-noise ratios (S/N). We inferred light-weighted age and metallicity, mass-weighted age, age-normalised SFH duration, optical dust attenuation, and mass-to-light ratio. Neural network interpretability was explored using saliency maps, and performance was benchmarked against traditional Bayesian methods and alternative inference approaches based on spectral indices and photometry.}
{By leveraging the full spectral information, \glycinn\ achieves parameter recovery performance competitive with traditional Bayesian methods while processing spectra at significantly faster rates. At S/N\,=\,20, average stellar age and metallicity, optical dust attenuation, and mass-to-light ratio are recovered with r.m.s. errors of less than 0.17 dex overall. Recovery errors typically scale as $\sim(\mathrm{S/N})^{-0.21}$, indicating that the main limiting factor at high S/N is physical degeneracy in stellar population spectra rather than observational noise. A more detailed characterisation of the star formation history, as provided by its age-normalised duration, proves more challenging and is only feasible in long duration regimes. Saliency maps confirm that the network utilises spectral features distributed across the entire optical range, assigning greater weight to features long known to carry crucial information, such as the Lick indices. Uncertainty estimates, derived from latent space sampling and Monte Carlo resampling, are generally consistent with the a-posteriori error distribution. Direct comparison demonstrates that exploiting the full spectrum enables significantly more accurate estimates than approaches based on spectral indices or photometry alone, provided that stellar population models are reliable across the entire spectral range.}
{cINNs represent a powerful tool for processing massive spectroscopic datasets from future surveys, offering both speed and robust uncertainty quantification. However, even the relatively low level of complexity in our models reveals important degeneracies that the optical spectrum fails to resolve. This calls for exploring complementary multi-wavelength information within machine learning frameworks to further lift these degeneracies.}

   \maketitle
%-------------------------------------------------------------------

\section{Introduction}

Galaxies act as cosmic time capsules, encoding their evolutionary history within their constituent stellar populations. This ‘fossil record’ contains crucial information about the physical processes driving galaxy assembly, such as star formation, chemical enrichment cycles, and quenching mechanisms over time. Consequently, precise measurements of the stellar population properties in galaxies (including stellar age, metallicity and mass-to-light ratios) are of the utmost importance to understand galaxy formation and evolution and to constrain the models that aim at reproducing such an evolution in a cosmological framework.

Stellar population properties of galaxies can be inferred by modelling their optical spectra. The observed spectrum is constructed as the integral of the stellar emission over the star formation and chemical enrichment history of the system, modified further by dust attenuation and potential contributions from active galactic nuclei (AGN) and emission lines from ionised gas \citep[see e.g.][]{tinsley_1980,conroy_2013}. The spectral inversion problem consists in deriving the `weights' (i.e. the mass formed) of the constituent simple stellar populations (SSP) of different ages and metallicities from the observed spectrum. Despite this problem being plagued by substantial degeneracy (see, e.g.,\citealt{2006ocvirk,zibetti2024}), a number of methods have been developed to reconstruct the star-formation histories (SFH) and chemical enrichment histories (CEH) of galaxies via spectral inversion, either parametrically or non-parametrically, using both frequentist and Bayesian statistical approaches \citep[e.g.][]{2006ocvirk,Tojeiro+2007,STARLIGHT,2017wilkinson,carnall+2018,2021johnson,Cappellari2023}.

The statistical moments of the SFH and CEH distributions, such as mean stellar age and metallicity, are by construction less prone to degeneracies and modelling assumptions, and thus more robust and consistent across studies. In fact, a general 
consensus exists on the scaling relations linking galaxy stellar mass with mean age and metallicity, whereby more massive galaxies are older and more metal-rich \citep[e.g.][]{Gallazzi2005,Panter+2008,Trussler:2020aa}.

Inferring these properties requires extensive forward modelling to explore a physically degenerate parameter space, where multiple combinations of physical parameters can produce indistinguishable observational signatures. 
This is typically addressed by generating grids or libraries of composite stellar populations (CSPs) and sampling the posterior PDF (in a Bayesian framework) or maximising the likelihood (in a frequentist one). When applied to large spectroscopic datasets of tens to hundreds of thousands of spectra, this becomes computationally prohibitive: e.g., \cite{Leja2019} reported 1.5 million CPU-hours to fit $6\times10^{4}$ galaxies with 14 parameters.

Building on \cite{Kauffmann2003}, \cite{Gallazzi2005} introduced a Bayesian method, which derives 
marginalised posterior PDFs from a pre-computed model library, avoiding on-the-fly model generation \cite[see also][Bayesian Stellar population Analysis, \texttt{BaStA}]{zibetti2017,mattolini+2025}. 
Rather than fitting the full spectrum, \texttt{BaStA} uses absorption indices \citep[e.g.][]{Worthey1994,WortheyOttaviani1997,Trager1998} complemented by 
broad-band fluxes, compressing the spectral information into a much lower dimensionality and enabling fast, statistically rigorous Bayesian marginalisation. The trade-off is that this compression limits the information available for inference, which recent advances in SPS models are making it increasingly possible to exploit more fully.

At the same time, a new generation of spectrographs is starting to deliver datasets of tens to hundreds of thousands deep, high-S/N spectra of galaxies suitable for stellar population analysis across cosmic time. WEAVE \citep{WEAVE} with the survey WEAVE-StePS ($>20,000$ galaxies at $z\sim 0.55$, \citealt{Iovino+2023}); 4MOST \citep{deJong2014}, with the WAVES \citep{4MOST-WAVES} and the 4MOST-StePS \citep{4MOST-StePS} surveys; the Subaru Prime Focus Spectrograph \citep[PFS]{Tamura2022}; the Multi-Object Optical and Near-infrared Spectrograph \citep[MOONS]{Cirasuolo2020, Maiolino2020}; the proposed Wide-field Spectroscopic Telescope \citep[WST]{WST-whitepaper}. Analysing in greater detail such a large amount of spectroscopic data calls for the development of more efficient algorithms. Machine learning is an obvious avenue to explore to this goal.

The astronomical community is increasingly exploring the capabilities of Artificial Neural Networks and machine learning techniques, which have become a significant component of astrophysical research (see review by \citealt{huertas-lanusse2023}). In spectroscopic applications, these methods have demonstrated superior performance compared to classical approaches in various inverse modelling tasks. These include spectroscopic redshift determination using Convolutional Neural Networks (CNNs; \citealt{Stivaktakis2018}), stellar population parameter estimation in galaxies \citep{wang2024}, emission-line region classification \citep{Bracci2025}, and parameter measurements with robust uncertainty quantification using Normalising Flows and Bayesian Neural Networks for applications such as SFH reconstruction \citep{navarro2024}. Recent advances have also made substantial progress in neural network interpretability and decision-making processes \citep{ginolfi2025}. 

In particular, simulation-based inference (SBI) methods have gained traction in the community to address complex parameter estimation problems where traditional likelihood-based approaches are computationally prohibitive or analytically intractable, but forward simulations using a generative model are feasible. SBI involves replacing the expensive likelihood estimation with learned approximations derived from a precomputed set of simulated data \citep{2020Cranmer}.

SBI addresses three fundamental challenges in astrophysics, justifying the development of specialised libraries such as \texttt{ltu-ili} \citep{ltu-ili}. First, unlike point-estimates neural network, SBI allows for the full computation of PDFs enabling accurate uncertainty quantification.
\cite{navarro2024}, for example, demonstrated the use of SBI to quantify uncertainties in SFH reconstruction. Second, astrophysics suffers from inherent parameter degeneracies, where multiple distinct parameter combinations can produce nearly identical observable signatures, making traditional parameter estimation challenging. As demonstrated in \cite{kang2022}, SBI methods can address the degenerate problem of H II region parameter estimation. Finally, the continuously growing volume and complexity of astronomical observations present high-dimensionality challenges. Machine learning-enhanced SBI methods excel at handling such data by learning to extract relevant features from the data, therefore lowering the computation cost \citep{haldemann_2023}.

In this work we focus on the challenge of applying SBI techniques to build an effective tool to estimate the stellar population parameters from intermediate-resolution, moderate-S/N galaxy spectra, similar to those produced by the Sloan Digital Sky Survey \citep[SDSS;][]{York2000, strauss_etal02} and by upcoming extragalactic surveys. We leverage an updated version of the CSP model library created by \cite{zibetti2017}. This library is used to train an SBI framework (specifically a conditional invertible neural network) designed for the determination of stellar population parameters from spectroscopic data. We compare the performance obtained when only absorption indices and photometry are fed to the neural network, in order to assess the relative merit of fitting the entire optical wavelength range. Finally, we benchmark against 
`classical' Bayesian inference  using the Bayesian stellar population analysis (BaStA) tool \citep{Gallazzi2005,zibetti2017,mattolini+2025}.

The paper is structured as follows. Section \ref{sec:section_2} outlines the construction of our synthetic dataset and defines the stellar population parameters computed for inference. Section \ref{sec:section_3} introduces the architecture of the neural network employed in this study. In Section \ref{sec:section_4}, we present the main inference results, discuss their astrophysical implications, and provide a detailed analysis of uncertainties and feature importance. In that section we also evaluate our network's performance by comparing it against other neural networks and the classic Bayesian methods utilising spectral indices. Finally, Section \ref{sec:section_5} summarises our key findings.

\section{Dataset}\label{sec:section_2}
\subsection{A library of mock SDSS-like galaxy spectra}
\label{sec:mock_sdss}
The dataset used in this study is based on an updated version of the spectral library presented by \citet[see also \citealt{mattolini+2025} for more details]{zibetti2017}, which consists of 500,000 synthetic CSP spectra, devised in such a way as to cover the complexity of galaxy stellar populations as observed in SDSS. The spectra were generated by convolving with different SFHs and CEHs the SSP models produced by the 2019 version of the \cite{bruzual_and_charlot} stellar population synthesis code, which assumes PARSEC evolutionary tracks \citep{parsec}, a \cite{chabrier_padova} initial mass function and uses the empirical MILES stellar library \citep{sanchez-blazquez_MILES}.

The SFH is defined by a two-component model: a secular continuous component described by a \cite{sandage1986} function (effectively a delayed Gaussian), supplemented by up to six instantaneous bursts of varying ages and intensities. To ensure realistic modelling, the spectra incorporate variable metallicity evolution (modelled as a leaking-box model for the continuous component plus a randomisation for the bursts) and dust attenuation (implemented through a two-component model accounting for both diffuse interstellar medium and birth-cloud effects, following \citealt{charlot2000}). 

\begin{figure*}[!ht]
    \centering
    \resizebox{\linewidth}{!}{\includegraphics[angle=0]{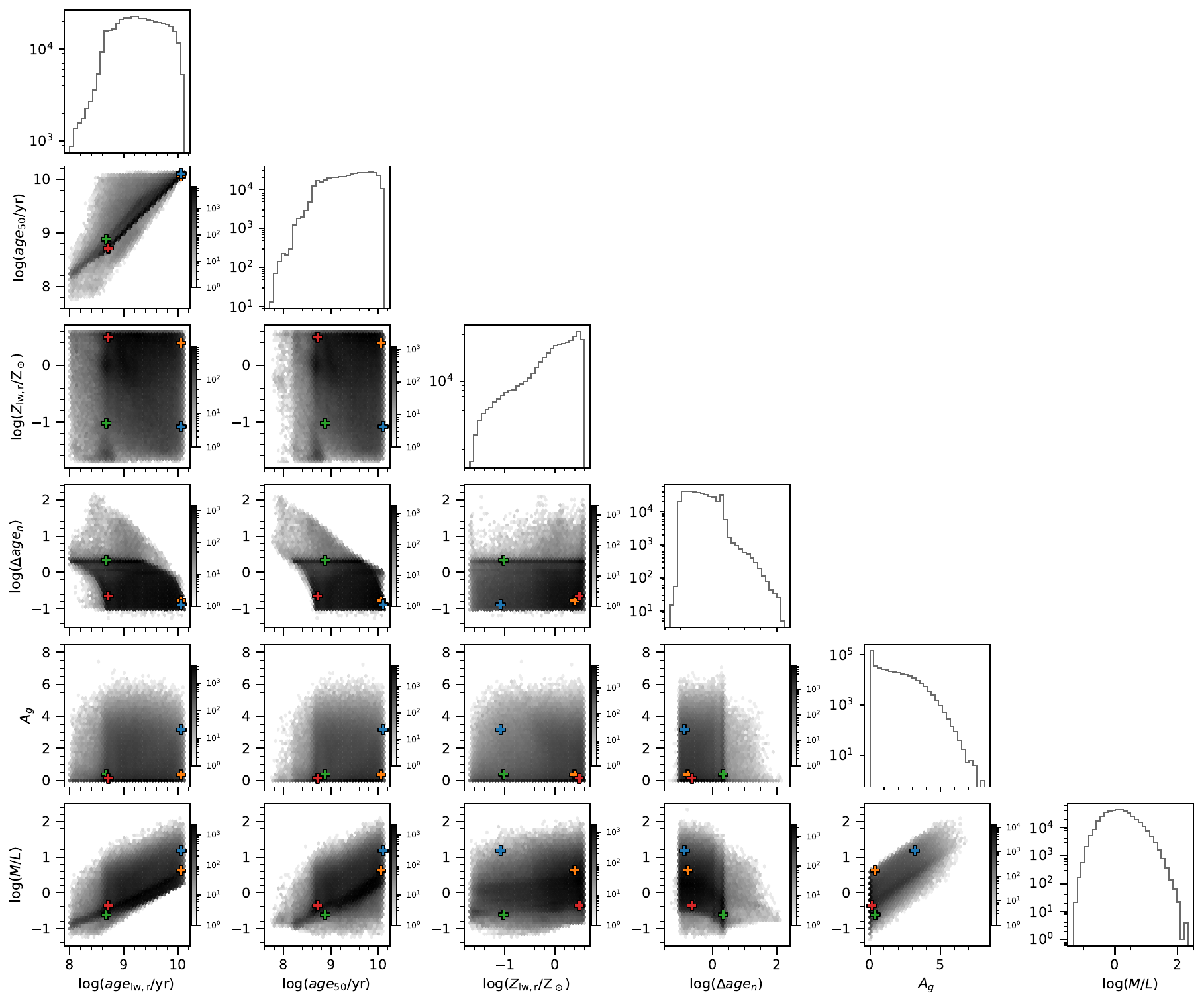}}
    \caption{Intrinsic multi-dimensional distribution of the stellar population parameters for the 417,074 simulated galaxies used in this study. This corner plot visualises the prior parameter space from which our cINN learns. The parameters shown are light-weighted age (log(\agelwr) [dex]), light-weighted metallicity (log(\Zlwr/$\mathrm{Z_{\odot}}$) [dex]), dust attenuation in the g-band ($\mathrm{A_{g}}$ [mag]), age where 50\% of masses is created (\ageL [dex]), delta age (\dagen [dex]), and mass-to-light ratio ($M/L$ [dex]).}
    \label{fig:corner_plot}
\end{figure*}

 The parameters that generate the models are drawn randomly according to the priors described in \citet[appendix A]{mattolini+2025} and illustrated in Fig.\ref{fig:corner_plot}. In particular, the look-back time that marks the beginning of the SFH $t_\mathrm{form,lb}$ (corresponding to the age of the oldest SSP component) can vary between 500 Myr and 20 Gyr, while the time-scale of the secular component (i.e. the time elapsed between the onset of the star formation and its peak) can vary between 1/20 and 2 times $t_\mathrm{form,lb}$. The minimum and maximum metallicity values vary between 1/50 and 4 times the solar value, and a parameter $\alpha$\ is introduced to allow for different rates of chemical enrichment. Finally, 25\% of the models are dust free, while the remaining 75\% have a variable optical depth between 0 and 6.

The library is not meant to reproduce the observed statistical distribution of galaxies, but to provide a comprehensive coverage of the physically possible parameter space. In particular, the parameters that describe the SFH, the CEH and the dust attenuation are uncorrelated with each other, and so are the integral properties such as mean ages, metallicities and effective dust attenuation. While in real galaxies these properties are strongly correlated, the correlations are avoided in the model library, so to exclude spurious `cross-talking' between inferences of different quantities and not to bias the physical inferences to reproduce these relations.

From each model we output astrophysical observables consisting of photometric and spectroscopic data. The spectra have a resolution of $R \simeq 2000$, roughly corresponding to that of SDSS, over the wavelength range $3699$--$7500\,\textrm{\AA}$, sampled on a grid of 4431 spectral channels (pixels). 
Spectra are randomly broadened with a velocity dispersion $\sigma_v \in [0, 350]~\mathrm{km\,s^{-1}}$.

\subsection{Dataset pre-processing}\label{subsec:data_preproc}

To simulate a realistic dataset,
two distinct noise models were applied.
First, Gaussian noise was added to each spectrum to represent observational random noise. Its amplitude was scaled to achieve specific S/N ratios (5, 10, 20, 25, 35, 50, 100), which cover typical spectroscopic survey conditions. For training, a subset of these S/N values -- (5, 25, 35, 100) -- was employed. This four-point S/N training strategy was empirically optimised to enhance the network's generalisation and maximise performance across all noise levels (see Sec. \ref{subsec:trainig_strategy}).

Second, to simulate systematic flux calibration errors, each spectrum was multiplied by a fifth-order Chebyshev polynomial, inducing smooth variations at approximately  3\% level relative to the signal. This dual modification strategy ensures that both the random (photon noise) and systematic (flux calibration) uncertainties inherent in spectroscopic observations are realistically accounted for, providing a robust testbed for the neural network inference capabilities.

Following the data processing described above, each error-perturbed spectrum is normalised. This is achieved by estimating its pseudocontinuum using a rolling 80th-percentile filter with a 150~\AA\ window. The processed flux is then divided by this pseudocontinuum to obtain a rectified, continuum-normalised spectrum, which serves as the primary input for our neural network.
In this way we remove the information about the spectral shape, while retaining only the high-frequency features. 
On the other hand, as the flux scale and the spectral shape are essential to estimate $M/L$ and dust attenuation, we extract the flux density in the five SDSS bands and include them in the dataset. Like in \cite{zibetti2024}, this is done for two reasons. First, spectrophotometric calibrations are often much more uncertain than broadband photometric calibrations. Second, the spectral rectification avoids putting too much weight into the spectral shape with respect to fine absorption features, which affect only a fraction of the spectral channels yet are more reliably modelled by SPS codes. Uncertainties of 0.05 magnitudes in the $u$ and $z$ bands and 0.03 magnitudes in $g$, $r$, and $i$ bands are assigned, which are representative of typical calibration uncertainties in the SDSS photometry. The magnitudes of the models are perturbed accordingly, assuming Gaussian deviates.

In our standard analysis we disregard the spectral regions corresponding to the Na~{\sc i} D doublet (5890, 5896~\AA) and Ca~{\sc ii} H\&K doublet (3933, 3968~\AA) because they are typically poorly modelled and hard to match with observations. In fact, the Ca doublet suffers from inherent limitations in the modelling of stellar atmospheres, hindering the accurate reproduction of its line strengths given the input abundances. The Na doublet is frequently affected by absorption from the intervening foreground interstellar medium (ISM).

Additionally, on each model spectrum we measure the strength of a set of stellar absorption indices that are part of the Lick indices system \citep{1984Burstein, Trager1998}. In particular, we use three strongly age-sensitive indices (\Dfourthn\ and the Balmer $\mathrm{H\beta}$ and \HdHg), and two Mg-Fe composite indices ($\mathrm{[MgFe]^\prime}$ and \MgtwoFe), which are mainly sensitive to the total metallicity and show very little dependence on the $\alpha/\mathrm{Fe}$ abundance ratios. We refer the reader to \cite{Gallazzi2005} and references therein for the index definitions and a justification of such a choice. 
Noise-perturbed indices for a subsample of 12,500 models will be used in this work for two primary purposes: first, to explore the performance of models that rely solely on spectral indices and photometry, providing a solid baseline for the full spectrum fitting approach. Second, to directly compare the performance of our SBI network with the classical Bayesian inference method implemented in \texttt{BaStA}, which we adopt as our reference standard. Perturbed spectral indices are obtained by adding to the original index value a Gaussian offset, whose $\sigma$ is derived from standard error propagation applied to a noise spectrum with independent, uncorrelated pixels set by the target SNR. The specific index perturbation methodology is detailed in \cite{zibetti2024}. 

\subsection{Stellar population parameter space}

As already discussed in the introduction, inferring the full, time-resolved star formation history ($\mathrm{SFR}(t)$) of galaxies from integrated-light observations is inherently challenging due to degeneracies and observational limitations. Thus, it is more practical and robust to characterise the galaxy SFH through the determination of a more restricted, yet informative, set of integral parameters. This involves treating $\mathrm{SFR}(t)$ as a distribution in the mathematical sense. For a quantity $X(t)$ defined as a function of time $t$ along the SFH, we can compute its light-weighted mean value $X_{lw}$, as follows:
\begin{equation}
    X_{lw} = \frac{\int_{t=0}^{t_{\text{form}}} X(t) \mathit{SFR}(t) \mathcal{L}(t) \,dt}{\int_{t=0}^{t_{\text{form}}} \mathit{SFR}(t) \mathcal{L}(t) \,dt}.
    \label{eq:agelw}
\end{equation}
Here, $\mathit{SFR}(t)$ represents the star formation rate at the cosmic time $t$, $t_{\text{form}}$ is the time elapsed since formation, and $\mathcal{L}(t)$ denotes the luminosity per stellar mass unit of a simple stellar population (SSP) of age $t_\text{form}-t$.

In this study, we specifically consider two fundamental mean stellar quantities: the light-weighted mean age and the light-weighted mean metallicity.
The light-weighted mean age, \agelwr,  is
defined by replacing $X(t)$ with $\mathit{age}(t)\equiv t_\text{form}-t$ in Equation~\ref{eq:agelw}. The subscript $r$ refers to the fact that the light in the SDSS $r$ band is considered for the weighing. Similarly, the light-weighted mean metallicity \Zlwr\ is defined by replacing $X(t)$ with the metallicity of the stars formed at time $t$, $Z(t)$, in Equation~\ref{eq:agelw}.
This weighing metric is particularly sensitive to the most recent part of the SFH, as a consequence of the specific luminosity per stellar mass (i.e. the inverse of the mass-to-light ratio) being higher for younger stellar populations. Hence, with respect to mass-weighted means, the light-weighted means are biased towards the more recent star formation. On the other hand, light-weighted mean quantities are less dependent on the assumptions affecting the low-luminosity, low-mass stars (e.g., early SFH, IMF), which are very hard to constrain observationally.

Furthermore, we consider other integral parameters that describe the SFH timescales, the dust attenuation and the stellar mass-to-light ratio. In summary, the neural network is designed to recover the following key physical parameters:
\begin{itemize}
\item $r$-band-light-weighted mean age (\agelwr)
\item $r$-band-light-weighted mean metallicity (\Zlwr);
\item effective dust attenuation parameter in g-band: $\mathrm{A_g}\equiv g_\mathrm{observed}-g_\mathrm{emitted}$ (in magnitudes -- in order to ease the comparison with other quantities measured in logarithm, we convert $\mathrm{A}_g$ in dex, by dividing the value in mag by 2.5);
\item Star-formation history half-age marker, \ageL, representing the age corresponding to the time by which 50\%\,of the total stellar mass was formed;
\item the relative time extension of the SFH: $\dagen = \frac{\ageX - \ageXC}{\ageL}$, where \ageX\ and \ageXC\ are defined in a similar way as \ageL, but considering 10\% and 90\% of the mass, respectively.
\item the stellar mass-to-light ratio in the SDSS-$i$ band (in solar units) 
\end{itemize}

A second neural network is also discussed in appendix \ref{app:age}, that is specifically trained to recover several star-formation history markers (\ageX, \ageXXV, \ageL, \ageLXXV, \ageXC) together with \agelwr\ and \Zlwr.

\section{The \glycinn\ neural network}\label{sec:section_3}
In this section we introduce \glycinn, the \textbf{G}alaxy \textbf{L}atent \textbf{Y}ielding \textbf{C}onditional \textbf{I}nvertible \textbf{N}eural \textbf{N}etwork, a novel SBI architecture based on cINN developed for the robust inference of galaxy properties. We built two variations of this architecture: \glycinn, which takes a continuum-normalised spectrum plus photometry as input, and \glycinn\texttt{\_idx}, which takes spectral absorption indices plus photometry as input.

\subsection{A brief overview on cINN}
cINNs were introduced by \cite{ardizzone2019} as an innovative solution to address the inverse problems in machine learning. While traditional inverse problems in science often involve determining hidden system parameters from measurements, they frequently face challenges like non-uniqueness of solutions and instability. 

%cINNs tackle these challenges through an architecture that creates bijective mappings between input parameters and a latent space while being conditioned on observational data. The key innovations of cINNs include their ability to efficiently compute both forward and inverse transformations. 
cINNs tackle these challenges through an architecture that creates a bijective, analytically invertible mapping between the physical parameters and a fixed Gaussian latent space, conditioned on observational data. This places cINNs within the family of explicit normalising flows, allowing the network to be trained by directly maximising an exact posterior density via the change-of-variables formula. Importantly, this Gaussian only serves as the latent reference distribution; the effective prior on the physical parameters is instead fixed by their sampling distribution in the training set.

Moreover, cINNs can handle situations where input and output spaces have different dimensionality, such as deriving a few physical parameters from high-dimensional spectra, because the observational data is fed as conditional input. 

This places cINNs as a competitive and widely used solution to inverse problems(\citep[e.g.,][]{eisert, walter, ksoll},), whereas Variational AutoEncoders (VAE) and diffusion models only optimise a lower bound on the likelihood \citep{rezende2016,ho2020}. Similarly, cINNs draw posterior samples via a single, non-iterative inverse pass conditioned on observational inputs, whereas diffusion models require many sequential denoising steps per sample, which becomes computationally expensive at the scale of large surveys.

The cINN architecture comprises two interconnected networks: an invertible network and a conditioning network. At the core of the cINN lies the invertible network, which implements a series of invertible transformations using GLOW blocks \citep{kingma2018} mapping input stellar population parameters to a latent space of equal dimensionality. The latent space is constrained to follow a multidimensional Gaussian distribution. This latent space serves as an information reservoir, encoding the full diversity of variations in the galaxy parameters and ensuring complete reversibility of the network operations. The conditioning network, on the other hand, processes the input spectra, performing dimensionality reduction to extract meaningful features that serve as input for the cINN.

During the training phase, the network takes as input both stellar population (SP) parameters and their corresponding spectral observables (e.g., spectral fluxes and photometry) simultaneously. The bijective architecture of the cINN ensures that while learning the forward transformation (from SP parameters to latent space), the network inherently learns its inverse (from latent space to SP parameters). 
A key advantage of this architecture is its inherent ability to handle parameter degeneracies. During the inference phase, we can sample the latent space multiple times and therefore reconstruct the full posterior distribution of stellar population parameters for any given (conditioning) input spectrum. The resulting uncertainties in the inferred parameters, termed `internal uncertainties', reflect both the intrinsic degeneracies of the inverse problem, and the network's learning capability (as further discussed in Sec. \ref{sec:uncertainty}).

\subsection{The \glycinn\ neural network architecture}

\begin{figure*}
    \centering
    \resizebox{\linewidth}{!}{\includegraphics[angle=0]{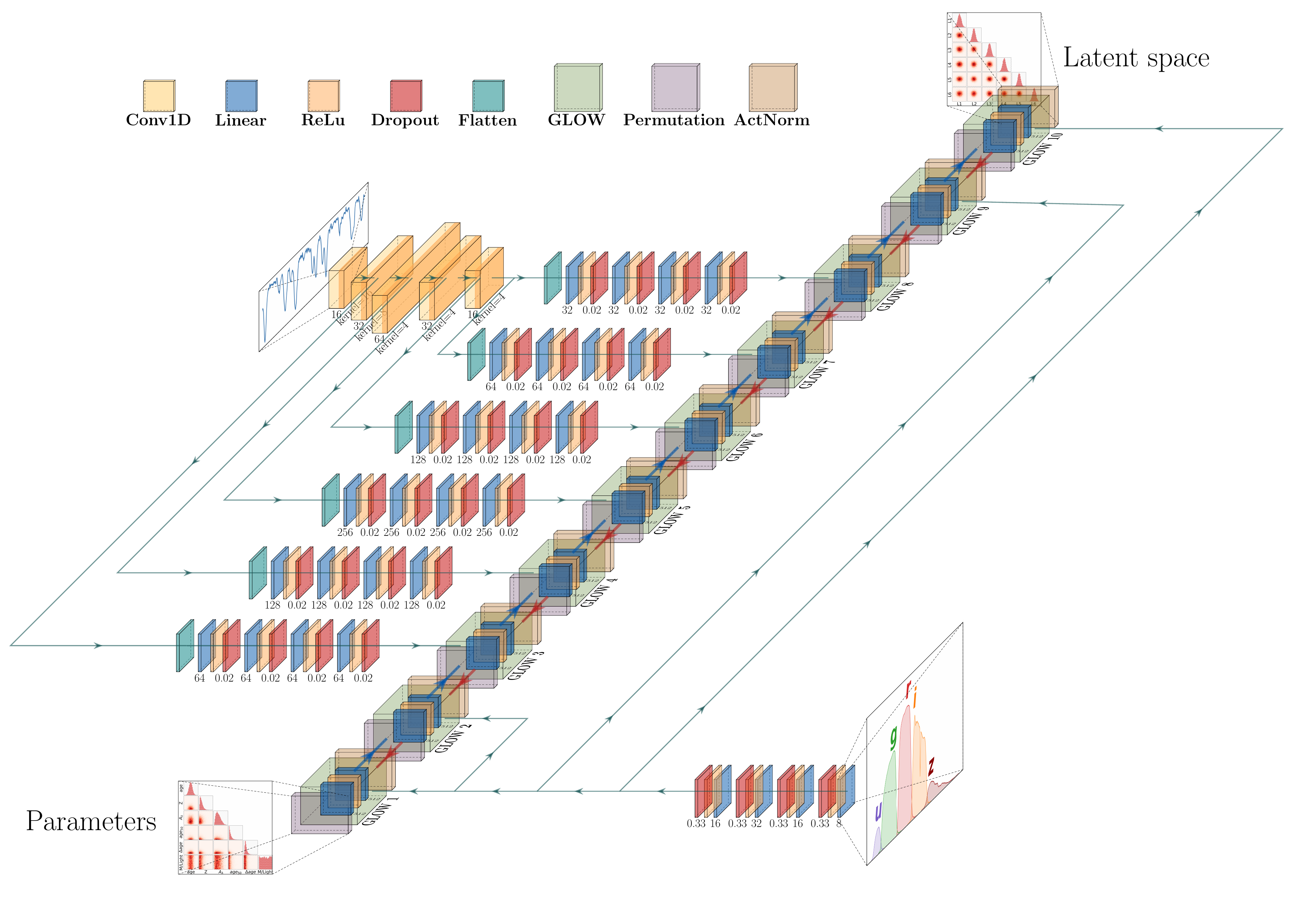}}
    \caption{Schematic representation of \glycinn, the neural network for the inference of stellar population parameters. The neural network encapsulates a transformative mapping between the hidden physical parameters and an abstract latent space composed of an equivalent number of Gaussian distributions. This is done by the conditional network (composed of GLOW blocks). The mapping is conditioned on the spectra and photometry, fed respectively 
from the left and right into two dedicated conditioning networks that extract 
the relevant features from each input.
 Each layer is shown as a box in a different colour (according to the legend), reflecting its nature, with key hyperparameters listed beside it.}
    \label{fig:neuralnetwork}
\end{figure*}

The conditional network of \glycinn\ utilises 10 successive GLOW blocks to establish the bijective mapping between the physical parameter space and the latent space. Within each GLOW block, two dense layers, each containing 512 neurons, perform the transformations.

Our neural network employs two distinct conditioning networks, each processing different aspects of the input data. The spectral processing network consists of a pyramidal CNN architecture designed to extract multi-scale spectral features. Each convolutional layer's output feeds into a dedicated multi-layer perceptron, creating independent feature processing streams. These processed features are strategically injected into specific GLOW blocks following a hierarchical pattern: early spectral features are directed to GLOW blocks closer to the parameter space, while deeper features are routed to blocks nearer to the latent space. The final convolutional layer's output undergoes additional dense layers processing before entering the eighth GLOW block. This hierarchical injection strategy enables the network to leverage spectral information at multiple processing depths. 

The photometric processing network employs a simpler architecture, consisting of a single pyramidal multi-layer perceptron. Its output is simultaneously fed into GLOW blocks 1, 2, 9, and 10, providing consistent photometric context at both ends of the transformation chain.

We implemented our architecture using \textsc{Freia}\footnote{\href{https://github.com/vislearn/FrEIA}{https://github.com/vislearn/Freia}} \citep{freia}, a specialised library for INN/cINN development built on \textsc{Pytorch} \citep{torch}. Hyperparameter selection, which critically influences model performance, was guided by optimisation procedures and, where applicable, adherence to established recommendations from the literature \citep{ardizzone2019}. These hyperparameters include network depth, learning rate, and regularisation factors.

The optimal architecture of both networks was determined through systematic hyperparameter optimisation using Optuna \citep{optuna_2019}, a hyperparameter optimisation framework. To enhance convergence and reduce the search space complexity, we optimised pre-defined architectural patterns rather than individual layer dimensions (e.g., pyramid, uniform, bottleneck etc.).

\subsection{Training strategy}\label{subsec:trainig_strategy}
Our training approach combines two distinct loss functions to optimise the network's performance. The primary component is the traditional log-likelihood loss, widely adopted in similar applications, which guides the network towards accurate parameter estimation. This loss is supplemented by a variance loss term, specifically designed to enforce consistency across different signal-to-noise ratios. The variance loss computes the dispersion of predictions for spectra with varying S/N but identical underlying parameters, encouraging the network to produce consistent results regardless of observational quality.
The total loss function is expressed as:
\begin{equation}
    L_{\text{total}} = L_{\text{likelihood}} + \alpha L_{\text{variance}}
\end{equation}
where $\alpha=0.25$ is a weighting factor balancing the two components. This value was selected via hyperparameter optimisation, with $\alpha$ restricted to the interval $[0, 0.33]$.

While this combined approach proves effective, it presents theoretical limitations. The log-likelihood loss operates on probability density distributions, while the variance loss functions as a point estimate. A more theoretically rigorous approach would employ a density-based loss function, such as the Jensen-Shannon divergence \citep{hendrycks2020}, to maintain consistency in the probabilistic framework. However, practical constraints, including computational complexity and challenges in maintaining stable gradients during density distribution calculations, led us to adopt the variance loss as a pragmatic compromise. This choice significantly reduces computational overhead while still achieving the desired consistency across different S/N regimes. In addition to the loss function monitoring, we track the Mean Squared Error (MSE) as a supplementary metric during training.

The integration of multiple data modalities (spectral data and photometric information) requires careful architectural consideration. Through experimentation, we identified optimal configurations for incorporating this multi-modal information within the GLOW block chain. Our analysis revealed that the most effective architecture injects the information in two group of two GLOW blocks: one at the beginning and one at the end of the block chain, allowing for efficient processing of both spectral and photometric information.

When injecting $ugriz$ magnitudes into a single GLOW block, the penultimate position yields the best performance, while the final block performs worst. This finding suggests that photometric information works best when influencing final transformations while still permitting refinement by the network's final layers.

To optimise and improve the stability the training process, we implemented a dynamic learning rate adjustment strategy using PyTorch's \texttt{ReduceLROnPlateau} scheduler. This scheduler monitors the loss function and reduces the learning rate when the validation loss plateaus. Specifically, if no improvement exceeding a threshold of $10^{-2}$ is observed over three consecutive epochs in the MSE, the learning rate is reduced by a factor of 10. This adaptive approach helps prevent stagnation in local minima and instability.

The cINN architecture enables two distinct inference approaches. The one-shot method draws a single random sample from the latent space to generate immediate parameter estimates, prioritising computational efficiency. Alternatively, the distribution-based approach samples multiple points from the Gaussian latent space to construct the full posterior, with the mode taken as the final estimate. This method offers enhanced accuracy at the cost of increased computational overhead.
Throughout this work, we primarily employ the distribution based inference strategy for performance evaluation, due to our interest in evaluating the uncertainty.

\subsection{The \texttt{BaStA} benchmark and the \glycinn\texttt{\_idx} method}
To validate our cINN, we compare the results of \glycinn\ with the benchmark of the Bayesian method \texttt{BaStA} \citep{Gallazzi2005, zibetti2017}, which derives parameters and their associated uncertainties through a direct Bayesian analysis of spectral indices and photometry, based on the same CSP model library as the one employed here. For each (mock) observation, the likelihood of the data given each model is computed from the $\chi^2$ of the five absorption indices and  photometry five broad bands introduced in Sec. \ref{subsec:data_preproc}: $\mathrm{D4000_n}$, $\mathrm{H\beta}$, $\mathrm{H\gamma_A+H\delta_A}$, $\mathrm{[MgFe]^\prime}$ and $\mathrm{[Mg_2Fe]}$ plus $u$, $g$, $r$, $i$, and $z$ photometry. The posterior probability density function (PDF) of each physical parameter is computed by marginalising the likelihood over the entire library. The median of the posterior is then taken as the fiducial estimate, while the 16th and 84th percentiles are taken as $\pm1$-$\sigma$ confidence range.

Since \glycinn\ and \texttt{BaStA} differ not only in the method (cINN versus Bayesian), but also in observational constraints (full continuum-normalised spectrum versus selected absorption indices), here we introduce a second version of our cINN called \glycinn\texttt{\_idx}, which uses the same spectral indices as \texttt{BaStA} instead of the full spectrum, to make a more consistent comparison. More specifically, in \glycinn\texttt{\_idx} the conditioning network consists of five fully-connected layers arranged in a pyramidal structure (32-64-64-32), where the output layer dimensionality matches our six target parameters.

\section{Results}\label{sec:section_4}
\label{sec:results}

\subsection{Recovering stellar population parameters with cINN}
\label{sec:results1}

Our discussion of \glycinn's statistical results begins by examining performance at $\mathrm{S/N\,=\,20}$. This S/N is selected as the typical data quality required for a reliable recovery of stellar populations parameters based on previous studies \citep[e.g.][]{Gallazzi2005, magris_2015}. Beyond its accuracy, a key practical advantage of \glycinn\ is its computational speed: the network delivers the full posterior distribution for a given spectrum, sampled with 250 draws, in just 1.97 s on an NVIDIA RTX 4090 GPU.

\begin{figure*}
    \centering
    \resizebox{0.85\linewidth}{!}{\includegraphics[angle=0]{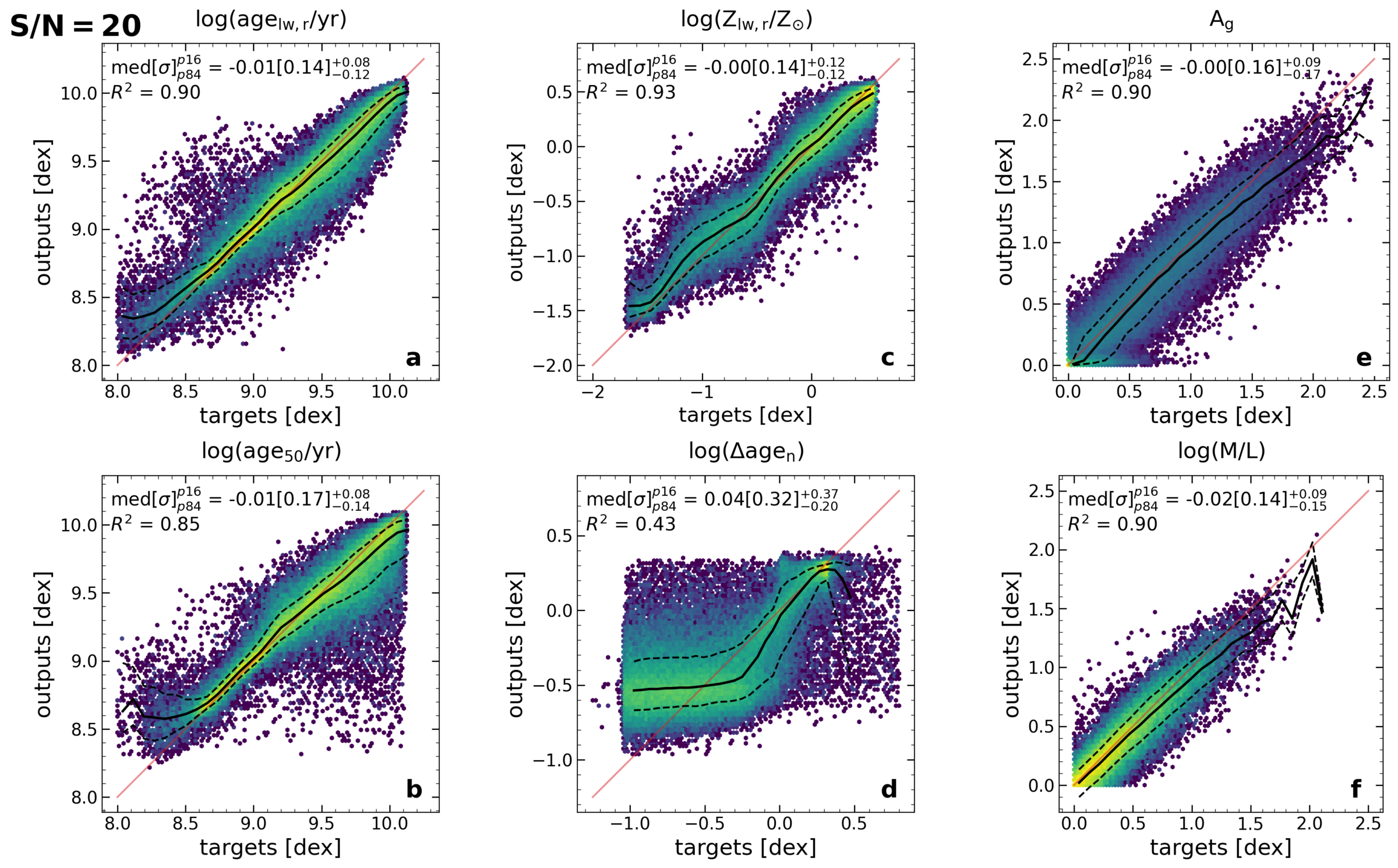}}
    \caption{
        Performance of the \glycinn\ cINN in inferring six key stellar population parameters from simulated SDSS-like spectrophotometric data at a signal-to-noise ratio of S/N\,=\,20. Each panel presents a 2D histogram comparing \glycinn's inferred parameters (`outputs', y-axis) against the true 'targets' (x-axis) for: a) light-weighted age (\agelwr); b) age where 50 per cent of mass has been formed (\ageL); c) light-weighted metallicity (\Zlwr); d) normalised age spread (\dagen); e) dust attenuation in the g-band ($\mathrm{A_{g}}$): (expressed in dex for consistency with others quantities); f) mass-to-light ratio in $i$ band ($M/L$). The red solid line is the reference 1:1 relation. For each parameter, the correlation coefficient ($R^2$) and the median scatter with its 16th and 84th percentiles ($\mathrm{med}[\sigma]_{\text{p84}}^{\text{p16}}$, in brackets) are provided. The solid black line shows the median \glycinn\ prediction per target bin, with dashed lines marking the 16th and 84th percentiles (68\% confidence interval).
    }
    \label{fig:results_snr_20}
\end{figure*}

Fig.~\ref{fig:results_snr_20} illustrates the cINN's performance by displaying the distribution of (target, output) pairs across the parameter space. We find that the inference of \agelwr, \Zlwr, $\mathrm{A_{g}}$, and $M/L$ is robust, with regression score function ($R^2$) values greater than $0.90$ and a scatter of 0.14 dex, 0.14 dex, 0.15 dex, and 0.14 dex, respectively. The \ageL\  parameter is also recovered with good accuracy, with an $R^2 = 0.85$ and a typical scatter of 0.17 dex. Notably, for \agelwr, \Zlwr\ and \ageL, the distance between the median and the 16th and 84th percentiles remains smaller than the standard deviation, indicating distributions more compact than Gaussian, but influenced by occasional outliers.

At odds with the other parameters, the relative duration of the SFH, \dagen, is recovered with much lower accuracy: for short durations ($\dagen \lesssim 10^{-0.2}$), we find essentially no correlation between the target and the recovered parameter with prediction centred around $\log \dagen \sim -0.5$ with a large spread, implying that there is not enough information in the spectrum to constrain the duration of the SFH when this is of the order of the mean age or less. As target \dagen values increase, a correlation is progressively recovered, though the steeper slope implies a significant underestimation for smaller \dagen\ values. Only for $\dagen \gtrsim 1$ (i.e. SFH duration comparable or larger than the median age) a perfect correlation is recovered. This is consistent with the results on the age resolution presented by \cite{zibetti2024}.

An additional useful diagnostic of the network's behaviour is the degree of correlation between the different parameters in the recovered posterior itself, which we illustrate in Fig.~\ref{fig:posterior_corner} for a representative test galaxy at S/N$=20$. As discussed in Appendix~\ref{distri_params}, the generative parameters of our training library are constructed to be essentially independent of one another, precisely in order to avoid imprinting the correlations observed in real galaxies onto the inference and thus biasing the physical relations we ultimately wish to measure. Reflecting this property of the prior, the posterior PDFs recovered by \glycinn also show very little cross-correlation between most pairs of parameters, closely mirroring the uncorrelated shape of the underlying prior distribution. The only noteworthy exceptions are the correlation between \agelwr and \ageL, which is expected since both quantities trace the age of the same underlying SFH, and the correlation between $A_g$ and $M/L$, which reflects their genuine physical connection: dust attenuation directly modifies the observed luminosity and hence the inferred mass-to-light ratio.

 \begin{figure*}[!ht]
    \centering
    \resizebox{0.95\linewidth}{!}{\includegraphics[angle=0]{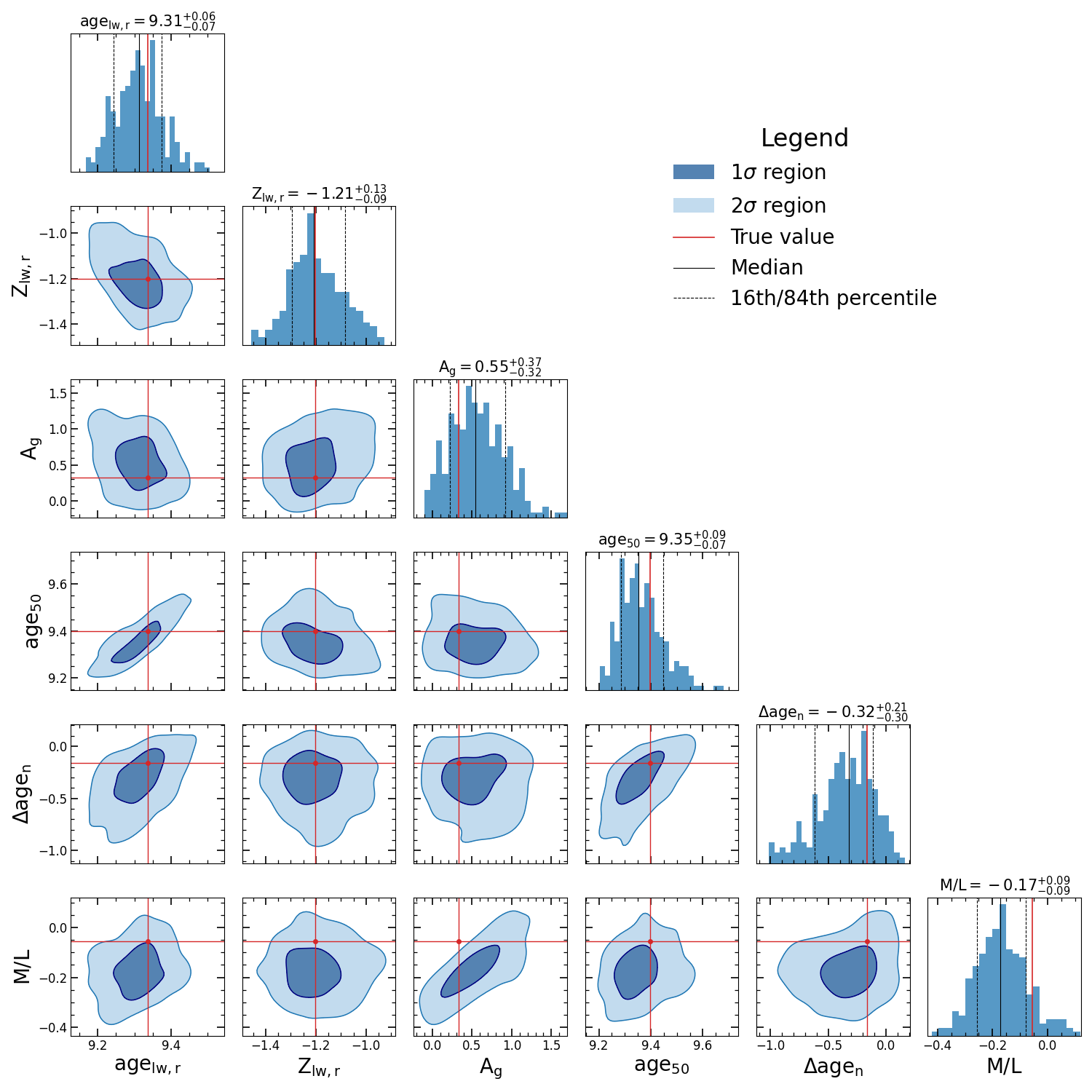}}
    \caption{Corner plot of the posterior probability distribution recovered by \glycinn\ for a representative test galaxy at S/N$=20$ and $\sigma_{v}=200km.s^{-1}$}
    \label{fig:posterior_corner}
\end{figure*}

\begin{figure}
    \centering
    \resizebox{0.85\linewidth}{!}{\includegraphics[angle=0]{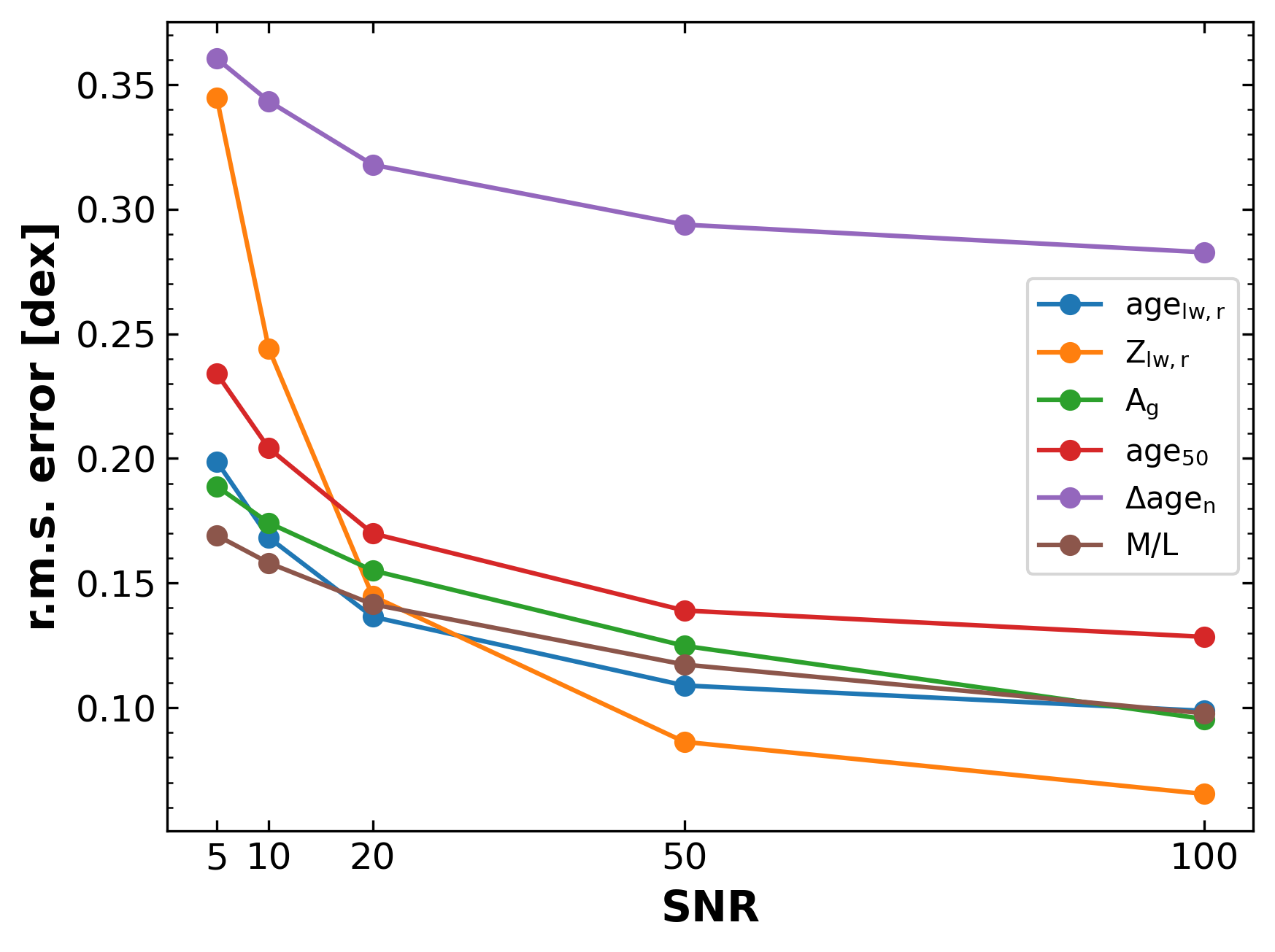}}
    \caption{
        Dependence of inference accuracy on signal-to-noise ratio (S/N) for the six stellar population parameters inferred by the \glycinn\ network (line colours according to the legend). Accuracy is measured as a function of S/N by computing the standard deviation of the predictions with respect to the input values (in log scale). Note that for \dagen\ we consider also the restricted subset of models with long SFH duration, in addition to the full sample.}
    \label{fig:sigma_wrt_snr}
\end{figure}

Another critical aspect of our analysis involves understanding how the inference quality for each parameter is affected by the spectroscopic S/N. The complete set of results across the full range of S/N values is provided in Table \ref{tab:param_models}, while Fig. \ref{fig:sigma_wrt_snr} offers a visual representation of how the inference accuracy (root mean square error)  for each parameter is affected by variations in S/N.
For all inferred physical parameters, we observe the anticipated reduction in the root mean square error (r.m.s) with increasing S/N. These relationships closely follow a power law, with the $R^2$ of the log-log relation consistently exceeding 0.96 for all parameters. Specifically, \agelwr, $M/L$, and $A_{g}$ exhibit comparable behaviour, characterised by power-law slopes of approximately $-0.24$, $-0.18$, and $-0.22$ respectively. Their r.m.s values at $\mathrm{S/N\,=\,100}$ are around $0.10~\mathrm{dex}$. Similarly, \ageL\ follows a power law with a slope of $-0.21$, though its r.m.s at $\mathrm{S/N\,=\,100}$ is slightly higher at $0.13~\mathrm{dex}$. In contrast, \Zlwr\ displays a stronger dependence on input data quality, with a steeper power-law slope of $-0.57$. Yet, it is also the most accurately inferred parameter at high S/N, achieving an r.m.s of $0.06~\mathrm{dex}$ at $\mathrm{S/N\,=\,100}$. These power-law dependencies lead to several consequences. First, inference quality saturates around $\mathrm{S/N\,=\,50}$ for all parameters except \Zlwr, meaning that higher S/N provides little additional benefit.
Second, due to the steeper curve, metallicity is highly sensitive to S/N, especially at low levels. For example, its error increases by 71\% from $\mathrm{S/N\,=\,20}$ to $\mathrm{S/N\,=\,10}$, compared to less than 21\% for other parameters over the same S/N drop.

As already noted from Fig. \ref{fig:results_snr_20}, when considered over its full dynamic range, \dagen\ is much more poorly recovered with respect to all other parameters, with an r.m.s. error ranging between 0.36 dex at $\mathrm{S/N}\,=\,5$ and 0.28 dex at $\mathrm{S/N}\,=\,100$. This behaviour is attributable to the inherent degeneracies and challenges in constraining \dagen\ that dominates the contributions of noise perturbations, especially at short SFH duration. If we isolate long SFH durations $\mathrm{-0.25\leq\Delta age_{n}\leq0.3}$ (dashed purple line in Fig. \ref{fig:sigma_wrt_snr}), where \dagen\ was previously shown to be relatively better constrained, the associated error drops to values that are closer to those of the other parameters, with r.m.s. error ranging from 0.22 dex at S/N\,=\,5 to 0.16 dex at S/N\,=\,100.

Crucially, while \texttt{GlycINN} was trained on only four discrete S/N values (5, 25, 35, 100), it is evaluated here on a much finer grid of test S/N values, several of which (10, 20, 50) do not coincide with any training bin; the smooth, monotonic, and well-behaved power-law trends recovered in Fig. \ref{fig:sigma_wrt_snr} across this full range indicate that the network interpolates robustly between training bins, with no evidence of model misspecification or degraded performance at intermediate, unseen S/N values.

\begin{table*}
  \centering
  \renewcommand{\arraystretch}{1.5}
  \addtolength{\tabcolsep}{-3pt}

    \caption{Summary of inference residuals (bias and scatter) in the test set for key stellar population parameters for \glycinn, \glycinn\texttt{\_idx} and BaStA algorithms for different S/N.}

\scalebox{0.75}{
\begin{tabular}{c | c c | c c | c c | c c | c c | c c}
    \hline
    \hline
      \multicolumn{1}{l}{S/N\,=\,100} & \multicolumn{2}{c}{$\Delta\log(\agelwr/\mathrm{yr})$ [dex]\tablefootmark{a}} & \multicolumn{2}{c}{$\Delta\log(\ageL/\mathrm{yr})$ [dex]\tablefootmark{b}} & \multicolumn{2}{c}{$\Delta\log(\Zlwr/\mathrm{Z_{\odot}}$) [dex]\tablefootmark{c}} & \multicolumn{2}{c}{$\Delta\log\dagen$ [dex]\tablefootmark{d}} & \multicolumn{2}{c}{$\Delta\mathrm{A_{g}}$ [dex]\tablefootmark{e}} & \multicolumn{2}{c}{$\Delta\log\mathrm{M/L}$ [dex]\tablefootmark{f}}\\
    \hline
       Algorithm & $\mu\pm\sigma$& $ \mathrm{med}_{{\mathrm{p16}}}^{\mathrm{p84}}$ & $\mu\pm\sigma$& 
       $\mathrm{med}_{{\mathrm{p16}}}^{\mathrm{p84}}$ &
       $\mu\pm\sigma$& $ \mathrm{med}_{{\mathrm{p16}}}^{\mathrm{p84}}$ &
       $\mu\pm\sigma$& $ \mathrm{med}_{{\mathrm{p16}}}^{\mathrm{p84}}$ &
       $\mu\pm\sigma$& $ \mathrm{med}_{{\mathrm{p16}}}^{\mathrm{p84}}$ &
       $\mu\pm\sigma$& $ \mathrm{med}_{{\mathrm{p16}}}^{\mathrm{p84}}$ \\
    \hline
    Glycinn & 
    $+0.00\pm 0.10$ & $0.00_{-0.07}^{+0.04}$ &
    $-0.02\pm 0.13$ & $0.00_{-0.08}^{+0.05}$ &
    $0.00\pm 0.06$ & $0.00_{-0.05}^{+0.06}$ &
    $0.07\pm 0.28$ & $0.03_{-0.14}^{+0.34}$ &
    $-0.02\pm 0.10$ & $0.00_{-0.11}^{+0.06}$ &
    $-0.01\pm 0.10$ & $0.00_{-0.09}^{+0.06}$ \\
    Glycinn\_idx & 
    $-0.04 \pm 0.19$ & $-0.02_{-0.21}^{+0.11}$ &
    $-0.09 \pm 0.31$ & $-0.02_{-0.31}^{+0.14}$ &
    $0.00 \pm 0.19$ & $0.00_{-0.12}^{+0.14}$ &
    $0.03 \pm 0.34$ & $0.01_{-0.28}^{+0.34}$ &
    $-0.03 \pm 0.12$ & $-0.00_{-0.10}^{+0.05}$ &
    $-0.03\pm 0.13$ & $-0.02_{-0.14}^{+0.07}$ \\
    BaStA & 
    $-0.02\pm 0.15$ & $0.00_{-0.16}^{+0.12}$ &
    $-0.04\pm 0.28$ & $0.00_{-0.22}^{+0.14}$ &
    $0.00\pm 0.15$ & $0.00_{-0.09}^{+0.11}$ &
    $0.00\pm 0.32$ & $0.00_{-0.29}^{+0.30}$&
    $-0.02\pm 0.10$ & $0.00_{-0.08}^{+0.04}$ &
    $-0.01\pm 0.11$ & $0.00_{-0.11}^{+0.08}$\\
    \hline
    \hline

      \multicolumn{1}{l}{S/N\,=\,50} & \multicolumn{2}{c}{$\Delta\log(\agelwr/\mathrm{yr})$ [dex]} & \multicolumn{2}{c}{$\Delta\log(\ageL/\mathrm{yr})$ [dex]} & \multicolumn{2}{c}{$\Delta\log(\Zlwr/\mathrm{Z_{\odot}}$) [dex]} & \multicolumn{2}{c}{$\Delta\log\dagen$ [dex]} & \multicolumn{2}{c}{$\Delta\mathrm{A_{g}}$ [dex]} & \multicolumn{2}{c}{$\Delta\log \mathrm{M/L}$ [dex]}\\
    \hline
       Algorithm & $\mu\pm\sigma$& $ \mathrm{med}_{{\mathrm{p16}}}^{\mathrm{p84}}$ & $\mu\pm\sigma$& 
       $\mathrm{med}_{{\mathrm{p16}}}^{\mathrm{p84}}$ &
       $\mu\pm\sigma$& $ \mathrm{med}_{{\mathrm{p16}}}^{\mathrm{p84}}$ &
       $\mu\pm\sigma$& $ \mathrm{med}_{{\mathrm{p16}}}^{\mathrm{p84}}$ &
       $\mu\pm\sigma$& $ \mathrm{med}_{{\mathrm{p16}}}^{\mathrm{p84}}$ &
       $\mu\pm\sigma$& $ \mathrm{med}_{{\mathrm{p16}}}^{\mathrm{p84}}$ \\
    \hline
    Glycinn & 
    $-0.01\pm 0.11$ & $-0.00_{-0.09}^{+0.05}$ &
    $-0.02\pm 0.14$ & $0.00_{-0.10}^{+0.06}$ &
    $0.00\pm 0.09$ & $0.00_{-0.07}^{+0.08}$ &
    $0.05\pm 0.29$ & $0.03_{-0.17}^{+0.35}$ &
    $-0.02\pm 0.12$ & $0.00_{-0.15}^{+0.08}$ &
    $-0.01\pm 0.12$ & $0.00_{-0.12}^{+0.07}$ \\
    Glycinn\_idx & 
    $-0.04\pm 0.20$ & $-0.02_{-0.21}^{+0.12}$ &
    $-0.09\pm 0.31$ & $-0.00_{-0.27}^{+0.33}$ &
    $0.00\pm 0.20$ & $0.00_{-0.13}^{+0.15}$ &
    $0.03\pm 0.34$ & $0.01_{-0.28}^{+0.34}$ &
    $-0.03\pm 0.12$ & $-0.00_{-0.10}^{+0.04}$ &
    $-0.03\pm 0.13$ & $-0.02_{-0.14}^{+0.07}$ \\
    BaStA & 
    $0.02\pm 0.17$ & $0.00_{-0.17}^{+0.13}$ &
    $-0.04\pm 0.29$ & $0.00_{-0.23}^{+0.16}$ &
    $0.00\pm 0.17$ & $0.00_{-0.11}^{+0.13}$ &
    $0.00\pm 0.33$ & $0.00_{-0.29}^{+0.30}$ &
    $+0.02\pm 0.11$ & $0.00_{-0.08}^{+0.05}$ &
    $-0.01\pm 0.11$ & $0.00_{-0.11}^{+0.08}$ \\

    \hline
    \hline

      \multicolumn{1}{l}{S/N\,=\,20} & \multicolumn{2}{c}{$\Delta\log(\agelwr/\mathrm{yr})$ [dex]} & \multicolumn{2}{c}{$\Delta\log(\ageL/\mathrm{yr})$ [dex]} & \multicolumn{2}{c}{$\Delta\log(\Zlwr/\mathrm{Z_{\odot}}$) [dex]} & \multicolumn{2}{c}{$\Delta\log\dagen$ [dex]} & \multicolumn{2}{c}{$\Delta\mathrm{A_{g}}$ [dex]} & \multicolumn{2}{c}{$\Delta\log \mathrm{M/L}$ [dex]}\\
    \hline
       Algorithm & $\mu\pm\sigma$& $ \mathrm{med}_{{\mathrm{p16}}}^{\mathrm{p84}}$ & $\mu\pm\sigma$& 
       $\mathrm{med}_{{\mathrm{p16}}}^{\mathrm{p84}}$ &
       $\mu\pm\sigma$& $ \mathrm{med}_{{\mathrm{p16}}}^{\mathrm{p84}}$ &
       $\mu\pm\sigma$& $ \mathrm{med}_{{\mathrm{p16}}}^{\mathrm{p84}}$ &
       $\mu\pm\sigma$& $ \mathrm{med}_{{\mathrm{p16}}}^{\mathrm{p84}}$ &
       $\mu\pm\sigma$& $ \mathrm{med}_{{\mathrm{p16}}}^{\mathrm{p84}}$ \\
    \hline
    Glycinn & 
    $-0.01\pm 0.14$ & $0.00_{-0.12}^{+0.08}$ &
    $-0.01\pm 0.17$ & $0.00_{-0.14}^{+0.08}$ &
    $0.00\pm 0.14$ & $0.00_{-0.12}^{+0.12}$ &
    $0.06\pm 0.32$ & $0.04_{-0.20}^{+0.37}$ &
    $-0.03\pm 0.16$ & $0.00_{-0.17}^{+0.09}$ &
    $-0.02\pm 0.14$ & $-0.02_{-0.15}^{+0.09}$ \\
    Glycinn\_idx & 
    $-0.04\pm 0.21$ & $-0.02_{-0.23}^{+0.15}$ &
    $-0.09\pm 0.33$ & $-0.02_{-0.34}^{+0.17}$ &
    $0.01\pm 0.24$ & $-0.00_{-0.18}^{+0.15}$ &
    $0.02\pm 0.35$ & $-0.01_{-0.29}^{+0.34}$ &
    $-0.04\pm 0.12$ & $-0.00_{-0.11}^{+0.04}$ &
    $-0.03\pm 0.14$ & $-0.02_{-0.15}^{+0.08}$\\
    BaStA & 
    $0.02\pm 0.20$ & $0.00_{-0.20}^{+0.16}$ &
    $-0.04\pm 0.31$ & $0.00_{-0.25}^{+0.20}$ &
    $0.02\pm 0.22$ & $0.00_{-0.15}^{+0.19}$ &
    $0.00\pm 0.34$ & $0.00_{-0.30}^{+0.31}$ &
    $-0.02\pm 0.12$ & $0.00_{-0.10}^{+0.05}$ &
    $-0.01\pm 0.13$ & $0.00_{-0.12}^{+0.10}$ \\

    \hline
    \hline
      \multicolumn{1}{l}{S/N\,=\,10} & \multicolumn{2}{c}{$\Delta\log(\agelwr/\mathrm{yr})$ [dex]} & \multicolumn{2}{c}{$\Delta\log(\ageL/\mathrm{yr})$ [dex]} & \multicolumn{2}{c}{$\Delta\log(\Zlwr/\mathrm{Z_{\odot}}$) [dex]} & \multicolumn{2}{c}{$\Delta\log\dagen$ [dex]} & \multicolumn{2}{c}{$\Delta\mathrm{A_{g}}$ [dex]} & \multicolumn{2}{c}{$\Delta\log \mathrm{M/L}$ [dex]}\\
    \hline
       Algorithm & $\mu\pm\sigma$& $ \mathrm{med}_{{\mathrm{p16}}}^{\mathrm{p84}}$ & $\mu\pm\sigma$& 
       $\mathrm{med}_{{\mathrm{p16}}}^{\mathrm{p84}}$ &
       $\mu\pm\sigma$& $ \mathrm{med}_{{\mathrm{p16}}}^{\mathrm{p84}}$ &
       $\mu\pm\sigma$& $ \mathrm{med}_{{\mathrm{p16}}}^{\mathrm{p84}}$ &
       $\mu\pm\sigma$& $ \mathrm{med}_{{\mathrm{p16}}}^{\mathrm{p84}}$ &
       $\mu\pm\sigma$& $ \mathrm{med}_{{\mathrm{p16}}}^{\mathrm{p84}}$ \\
    \hline
    Glycinn & 
    $0.00\pm 0.17$ & $0.00_{-0.15}^{+0.14}$ &
    $-0.02\pm 0.20$ & $-0.00_{-0.19}^{+0.14}$ &
    $-0.03\pm 0.24$ & $0.00_{-0.21}^{+0.21}$ &
    $0.05\pm 0.34$ & $-0.03_{-0.28}^{+0.40}$ &
    $-0.05\pm 0.17$ & $-0.00_{-0.21}^{+0.10}$ &
    $-0.02\pm 0.16$ & $0.01_{-0.16}^{+0.12}$\\

    Glycinn\_idx & 
    $-0.04\pm 0.23$ & $-0.02_{-0.25}^{+0.18}$ &
    $-0.08\pm 0.34$ & $-0.03_{-0.36}^{+0.21}$ &
    $0.01\pm 0.30$ & $-0.00_{-0.24}^{+0.27}$ &
    $0.03\pm 0.36$ & $-0.01_{-0.30}^{+0.36}$ &
    $-0.04\pm 0.14$ & $-0.00_{-0.13}^{+0.05}$ &
    $-0.03\pm 0.15$ & $-0.02_{-0.16}^{+0.10}$\\
    BaStA & 
    $0.02\pm 0.21$ & $0.00_{-0.22}^{+0.218}$ &
    $-0.03\pm 0.33$ & $0.00_{-0.28}^{+0.24}$ &
    $0.03\pm 0.28$ & $-0.01_{-0.19}^{+0.26}$ &
    $0.00\pm 0.35$ & $0.00_{-0.31}^{+0.32}$ &
    $-0.03\pm 0.13$ & $0.00_{-0.12}^{+0.07}$ &
    $-0.01\pm 0.14$ & $0.00_{-0.14}^{+0.11}$\\
    \hline
    \hline
      \multicolumn{1}{l}{S/N\,=\,5} & \multicolumn{2}{c}{$\Delta\log(\agelwr/\mathrm{yr})$ [dex]} & \multicolumn{2}{c}{$\Delta\log(\ageL/\mathrm{yr})$ [dex]} & \multicolumn{2}{c}{$\Delta\log(\Zlwr/\mathrm{Z_{\odot}}$) [dex]} & \multicolumn{2}{c}{$\Delta\log\dagen$ [dex]} & \multicolumn{2}{c}{$\Delta\mathrm{A_{g}}$ [dex]} & \multicolumn{2}{c}{$\Delta\log \mathrm{M/L}$ [dex]}\\
    \hline
       Algorithm & $\mu\pm\sigma$& $ \mathrm{med}_{{\mathrm{-16}}}^{\mathrm{p84}}$ & $\mu\pm\sigma$& 
       $\mathrm{med}_{{\mathrm{p16}}}^{\mathrm{p84}}$ &
       $\mu\pm\sigma$& $ \mathrm{med}_{{\mathrm{-16}}}^{\mathrm{p84}}$ &
       $\mu\pm\sigma$& $ \mathrm{med}_{{\mathrm{p16}}}^{\mathrm{p84}}$ &
       $\mu\pm\sigma$& $ \mathrm{med}_{{\mathrm{p16}}}^{\mathrm{p84}}$ &
       $\mu\pm\sigma$& $ \mathrm{med}_{{\mathrm{p16}}}^{\mathrm{p84}}$ \\
    \hline
    Glycinn & 
    $-0.01\pm 0.20$ & $0.00_{-0.20}^{+0.16}$ &
    $-0.04\pm 0.23$ & $-0.01_{-0.25}^{+0.16}$ &
    $-0.02\pm 0.34$ & $+0.00_{-0.29}^{+0.32}$ &
    $+0.06\pm 0.36$ & $0.04_{-0.28}^{+0.42}$ &
    $-0.05\pm 0.19$ & $-0.00_{-0.23}^{+0.11}$ &
    $-0.02\pm 0.17$ & $-0.02_{-0.19}^{+0.12}$ \\
    Glycinn\_idx & 
    $-0.03\pm 0.26$ & $-0.02_{-0.28}^{+0.22}$ &
    $-0.08\pm 0.36$ & $-0.04_{-0.41}^{+0.25}$ &
    $-0.00\pm 0.36$ & $+0.00_{-0.31}^{+0.32}$ &
    $+0.03\pm 0.37$ & $-0.02_{-0.30}^{+0.38}$ &
    $-0.04\pm 0.16$ & $-0.00_{-0.17}^{+0.08}$ &
    $-0.03\pm 0.16$ & $-0.02_{-0.18}^{+0.11}$\\
    BaStA & 
    $0.02\pm 0.24$ & $0.00_{-0.25}^{+0.21}$ &
    $-0.03\pm 0.34$ & $0.00_{-0.30}^{+0.27}$ &
    $0.04\pm 0.33$ & $-0.01_{-0.24}^{+0.33}$ &
    $0.00\pm 0.36$ & $0.00_{-0.32}^{+0.33}$ &
    $-0.02\pm 0.15$ & $0.00_{-0.14}^{+0.10}$ &
    $-0.01\pm 0.15$ & $0.00_{-0.15}^{+0.12}$ \\
    \hline
  \end{tabular}}

\tablefoot{
\tablefoottext{a}{$r$-band luminosity-weighted age.}
\tablefoottext{b}{Star formation history half-age: epoch when 50\% of stellar mass formed.}
\tablefoottext{c}{$r$-band luminosity-weighted metallicity.}
\tablefoottext{d}{Relative SFH width, $(\ageX-\ageXC)/\ageL$, where $\ageX$ and $\ageXC$ correspond to 10\% and 90\% of mass formed.}
\tablefoottext{e}{$g$-band dust attenuation in dex (value in mag divided by 2.5).}
\tablefoottext{f}{mass-to-light ratio M/L in $i$ band (solar units).}
}
  \label{tab:param_models}
\end{table*}

\subsection{Performance across diagnostic index planes}
\label{sec:results_perf_idxplanes}

\begin{figure}
    \centering
    \resizebox{0.75\linewidth}{!}{\includegraphics[angle=0]{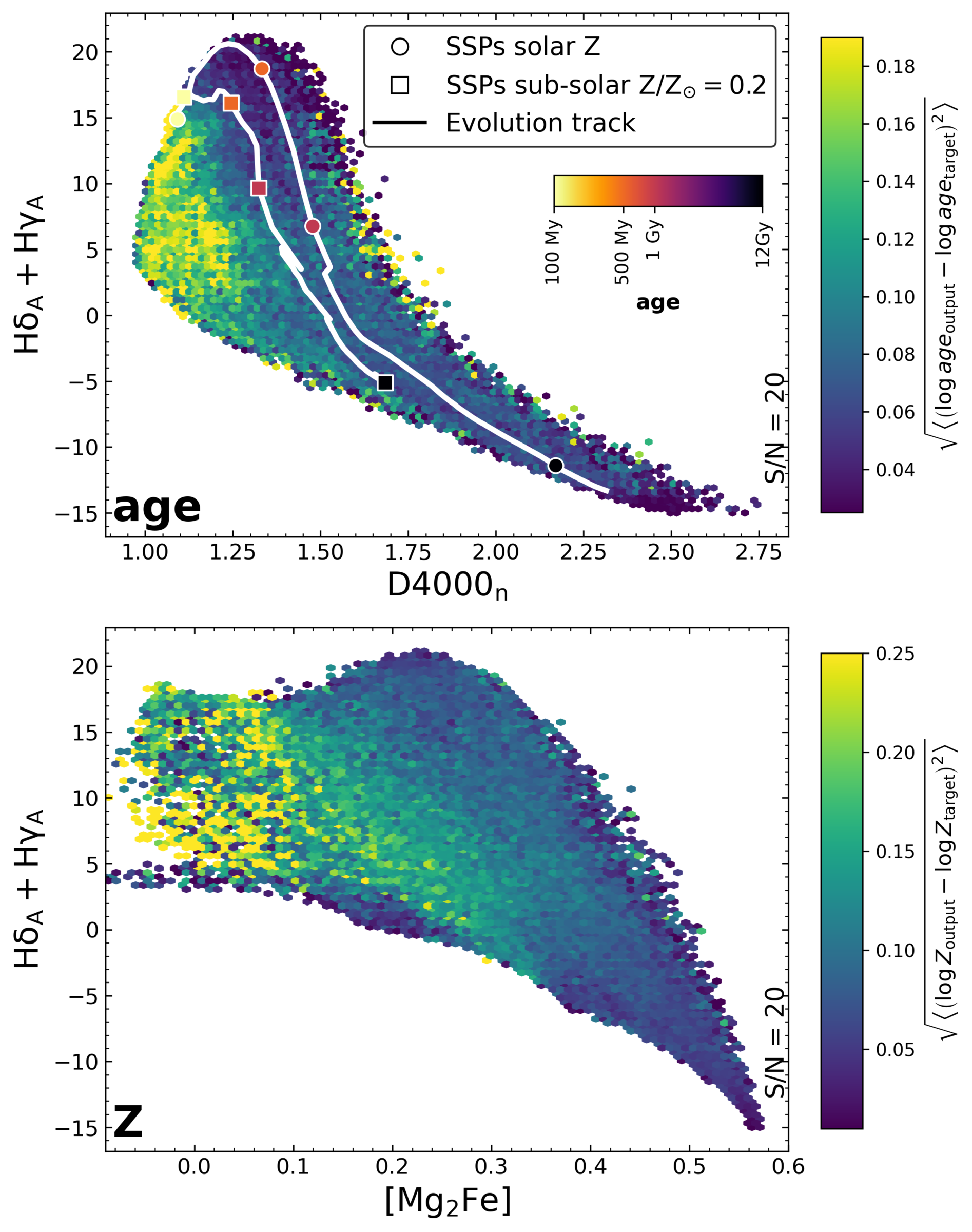}}
    \caption{Average errors in age and metallicity inferences across the parameter space, for S/N\,=\,20 spectra. Upper panel: $\log(\agelwr)$ inference accuracy as a function of \HdHg\ equivalent width and \Dfourthn\ break strength. Two evolutionary tracks SSPs at solar (upper track with circles) and subsolar ($Z=0.2\mathrm{Z}_\odot$, lower track with squares) metallicity are overlaid from the \cite{bruzual_and_charlot} models.
    The coloured markers indicate ages of 100\,Myr, 500\,Myr, 1\,Gyr, and 12\,Gyr, respectively. Lower panel: $\log(\Zlwr)$ inference accuracy in the \MgtwoFe\ plane.}
    \label{fig:indices_diagram}
\end{figure}

In this section we study the performance of \glycinn\ predictions across classical diagnostic index planes. In particular, Fig. \ref{fig:indices_diagram} maps the average error distributions in \agelwr  and \Zlwr \ onto two index diagnostic planes that effectively trace distinct regimes of SFH and chemical enrichment. The mean error is defined in each bin of the planes as the r.m.s. of the logarithmic differences between output and target values.

The top panel of Fig. \ref{fig:indices_diagram} shows the index plane defined by \HdHg\ (summed equivalent width of the Balmer indices corresponding to H$\delta$ and H$\gamma$) versus the \Dfourthn\ break. This plane serves as an effective diagnostic for a galaxy's SFH and, specifically, its stellar age \citep{Kauffmann2003}. SSPs follow characteristic evolutionary trajectories in this plane as they age: they begin with low \Dfourthn\ values and moderate Balmer absorption when young. As an SSP ages, \Dfourthn\ steadily increases. The Balmer absorption strength initially rises, peaking at approximately 20~\AA\ around a few hundred million years, and then declines. Galaxies with continuous star formation histories over extended periods form an elongated sequence in this diagram, as shown by \citep{Kauffmann2003}. This sequence remains notably below the peak of the SSP evolutionary curve at young ages and converges with the older portion of the SSP tracks. In contrast, galaxies with bursty SFHs tend to occupy regions either above (up to the limit of the SSP tracks) or below the continuous SFH sequence. Observations, particularly of SDSS galaxies, indicate that the vast majority align closely with the continuous SFH sequence and only a small fraction require bursts.

The top panel of Fig. \ref{fig:indices_diagram} reveals that most of the parameter space exhibits mean errors of $\sim$0.08 dex in \agelwr. Errors decrease to $\sim$0.04 dex at the extremes of \HdHg. However, the young stellar population regime ($\Dfourthn<1.3$, with moderate Balmer absorption) shows degraded performance (errors $\sim$0.14 dex). 
At low \HdHg\ and high \Dfourthn, the models form a homogeneous population of old stellar populations ($\gtrsim 6-7$ Gyr), leading to minimal errors. Strong Balmer absorption traces the turnover region of SSP evolutionary tracks, where age-metallicity sequences occupy distinct loci, again resulting in low errors. Conversely, the poorly constrained regime at low \Dfourthn\ and moderate Balmer strengths arises from the superposition of stellar populations with diverse ages but similar spectral features (here \Dfourthn\ and \HdHg\ indices), which create strong degeneracies that degrade inference accuracy. This error pattern strongly correlates with the intrinsic \agelwr \ dispersion across the diagnostic plane, reflecting the diversity of galaxy populations at fixed \Dfourthn\ and \HdHg, as illustrated in Fig. \ref{fig:idx_label} in Appendix \ref{sec:app:mod_library}.

A higher S/N reduces the errors, while essentially maintaining the same patterns (as shown in Appendix \ref{sec:app:idx}). Continuous star formation histories remain accurately recovered, while bursty histories are more susceptible to noise. In particular, the region at low \Dfourthn\ and low \HdHg\ shows the lowest accuracy in the age recovery at any S/N. Errors in this region increase from 0.09 dex at S/N\,=\,100 to 0.19 dex at S/N\,=\,5.

In order to investigate the dependence of inference accuracy for metallicty across the parameter space, we show the median error on \Zlwr\ in the plane defined by \HdHg\ versus \MgtwoFe\ (a composite of Mg and Fe indices) in the bottom panel of Fig. \ref{fig:indices_diagram}. The combination of these two indices allows to break the age-metallicity degeneracy quite effectively, while maintaining a substantial independence from the $\alpha$-enhancement. Contours of same metallicity in this plot are roughly parallel to the top-right envelope of the distribution, which corresponds to the highest metallicities. Except for the tail of models at the lowest \MgtwoFe\ ($\lesssim 0.15$), the error map displays a titled gradient with errors increasing from $\sim 0.05-0.15$ dex at the highest metallicities, up to $\sim 0.28$ dex at the lowest metallicities. The region below 0.15 \AA\ in \MgtwoFe\ is actually a tail with very few and extreme models for which the cINN cannot be accurately trained, which explains errors in excess of 0.30 dex. This error trend is understood by considering the larger relative uncertainties for weaker absorption features at lower metallicities and younger ages, where the spectrum gets increasingly dominated by hot stars with very weak metal lines. Degeneracies related to mixing of different populations in the intermediate region of the plane also concur in increasing the uncertainties (see Fig. \ref{fig:idx_label}).

In a similar way as for age estimates, S/N has a strong impact on the accuracy of metallicity estimates, all across the parameter space. As we also show in Appendix \ref{sec:app:idx} Fig. \ref{fig:idx_z_snr}, moving from S/N of 100 down to 5 results in a consistent shift of uncertainties in \Zlwr\ across the \HdHg\ vs \MgtwoFe\ index plane, from $\lesssim 0.05$ dex to $\gtrsim 0.25$ dex. 

\subsection{Error estimates}
\label{sec:uncertainty}

\subsubsection{Internal and external (noise-related) uncertainties}

In this work, we consider two categories of uncertainty: `internal' uncertainty, which includes the irreducible uncertainty associated with the inversion process and the model uncertainties tied to the imperfect nature of the neural network, and `external' uncertainty, linked to data quality (noise). A more detailed discussion on how to compute uncertainty with cINNs can be found in \cite{candebat2024} and \cite{2023kang}.

Internal errors are derived from the posterior probability distribution derived at inference. By sampling $N_{\text{internal}}$ points from the normal distributions in the latent space and performing the inverse transformation, we reconstruct the complete Bayesian-like posterior for all parameters and capture the diversity of possible solutions compatible with a given observation.

To estimate the uncertainty arising from external noise, we employ a Monte-Carlo method. This involves generating $N_{\text{external}}$ noisy realisations of the true spectrum for a given S/N, following the same procedure as described in Section \ref{subsec:data_preproc}.

For each of these $N_{\text{external}}$ iterations, the noisy input spectrum is used to sample the latent space $N_{\text{internal}}$ times, reconstructing the full posterior distribution for the parameters. From each such posterior, we estimate the marginalised density for each parameter using a kernel density estimate  and take its peak (i.e., the value maximising the KDE via argmax) as the point estimate together with the 68\% credible interval, of the posterior $u_{68} = (P_{84} - P_{16})/2$, where $P_x$ denotes the $x$-th percentile.

The final derived quantities are then aggregated:
\begin{itemize}
    \item The overall inferred parameter value is the median of the $N_{\text{external}}$ individual point estimates.
    \item The internal uncertainty is computed as the median of the $N_{\text{external}}$ $u_{68}$ values.
    \item The external uncertainty is determined by the standard deviation of the $N_{\text{external}}$ individual medians, $\epsilon_{external} = \sigma(\mathrm{med}(x_{N_{internal}}))_{N_{external}}$. 
\end{itemize}
Finally, the total uncertainty is the square root of the quadratic sum of the internal and external uncertainties.

\subsubsection{Uncertainty in \glycinn}
\label{sec:subsec_result_uncertainty}

To quantitatively assess the reliability of our inferred uncertainties, we analyse the distribution of the standardised residuals, i.e. the ratio of the prediction error $\left(X_\mathrm{output}-X_\mathrm{truth}\right)$ to the estimated total uncertainty. For perfectly calibrated uncertainties and unbiased predictions, the standardised residuals should distribute as a standard normal distribution ($\mathcal{N}(0,1)$). 

\begin{figure}
    \centering
    \resizebox{\linewidth}{!}{\includegraphics[angle=0]{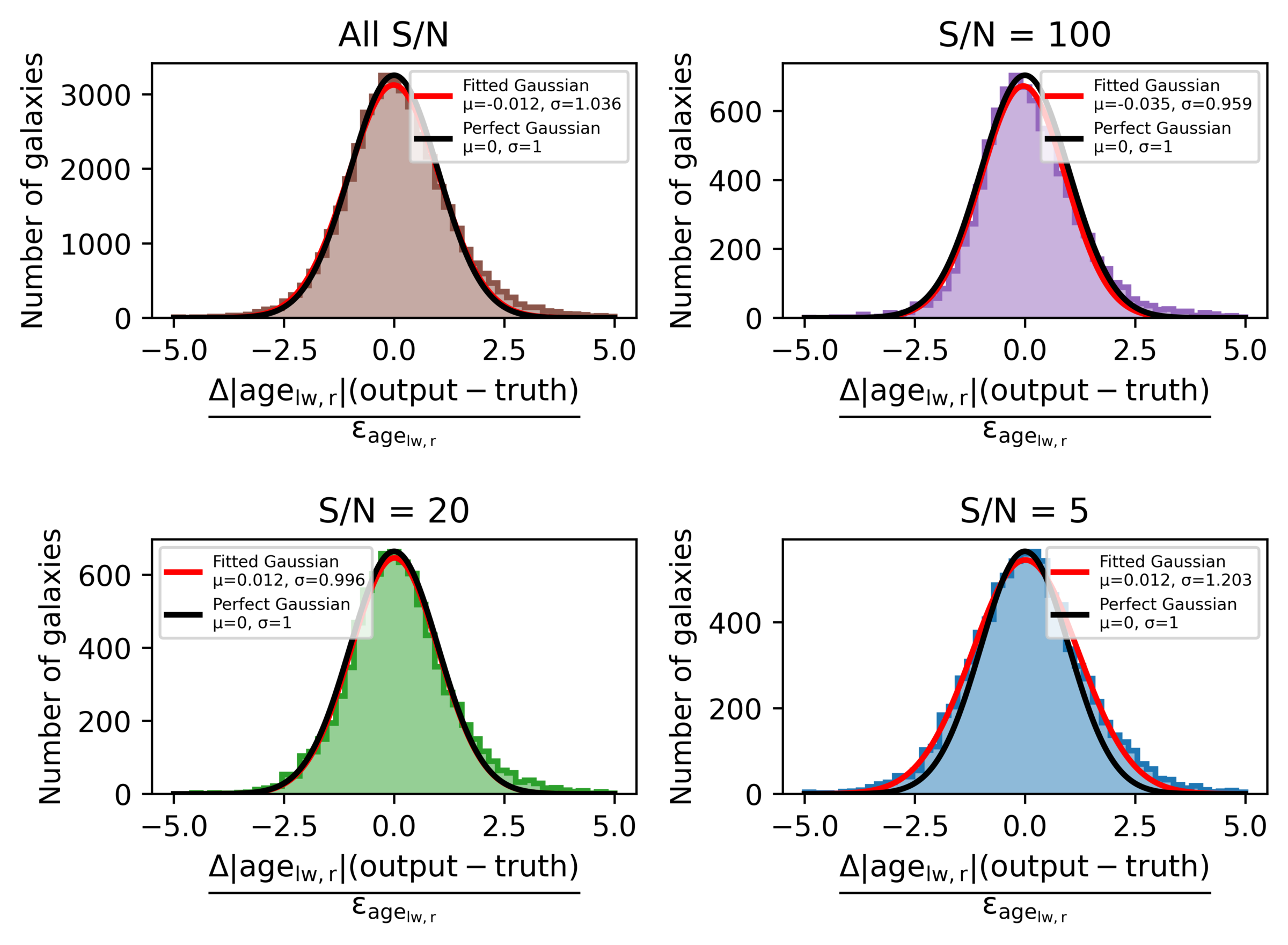}}
    \caption{Distribution of the standardised residuals for the light-weighted 
    age for 8293 galaxies representative of the dataset. These residuals are 
    computed as the ratio of the prediction error 
    $\log{\agelwr}_\mathrm{output} - \log{\agelwr}_\mathrm{truth}$ to the total 
    uncertainty. For perfectly calibrated uncertainties and unbiased 
    predictions, this distribution should follow a normal distribution 
    $\mathcal{N}(0,1)$ (black curve). The actual best-fitting Gaussian is 
    shown in red, with the corresponding parameters reported in the legend.}
    \label{fig:ratio_uncertainty}
\end{figure}

For illustration purposes, here we present the analysis for the light-weighted age as a representative parameter, for the 8293 galaxies of the test dataset.
In Fig. \ref{fig:ratio_uncertainty} we plot the distributions of standardised residuals (filled histograms) and the corresponding Gaussian fit (red curves), for the full sample and for three classes of S/N. As apparent from the comparison with the $\mathcal{N}(0,1)$ Gaussian (black curves), the distributions are in general close to the ideal case, with means consistent with 0 within $\lesssim 0.04$ in all cases, and overall $\sigma=1.036$. We note, however, that $\sigma$ systematically varies between 0.956 at S/N\,=\,100 and 1.203 for S/N\,=\,5, going through 0.996 at S/N\,=\,20. This indicates that \glycinn\ tends to overestimate the errors at high S/N and, vice versa, to underestimate errors at low S/N.

While the precise reasons for these S/N-dependent discrepancies are not fully identified, one contributing factor could be the single variance loss function used across all S/N levels during training, potentially leading to a compromise in uncertainty estimation at the extremes of the S/N range. This term enforces consistent predictions across S/N levels, improving accuracy but compressing the posterior width. A trade-off therefore exists between two goals: broad S/N robustness and faithful uncertainty calibration. In this work, we prioritise parameter recovery accuracy. Improving uncertainty calibration across all S/N regimes remains an open problem for future work. 

\begin{figure}
    \centering
    \resizebox{\linewidth}{!}{\includegraphics[angle=0]{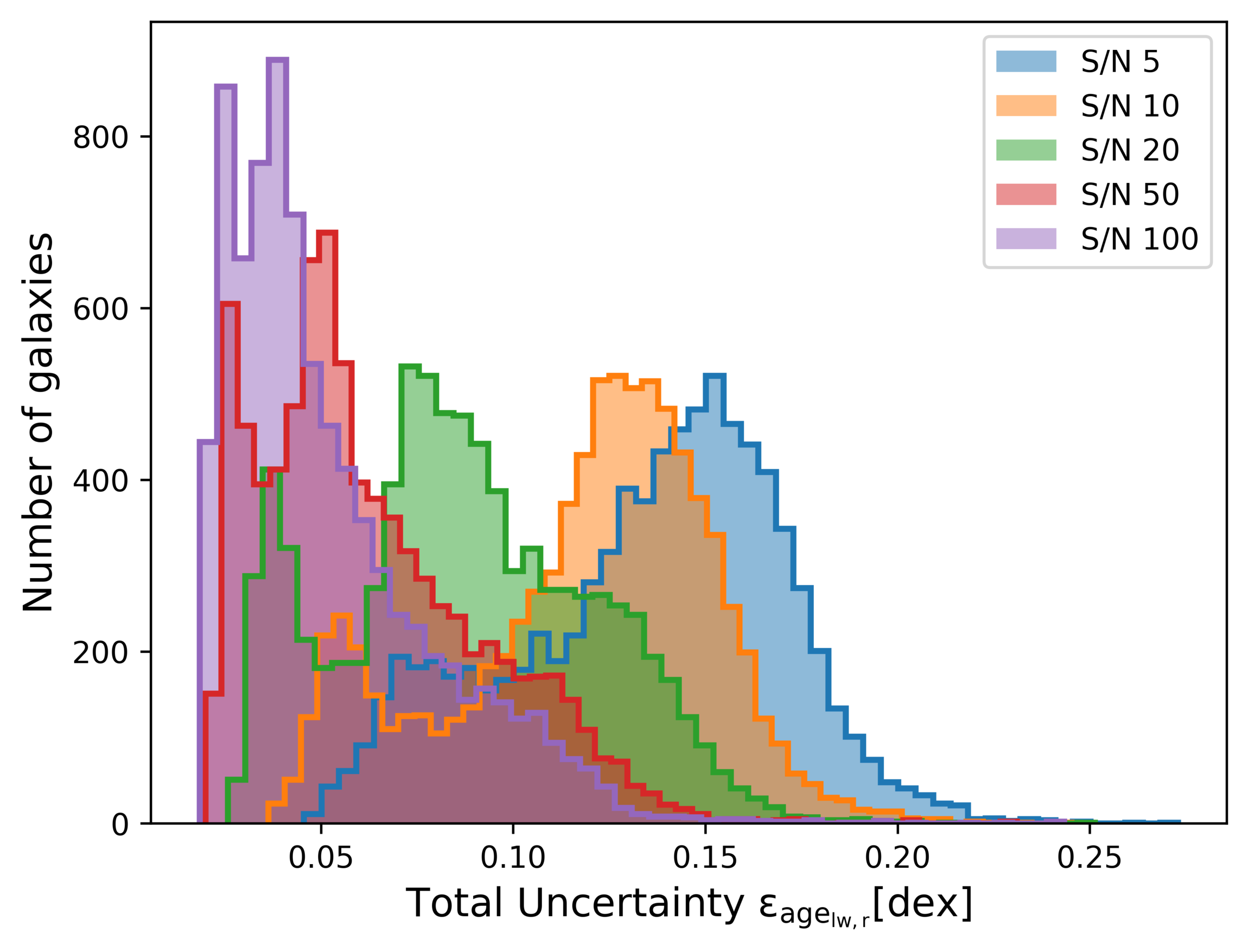}}
    \caption{Distributions of the total uncertainties estimated by \glycinn\ for the light-weighted age \agelwr\ (in dex), for five realisations of the 8293 models in the test set at different S/N (see legend).} 
    \label{fig:distri_uncertainty}
\end{figure}

Figure \ref{fig:distri_uncertainty} displays the distribution of uncertainty for light-weighted age for different S/N. Consistent with expectations, we observe an inverse correlation between uncertainty and S/N. However, the uncertainty distribution exhibits a distinct bimodal structure at low S/N. As S/N increases, both peaks shift towards zero, converging to a single peak as S/N\,=\,100 is approached. %As we show below, the lowest uncertainty mode corresponds to well-constrained cases, such as quiescent or very young and star-forming galaxies. Conversely, peaks at higher uncertainty values represent other, more ambiguous regions of the parameter space.
%Specifically, median uncertainties are approximately 0.05 at S/N\,=\,100, 0.06 at S/N\,=\,50, 0.08 at S/N\,=\,20, rising to 0.12 at S/N\,=\,10 and 0.14 at S/N\,=\,5.

\begin{figure}
    \centering
    \resizebox{\linewidth}{!}{\includegraphics[angle=0]{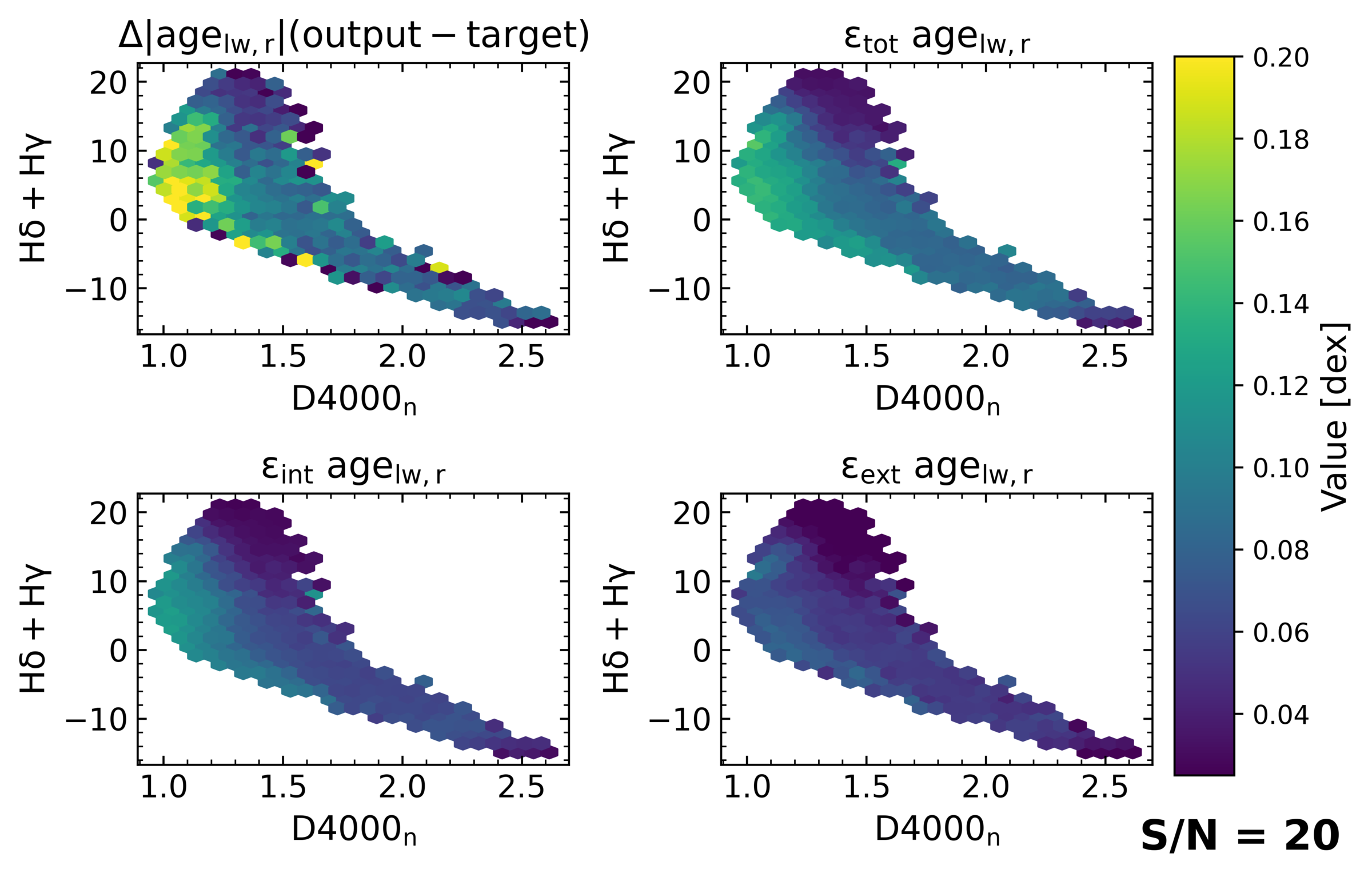}}
    \caption{Comparison of the different contributions to the \glycinn\ uncertainty budget at S/N\,=\, 20 for the inferred light-weighted age ($\mathrm{age_{lw\_r}}$), mapped onto the \HdHg\ versus \Dfourthn\ diagnostic plane. (a) Upper left: A-posteriori inference error. (b) Upper right: Total estimated uncertainty. (c) Bottom left: Internal uncertainty. (d) Bottom right: External uncertainty.} 
\label{fig:plane_uncertainty_idx}
\end{figure}

We investigate this behaviour by analysing the 2D distribution of uncertainties across the astrophysical diagnostic plane \Dfourthn\ versus \HdHg, in Fig. \ref{fig:plane_uncertainty_idx}. For illustration we show the case of $\mathrm{S/N\,=\,20}$, but we note that the observed trends remain qualitatively similar at other S/N levels, differing mainly in overall magnitude. The distributions in the total uncertainty (top panels, for the a-posteriori and the \glycinn estimates, respectively) highlights three distinct regions: one dominated by very young SP (low \Dfourthn\ and high \HdHg), one dominated by old SP (high \Dfourthn), and a `mixed zone' where both old and young SP significantly contribute to the emerging light (low \Dfourthn\ and intermediate \HdHg). Due to this complex superposition of different SPs, within the mixed zone properties are inherently very challenging to constrain, resulting in both the inference error and the total uncertainty being significantly larger than elsewhere. Further decomposing the total uncertainty into its internal and external components (bottom left and bottom right panels, respectively) , we observe that both contribute at broadly similar levels across most of the parameter space. However, the total uncertainty in the mixed zone is primarily driven by its internal component, consistent with the idea that this region of the parameter space is associated with larger degeneracies. Similar effects are observed for lower S/N, i.e. 10 and 5.

\begin{figure*}
\sidecaption
    %\centering
    \resizebox{0.70\linewidth}{!}{\includegraphics[angle=0]{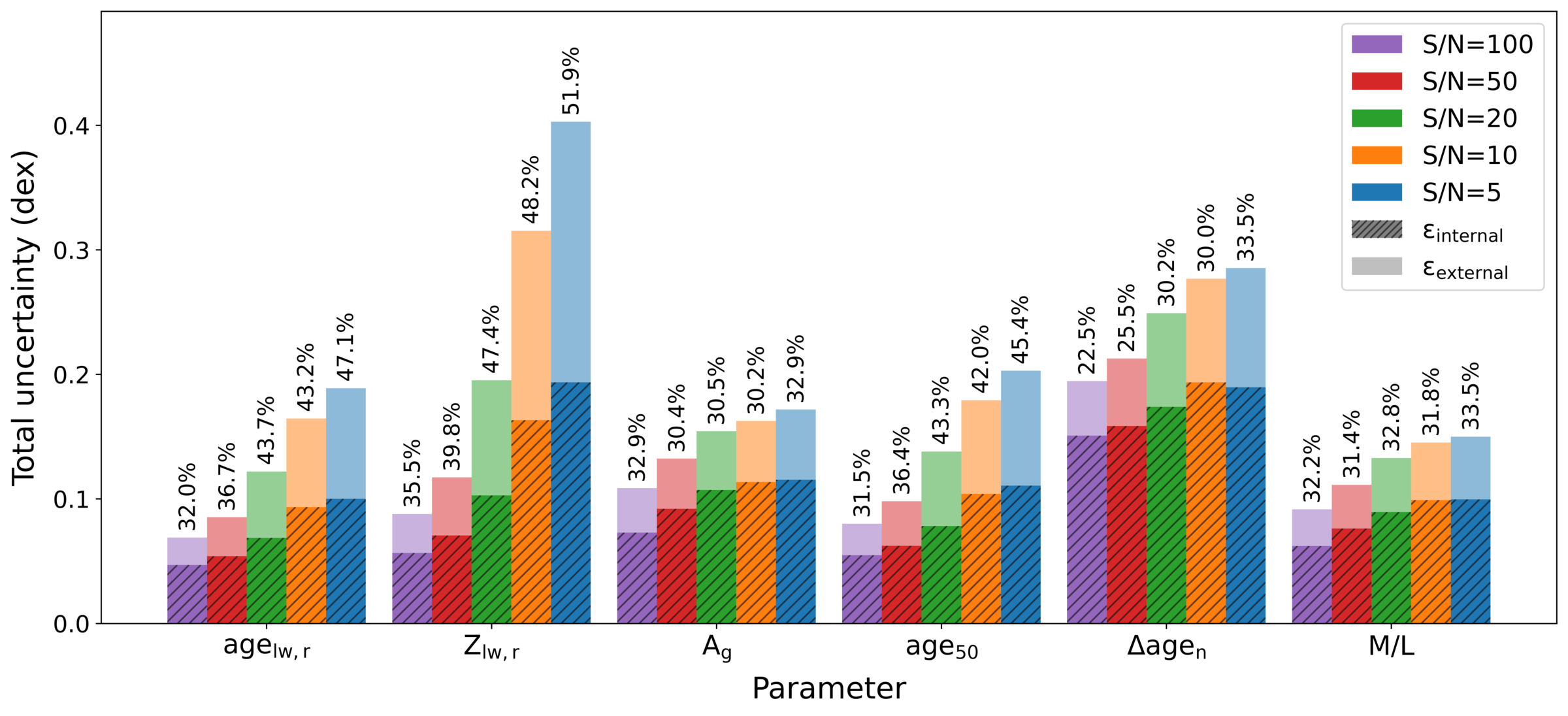}}
    \caption{Decomposition of total variance (in dex$^2$) estimated by \glycinn\ into internal (dark bars) and external (light bars) components, for each parameter and for five S/N (represented by different colours, see legend). The values above each bar represent the contribution of external uncertainty as a percentage of the total 
variance. The $\dagen$ long SFH subset restricts the parameter space to models with $\dagen \gtrsim -0.25$.}
\label{fig:uncertainty_bar}
\end{figure*}

Fig.~\ref{fig:uncertainty_bar} illustrates the decomposition of the 
total variance ($Var=\epsilon_{int}^2 + \epsilon_{ext}^2$) into its internal (bright bars) and external (pale bars) components. We observe that the contribution of external variance rises with decreasing S/N, as expected. However, this contribution and its dependence on spectral S/N differs for different parameters.

\Zlwr\ is the parameter that is most strongly affected by spectral S/N: its external uncertainty component is the largest at all S/N (ranging from 25\% to 56\% in variance) and its variation is the strongest. This indicates that there is indeed a wealth of information in the spectra that is useful to constrain the metallicity, but it is only accessible at high S/N. It must be noted, however, that the treatment of the metallicity is very simplified in our models (e.g., the pattern of the relative abundances of various elements is fixed, each generation of stars has a single $Z$, which is bound to increase in successive generations), therefore inducing a significant underestimate of the intrinsic degeneracies, hence of the internal uncertainties.

The age parameters (\agelwr\ and \ageL) are also significantly affected by external uncertainties, but these effects are much weaker than for \Zlwr, both in absolute terms and relative to the internal uncertainties. In general, we see that age estimates require much lower S/N with respect to metallicity for the same total variance. As already discussed in the previous Sect. \ref{sec:results1}, the estimate of \dagen\ is mostly limited by intrinsic SP degeneracies. In fact, in Fig. \ref{fig:uncertainty_bar} the internal contribution to variance is dominant at all S/N and the total uncertainty never drops below 0.15 dex. The \dagen\ bar plots in Fig.~\ref{fig:uncertainty_bar} further clarifies the interplay between SFH duration and noise. When restricted to long SFHs ($\dagen > -0.25$), the total variance drops substantially relative to the full $\Delta\mathrm{age}_n$ range, but only at $\mathrm{S/N} \geq 20$. Below this threshold, performance degrades similarly for both short and long SFHs. The external error fraction is consistently larger for long SFHs than for the full sample, reinforcing the conclusion that short-SFH recovery is fundamentally limited by intrinsic stellar-population degeneracies rather than observational noise. However, at $\mathrm{S/N} < 20$, external errors contribute a substantial share of the variance even for long SFHs. This indicates that characterising extended star-formation histories requires robust detection of fine spectral features, which low-S/N data cannot provide. 

$A_g$ and $M/L$ exhibit a low and stable variance fraction due to external uncertainties of 18--23\%, with a very mild dependence on spectral S/N.
As we show in the next section~\ref{subsec:saliency}), this follows from these two quantities being strongly affected by photometric constraints (which we assume not to depend on spectroscopic S/N) in addition to spectroscopic constraints.

We note that for all quantities the internal variance (not only the external one) does significantly depend on spectral S/N, a fact that is connected to the training strategy including perturbed datasets and to the way errors amplify internal degeneracies.\footnote{\cite{candebat2024} observed a similar effect when training with only the likelihood term, but that was dominated by training set inhomogeneity; our homogeneous training distribution makes this dependence clearer (see Appendix \ref{sec:app:idx}).}

Fig.~\ref{fig:uncertainty_bar} also provides useful indications to convert internal uncertainties into total uncertainties. In fact, while internal uncertainties can be computed by sampling the latent space in a relatively cheap way, estimating external uncertainties requires making very expensive estimates of the physical parameters for Monte Carlo realisations of the observational datasets, which can quickly become computationally prohibitive.

\subsection{Interpreting the results via saliency maps}
\label{subsec:saliency}
We use saliency mapping \citep{simonyan2014} to determine the importance of spectral features and photometric bands in the inference of SP parameters. A saliency map is computed by taking the gradient of the neural network's output score with respect to the input spectral channels, showing how small changes at each channel would affect the neural network's prediction. The magnitude of the gradients is effectively a measure of the network response sensitivity to each input channel. The computation involves back-propagation from the output layer to the input layer. 

Mathematically, for an input spectrum \( \mathbf{x} \),\footnote{Here by spectrum we refer to the array of all flux channels, including the photometric ones.} the saliency map \( S \) is defined as \( S = \left| \frac{\partial f(\mathbf{x})}{\partial \mathbf{x}} \right| \), where \( f(\mathbf{x}) \) is the network's output. To enhance interpretability, gradients are then aggregated with a median operation across the test set to highlight regions of highest influence over all spectra. This reveals which absorption features the neural network prioritises, enabling validation against known astrophysical diagnostics.\footnote{As explained in Sect. \ref{subsec:data_preproc} the spectral regions corresponding to \CaHK\ and \NaD\ are neglected in our default model. In Appendix \ref{sec:app:saliency_map_CaNa} we show the effect of including them among the spectral constraints.}

\begin{figure*}
    \centering
    \resizebox{0.95\linewidth}{!}{\includegraphics[angle=0]{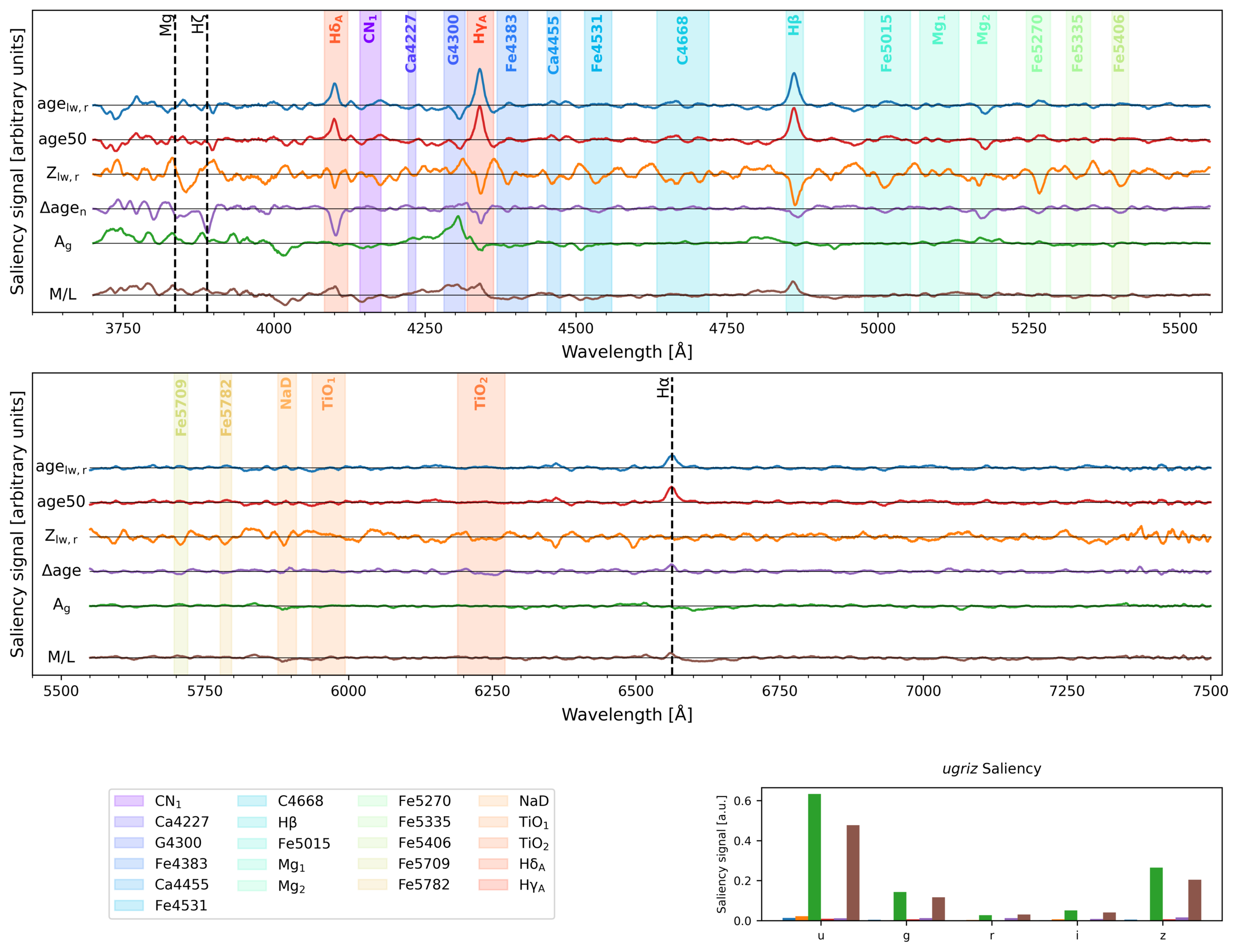}}
        \caption{Interpretability analysis of \glycinn's inference process via 
saliency maps, for S/N\,=\,20. The top and middle panels show the saliency of individual 
spectral pixels for the inference of each of the six SP parameters (coloured 
lines, see legend), with shaded vertical regions highlighting the spectral 
windows of selected Lick indices. The bottom right panel shows the relative 
importance of the broadband photometric bands ($u$, $g$, $r$, $i$, $z$), 
which contribute significantly only to the inference of $A_g$ and $M/L$ (green and brown bars, respectively).}
    \label{fig:saliency_map}
\end{figure*}

In Fig. \ref{fig:saliency_map} we show the saliency maps of all stellar population parameters for all spectra in the test set. We also highlight the location of various Lick indices \citep{Trager1998}, a standard set of narrow-band spectrophotometric indices measuring the strength of specific absorption features sensitive to stellar population age, metallicity, and chemical composition. In addition (bottom right panel) we also display the saliency signal for the five SDSS photometric bands.

The age parameters (\agelwr\ and \ageL) display the most prominent peaks in saliency around the 4000~\AA\ break and the Balmer absorption lines (e.g., $\mathrm{H\delta}$, $\mathrm{H\gamma}$, $\mathrm{H\beta}$). These features are well-known diagnostics of stellar age. Nonetheless, smaller peaks are visible in correspondence to metal absorptions (most notably Mg$_2$, Fe5270, G4300, Ca4227). This is an effect of the well-known age--metallicity degeneracy, whereby it is not possible to reliably constrain the age of a SP unless constraints are given on its metallicity.

Metallicity exhibits the most significant saliency across a broad range of metal features, including calcium (e.g., Ca4227, Ca4455), magnesium (Mg$_2$ and Mg$_b$, located around $\approx 5177$~\AA), and iron (Fe4383, Fe5270, Fe5406, and Fe5782). Notably, peaks in the metallicity saliency are located also in correspondence of the Balmer lines, as a consequence of the age--metallicity degeneracy discussed above. Interestingly, the features with the most prominent saliency in metallicity are typically much weaker than those with the highest age saliency. This explains why metallicity estimates are much more sensitive to spectral S/N than age estimates, as discussed above.

Consistently with astrophysical expectations, the attenuation parameter ${A_{g}}$ displays sensitivity to both the broad spectral shape, provided by the photometry, and to absorption features, particularly the Balmer lines. This is expected because at fixed stellar population properties, the attenuation essentially impacts the shape of the continuum only. However, the spectral shape alone cannot constrain the attenuation, because of the degenerate effects of both dust and stellar populations properties, especially age. Hence the specific constraints on age and metallicity provided by absorption lines are needed besides the photometric bands in order to constrain the attenuation.
The saliency maps shows that the cINN actually leverages the full information from both sides.
Similarly, the mass-to-light ratio ($M/L$) exhibits strong dependencies on both absorption features and photometric bands. This stems from $M/L$ depending in a degenerate way from dust attenuation and stellar population properties (chiefly mean stellar age).
We note that among the photometric bands, the highest saliency signal pertains to the extreme bands and decreases to almost null for the central $r$-band. This is a mere consequence of the SED being normalised when observations and models are confronted, so that the central pass-band carries essentially no signal by construction.

The saliency map for \dagen\ reveals a distinctive and somewhat complex pattern. Notably, spectral features that exhibit positive saliency for age estimations (e.g., the 4000 \AA\ break or certain metal lines that strengthen with age) tend to show negative saliency for \dagen.
In addition, \dagen\ is also sensitive to some features in the bluest wavelength domain (<4250~\AA). Based on identifications from \cite{Seven2005}, we tentatively attribute some of these features to $H\zeta$ (3889~\AA) and MgI (3836~\AA).

The saliency maps reveal that photometric data are crucial to constrain dust attenuation ($A_{g}$) and mass-to-light ratio ($M/L$) only, while all other parameters are mainly constrained by absorption features. 
In Appendix \ref{sec:sub_sec_saliency_snr5}, we additionally discuss the saliency map at low S/N. Due to the noise, fewer spectral features can be exploited by the network and photometry becomes a more significant source of information for all parameters.

\subsection{Effect of velocity dispersion $\sigma_{v}$}

\begin{figure}
    \centering
    \resizebox{\linewidth}{!}{\includegraphics[angle=0]{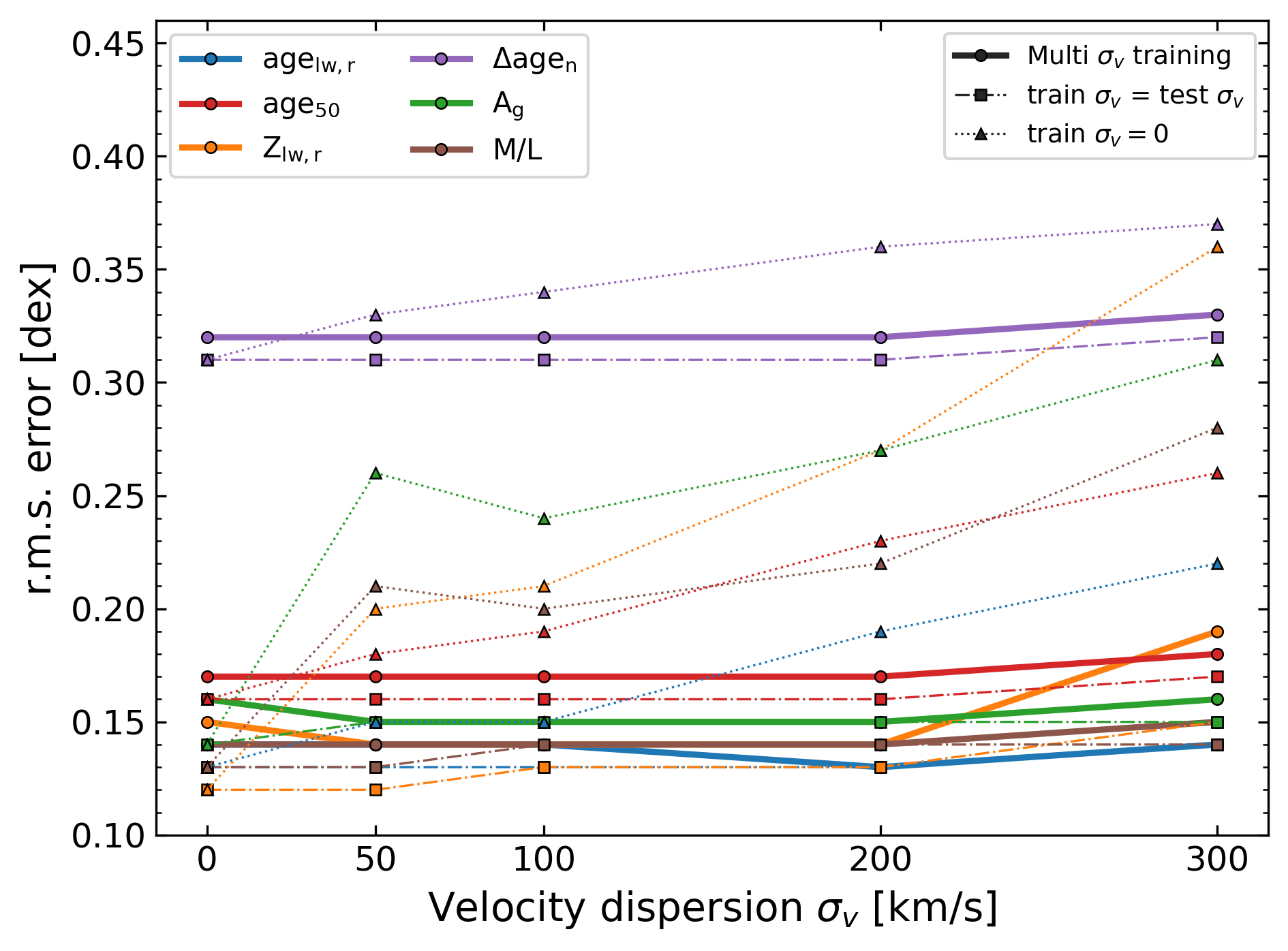}}
    \caption{Dependence of inference accuracy on velocity dispersion $\sigma_v$ for the six stellar population parameters inferred by the \glycinn\ network at S/N=20(line colours according to the legend). Accuracy is measured as by computing the standard deviation of the predictions with respect to the input values (in log scale). Three training strategies for \glycinn are compared: training on a mixed sample spanning multiple velocity dispersions (dots, solid lines; this paper); training and testing on a single, fixed velocity dispersion (squares, dash-dotted lines); and training with no velocity broadening, then testing on spectra with varying velocity dispersion (triangles, dotted lines).}
    \label{fig:sigma_v}
\end{figure}

Velocity dispersion broadens the absorption lines in galaxy spectra, smearing spectral features and blending adjacent lines together, thereby degrading the information content available for inference. Figure~\ref{fig:sigma_v} presents the results of different tests at S/N$=20$ for varying values of $\sigma_v$. Circles with solid lines show the accuracy of \glycinn\ trained on a sample spanning multiple velocity dispersions. Squares with dash-dotted lines show the performance of \glycinn\ models trained and tested on a single, specific velocity dispersion. Finally, triangles with dotted lines show the performance of a \glycinn\ model trained with no velocity broadening at all and subsequently tested on simulated spectra with varying velocity dispersion. The results show that the multi-$\sigma_v$ model generalises well: compared to the dedicated, $\sigma_v$-specific models, it exhibits only a modest average decrease in accuracy of $\sim0.01$~dex across all parameters. The only exception is \Zlwr, for which dedicated models actually achieves a slightly better accuracy than the multi-$\sigma_v$ model, with an improvement of 0.02~dex at $\sigma_v=0$~km\,s$^{-1}$ and 0.03~dex at $\sigma_v=300$~km\,s$^{-1}$.

On the contrary, the domain gap is very significant when the network is trained exclusively on idealised, dispersion-free spectra. In this case, the accuracy decreases systematically with increasing velocity dispersion. \Zlwr is the parameter most strongly affected, with its r.m.s. error growing from 0.12~dex (no velocity broadening) to 0.36~dex at $\sigma_v=300$~km\,s$^{-1}$ at S/N$=20$. This is consistent with the saliency maps of Fig.~\ref{fig:saliency_map}, which show that the inference of \Zlwr relies heavily on a combination of thin metal lines (iron, magnesium) that are particularly sensitive to line broadening. \Zlwr is not the only parameter affected: errors also increase substantially between $\sigma_v=0$~km\,s$^{-1}$ and $\sigma_v=300$~km\,s$^{-1}$ for \ageL ($+63\%$), \agelwr ($+69\%$), $M/L$ ($+115\%$), and $A_g$ ($+121\%$). The only parameter that does not evolve significantly is \dagen, whose error only increases from 0.31~dex to 0.37~dex. Furthermore, the bias of the inference also increases with velocity dispersion, reaching values as large as 0.23~dex for \agelwr, 0.26~dex for \ageL \ and $A_g$, and even $-0.52$~dex for \Zlwr\ at $\sigma_v=300$~km\,s$^{-1}$.

In summary, at S/N$=20$, \glycinn trained on a sample of different $\sigma_v$ achieves competitive accuracy compared to $\sigma_v$-specific trained models. However, applying  these specific models to a different velocity dispersion than the one it was trained on significantly decreases the accuracy.

\subsection{Benchmarking SBI algorithm with Bayesian methods}
\label{sec:sub_sec_benchchmark}
We now compare \glycinn\ with the classical Bayesian algorithm \texttt{BaStA} 
applied to spectral indices on the same dataset, to demonstrate the advantage 
of exploiting the full spectral information content, which is computationally 
tractable with machine learning, but prohibitive for traditional Bayesian 
methods. BaStA rely on compressing spectral information into a small set of calibrated absorption-line indices complemented by broad-band photometry. A Bayesian framework marginalises over a library of up to 500,000 pre-computed composite stellar population models. For each model, the likelihood follows from a standard $\chi^{2}$ comparing observed and predicted indices and photometry, normalised by observational uncertainties. Spectral resolution, velocity dispersion, and cosmological band shifts are applied directly to the model predictions before comparison. The posterior probability distribution of each physical parameter is obtained by marginalising over all others. Parameter estimates correspond to the posterior median, with uncertainties from the 16th–84th percentile range.

Table~\ref{tab:param_models} shows that \glycinn\ achieves competitive or 
superior accuracy across the full parameter space at all S/N, with 
particularly strong gains at high S/N. Since performance varies across 
the parameter space (Sect.~\ref{sec:results_perf_idxplanes}), we analyse the differences on the index diagnostic planes introduced in the previous sections.

\begin{figure}
    \centering
    \resizebox{\linewidth}{!}{\includegraphics[angle=0]{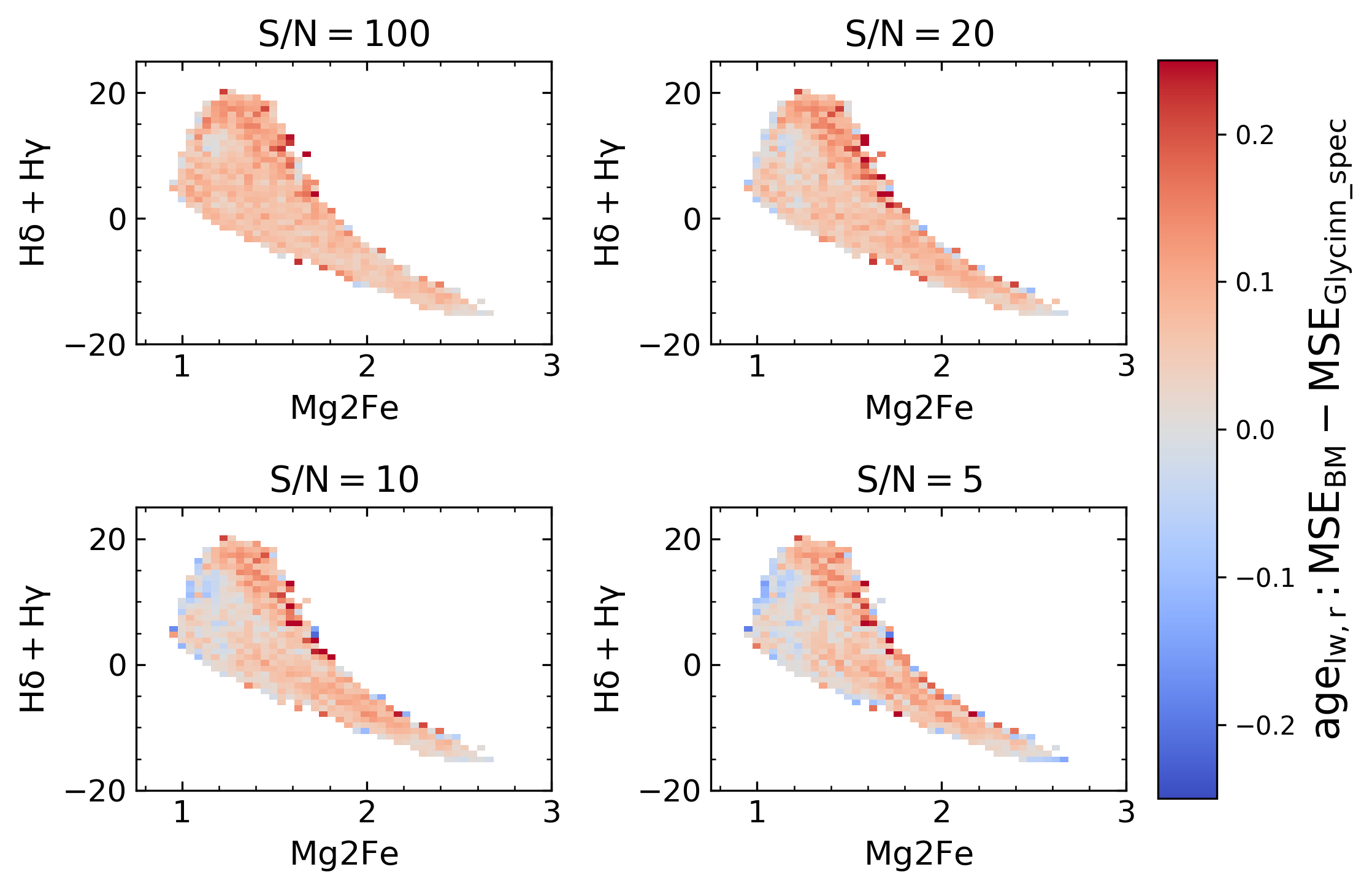}}
    \caption{Difference in total inference error (MSE) on $\log\agelwr$ between \texttt{BaStA} and \glycinn, averaged across the age-diagnostic plane \HdHg\ versus \Dfourthn, for four S/N values (one per panel). Positive values indicate superior \glycinn\ performance.}
    \label{fig:hdhgd4000comp}
\end{figure}

\begin{figure}
    \centering
    \resizebox{\linewidth}{!}{\includegraphics[angle=0]{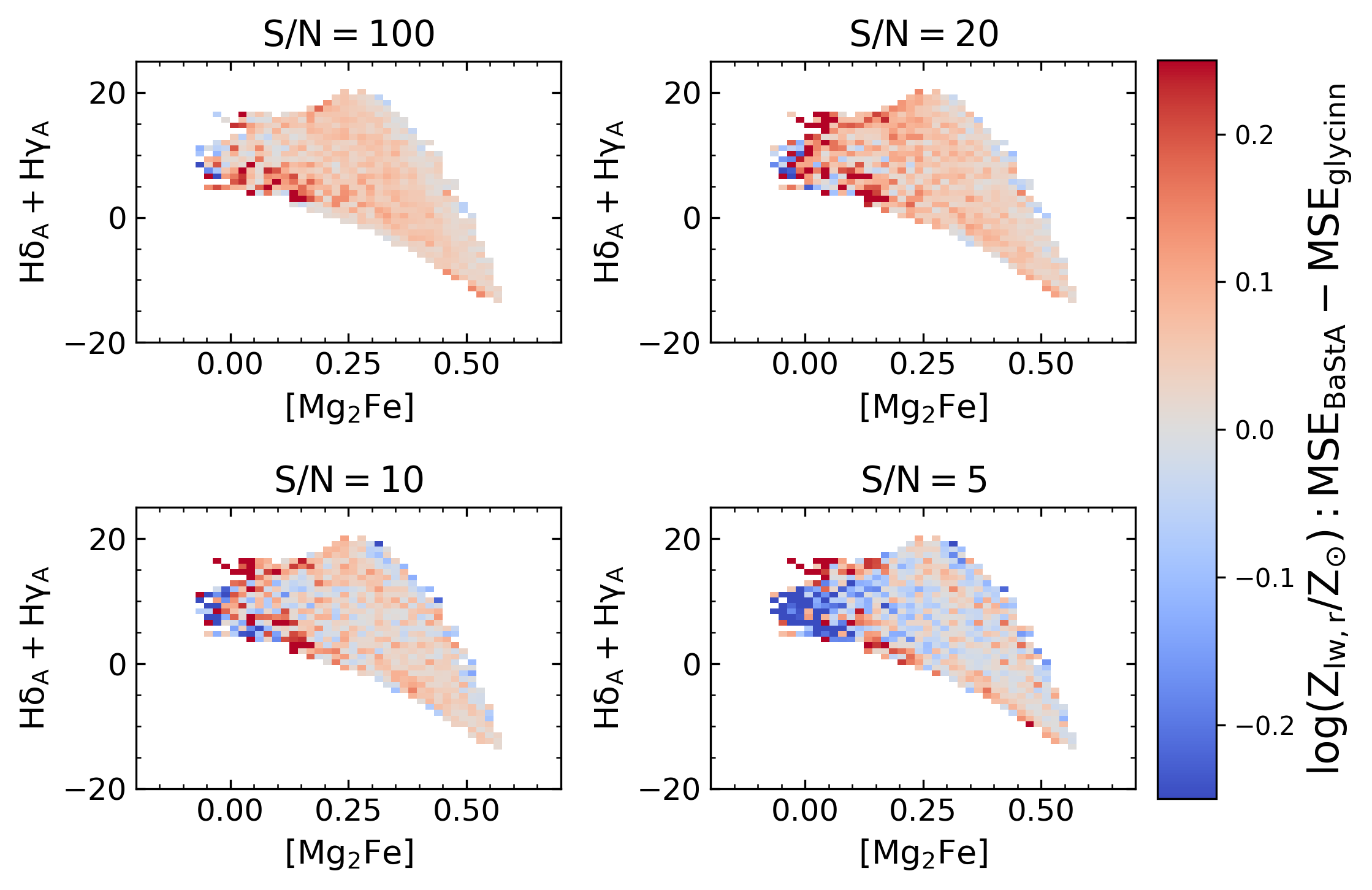}}
    \caption{Difference in total inference error (MSE) on $\log\Zlwr$ 
between \texttt{BaStA} and \glycinn, averaged across the age-diagnostic plane 
\HdHg\ versus \MgtwoFe, for four S/N values (one per panel). Positive values 
indicate superior \glycinn\ performance.}
    \label{fig:hdhgmg2fecomp}
\end{figure}

Figs.~\ref{fig:hdhgd4000comp} and~\ref{fig:hdhgmg2fecomp} show the error difference $\mathrm{MSE}_{\mathrm{BaStA}} - \mathrm{MSE}_{\mathrm{cINN}}$ (in dex) for age and metallicity across the two planes. For age (Fig.~\ref{fig:hdhgd4000comp}), at S/N\,=\,100 we observe positive values over the entire space, confirming \glycinn's broad superiority at high S/N. As S/N is decreased, the differences reduce. At S/N\,=\,20 \texttt{BaStA}  outperforms \glycinn\ in a limited region of low \Dfourthn\ and intermediate \HdHg; this region expands towards higher \Dfourthn\ as S/N further decreases, eventually coinciding with the low-accuracy region of Fig.~\ref{fig:indices_diagram} at S/N\,=\,5. This suggests that \glycinn\ is more sensitive to S/N when resolving spectral degeneracies.

For metallicity (Fig.~\ref{fig:hdhgmg2fecomp}), \glycinn\ outperforms \texttt{BaStA} across the entire plane at S/N\,=\,100. At S/N\,=\,20, \texttt{BaStA} gains an advantage only for extremely metal-poor galaxies. As S/N decreases further, this advantage extends across the low-metallicity 
regime, until \texttt{BaStA} performs on par with \glycinn  over the remainder of the plane at S/N$=5$.

The superior performance of \glycinn\ stems directly from its use of the full spectrum rather than a limited set of indices. To verify this, we trained a simplified version, \glycinn\texttt{\_idx}, on the same spectral indices used 
by \texttt{BaStA} instead of the full continuum-normalised spectrum. This yields reduced accuracy relative to \glycinn\ for all parameters, and \texttt{BaStA} itself outperforms \glycinn\texttt{\_idx}. 
In fact Bayesian methods can be competitive when both approaches share the same feature set. A Multi-Layer Perceptron trained on the same indices achieves accuracy comparable to \texttt{BaStA}, further confirming that \glycinn's advantage lies in the richer information content of the full spectrum, not in any inherent superiority of neural networks over Bayesian inference. Traditional Bayesian methods could in principle match this performance on the full spectrum, but at prohibitive computational cost (e.g.\ \citealt{csizi_2024} reported 14~CPU-hours per galaxy with \texttt{Prospector} for 6 SFH parameters), whereas \glycinn\ delivers the full posterior distribution with 250 samples in 1.97~s on an NVIDIA RTX~4090.
\subsection{Applying \glycinn \ to real spectra}

Neural networks are statistical models optimised on a specific training set, and they implicitly assume that the data they will be applied to follow the same distribution. In practice, they may learn spurious correlations, i.e. patterns that hold in the training data but are not causally related to the task. When the data at deployment differ from the training data, even in seemingly minor ways, these correlations can break and performance can drop significantly. This \emph{domain gap} is a major concern in SBI, where networks are trained on simulations and then applied to real observations.

In SBI, a domain gap arises whenever the simulated training data fail to represent real observations. This can happen for several reasons: (i) observational artefacts, such as foregrounds, contaminants, and instrumental systematics, may be missing from the simulations; (ii) the noise model may be oversimplified compared to real noise, which is often non-Gaussian and correlated; (iii) the forward model may rely on simplified physics, approximations, or incorrect assumptions; (iv) the prior may be misspecified, so that the true parameters lie in regions that were rarely or never simulated. In the latter case the network must extrapolate, and neural networks are unreliable outside their training distribution. In all cases, the network can learn simulator-specific features or spurious correlations, leading to biased or overconfident posteriors on real data.

To mitigate (i), we perturbed the training spectra with random Chebyshev polynomials that mimic flux-calibration errors (Sect.~\ref{subsec:data_preproc}). Regarding (ii), we assumed Gaussian noise uncorrelated between spectral channels, which remains a simplification. We partly addressed (iii) and (iv) by building a flexible model library with multiple SSPs and bursts, and by masking spectral features that the forward model reproduces poorly, such as Ca\,H and K (Sects.~\ref{sec:app:mod_library} and \ref{subsec:data_preproc}). Moreover, we trained on a large set of simulations covering the parameter space without imposing astrophysical correlations a priori (e.g. between age and metallicity), so that such correlations can be measured without bias (Sect.~\ref{distri_params}). Nonetheless, two major sources of domain gap remain: emission lines from the ionised interstellar gas, and element abundance ratios departing from the solar-scaled pattern in stellar atmospheres. Possible strategies to handle emission lines are discussed in Sect.~\ref{subsec:limitations}.

\begin{figure}
    \centering
    \resizebox{\linewidth}{!}{\includegraphics[angle=0]{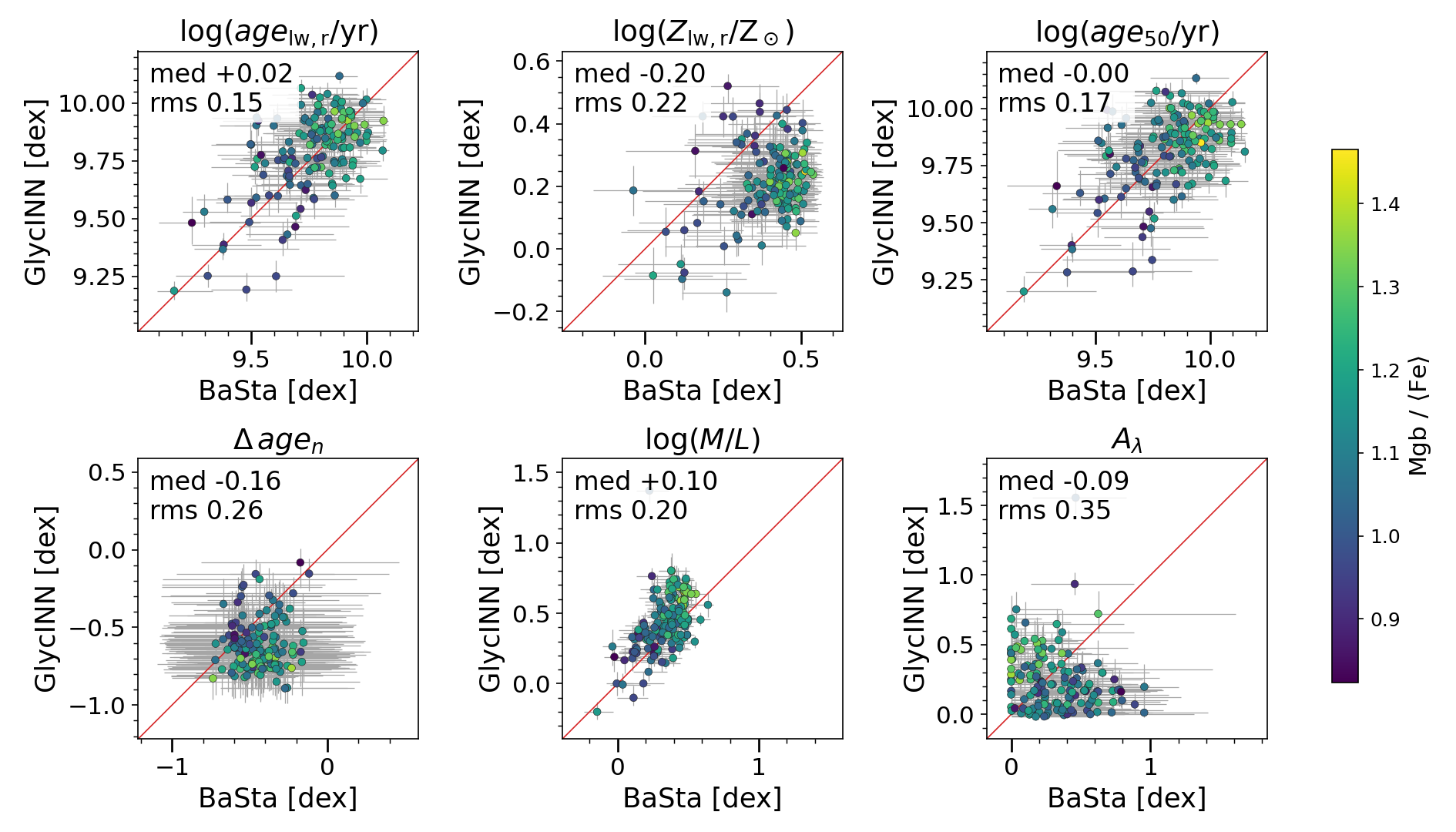}}
    \caption{\glycinn\ versus \texttt{BaStA}\ estimates for 150 SDSS passive ETGs without emission lines. The red line is the one-to-one relation and the grey bars are the uncertainties. ``med'' and ``rms'' give the median offset (\glycinn\ $-$ \texttt{BaStA}) and the r.m.s.\ scatter of the differences, in dex. The galaxies are colour-coded by the ratio $\mathrm{Mg_b}/\langle\mathrm{Fe}\rangle$, a proxy for [$\alpha$/Fe].}
    \label{fig:real_gal}
\end{figure}

Here we assess domain-gap effects other than emission lines by applying \glycinn\ to a sample of 150 SDSS spectra of passive early-type galaxies (ETGs) with no detectable emission lines\footnote{The spectra originate from the MPA-JHU reduction \citep{Brinchmann2004}, kindly provided by A.R. Gallazzi. BaStA estimates of stellar population parameters are drawn from the catalogues of \cite{mattolini+2025} in the version without aperture corrections (see also documentation on \href{https://www.basta.inaf.it}{https://www.basta.inaf.it}).}. Their S/N ranges from 16.4 to 69.7, with a median of 39.8. We adopt \texttt{BaStA} estimates as a benchmark. The comparison between the two sets of inferences is shown in Fig.~\ref{fig:real_gal}. Overall, the two methods agree well for \ageL, \agelwr, and $M/L$. For \dagen, the large uncertainties associated with the old ages of ETGs prevent us from going beyond a general agreement within the error bars (see the discussion in Sect.~\ref{sec:results1} on degeneracies in the early phases of the SFH due to poor time resolution).

The most interesting effect concerns \Zlwr, which \glycinn\ underestimates by 0.2\,dex (median) relative to \texttt{BaStA}. This is most likely a manifestation of the domain gap between our spectral models, which assume solar-scaled abundances, and ETG spectra, which are well known to be $\alpha$-enhanced (or, equivalently, Fe-depleted relative to $\alpha$ elements, Mg in particular). \texttt{BaStA} copes with this mismatch by using as observational constraints composite Mg--Fe indices, whose strengths are known to be negligibly affected by $\alpha$-enhancement. In contrast, \glycinn\ has no reason to combine Mg and Fe features, since it was trained on a single solar-scaled abundance pattern, and Mg and Fe features condition the network independently. In an $\alpha$-enhanced spectrum, Fe features are weaker at fixed total metallicity and thus resemble lower-metallicity models in the training set. Since Fe features are far more numerous than Mg features (see, e.g., Fig.~\ref{fig:saliency_map}), \glycinn\ is driven towards lower metallicities. This interpretation is supported by the correlation, visible in Fig.~\ref{fig:real_gal}, between the relative metallicity bias and $\mathrm{Mg_b}/\langle\mathrm{Fe}\rangle$ (data-point colour), used as a proxy for $\alpha$-enhancement.

$A_g$ also shows a significant scatter and bias; however, given the uncertainties, the estimates from the two methods remain compatible. The relative offset appears to correlate with $\mathrm{Mg_b}/\langle\mathrm{Fe}\rangle$. Since $A_g$ is constrained largely by the photometry (Sect. \ref{subsec:saliency}), we suspect a domain gap in the photometric inputs. However identifying its origin more precisely would require an in-depth analysis that properly accounts for the degenerate effects of all physical parameters on the photometry, which is well beyond the scope of this paper.

\subsection{Limitations and future work}
\label{subsec:limitations}
We acknowledge several important limitations in this analysis. 

First, as discussed in previous sections, the model spectra used for testing do not fully capture the complexity of real stellar populations, particularly regarding the metallicity distribution function and detailed abundance patterns. This limitation is especially relevant for full-spectrum methods: while index-based approaches can select specific spectral regions with different sensitivities to individual metal abundances or combine indices to tune their sensitivity, full-spectrum methods require comprehensive modelling of all abundance effects simultaneously, which is hardly feasible given current stellar population synthesis capabilities. 

Second, to improve accuracy, particularly at low S/N, we use a regularisation loss that encourages consistent accuracy across the S/N range. However, this gain in accuracy appears to come at the cost of a misestimated posterior at both low and high S/N. In other words, a trade-off must be made between accuracy and an exact posterior.

Third, we do not account for emission-line contamination. Because \glycinn is trained exclusively on continuum spectra, emission lines would be catastrophic for accurate inference: the network would apply its learned weights to flux values orders of magnitude larger than those seen during training, driving the inference far outside its valid domain. To use \glycinn with all types of galaxies, emission lines must therefore be isolated and removed beforehand. This can be achieved with classical methods such as \texttt{pPXF}, which fits the observed spectrum with an optimal linear combination of stellar templates; subtracting this best-fit continuum from the observed spectrum then isolates the emission-line component \citep{vanderwel}, leaving a clean, emission-free continuum suitable as input to glycinn. An alternative is to address this issue with machine learning. Using neural networks to clean SDSS spectra is not a new idea: \cite{scourfield2023} employed a Variational AutoEncoder (VAE) to denoise noisy spectra, improving the accuracy of downstream parameter inference (namely, the mass–metallicity relation). VAEs and related architectures have also been used to reduce the dimensionality of galaxy spectra to as few as 4 \citep{iwasaki2023}, 5 \citep{popcosmos}, or 6 \citep{2023Melchior} latent dimensions. Notably, \cite{iwasaki2023} found that varying only two of their four latent dimensions modulates emission-line intensity without affecting the continuum shape — a property that could be directly exploited to suppress emission lines before feeding spectra into \texttt{GlycINN}. Finally, the emergence of foundation models for astrophysics, such as AION-1 \citep{aion-1}, trained in part on SDSS spectra, offers a promising avenue: such models have shown strong performance on downstream tasks with minimal fine-tuning. This suggests a further strategy, in which a foundation model could be fine-tuned on simulated spectra pairs, with and without emission lines, to learn a mapping from contaminated to line-free spectra.

Fourth, \texttt{GlycINN} is currently restricted to SDSS-like, redshift-zero spectra. Extending it to other instruments would require retraining, since our architecture does not rely on transformers, which could otherwise learn representations more readily transferable across instrument configurations\citep{audenaert}. Redshift, however, is easier to address: our first layers are convolutional, and thus translation-equivariant, giving some robustness to the small wavelength shifts caused by low redshift, where redshift acts as a simple shift. This robustness would not hold at significant redshifts; extending the method would still require retraining on redshifted simulated spectra.

These limitations mean that the performance on real observational data may differ from our results on simulated spectra, and systematic errors from forward model misspecification should be expected.

\section{Conclusions}\label{sec:section_5}
\label{sec:conclusion}

In this paper we presented \glycinn, a novel conditional Invertible Neural Network (cINN) trained via Simulation-Based Inference to rapidly infer stellar population properties from SDSS-like spectra. This cINN approach not only provides parameter estimates, but also quantifies the associated uncertainties. A key aspect of our training strategy involved introducing perturbations designed to minimise discrepancies in estimation accuracy across a wide range of signal-to-noise ratios (S/N), ensuring robust performance under various observational conditions. Our results demonstrate the cINN's capability to process spectroscopic data at significantly faster rates than traditional methods, while also offering interpretable insights into its decision-making process.

Our key findings are summarised as follows:
\begin{enumerate}
\item \glycinn\ consistently demonstrates the feasibility of building and training a cINN to deliver overall parameter recovery performance that is competitive with traditional Bayesian methods. By leveraging the full spectral information at S/N\,=\,20, the average stellar age and metallicity, the optical dust attenuation, and the mass-to-light ratio are recovered with r.m.s. errors of less than 0.17 dex overall. Variations in performance are observed across the parameter space, which can be explained by different degrees of physical degeneracy(see Fig. \ref{fig:results_snr_20}). A more detailed characterisation of the SFH, as provided by its age-normalised duration \dagen, proves more challenging and is only possible in certain regimes (Sect. \ref{sec:results1}).

\item \glycinn\ performance correlates positively with spectral S/N (Fig. \ref{fig:sigma_wrt_snr}). Notably, section \ref{sec:results1} demonstrates that errors typically scale as $\sim (S/N)^{-0.21}$, highlighting that the main limiting factor at high S/N is degeneracy in stellar population spectra rather than observational noise. We note that S/N affects \Zlwr\ more heavily than other parameters.

\item \glycinn\ provides internal errors based on latent space sampling. Additionally, external errors due to observational uncertainties can be evaluated using Monte Carlo resampling of the data. We showed that the combined total uncertainties are roughly consistent with the a-posteriori estimated error distribution, with a slight tendency to overestimate errors at high S/N ($\gtrsim 50$) and underestimate them at low S/N ($\lesssim 10$) as seen in Fig. \ref{fig:ratio_uncertainty}. In most cases, internal errors contribute most of the variance and dominate at high S/N (see Fig. \ref{fig:uncertainty_bar}). However, for age and especially for metallicity, a substantial contribution from external errors is observed at S/N\,$<50$ (Sect. \ref{sec:subsec_result_uncertainty}).

\item Using saliency maps (Sect. \ref{subsec:saliency}) we demonstrated that \glycinn\ utilises spectral features distributed across the entire optical range, assigning greater weight to features long known to carry crucial information about stellar population parameters, such as the Lick indices. This confirms that the network relies on physically meaningful information rather than spurious correlations (Fig. \ref{fig:saliency_map}).

\item A direct comparison with inferences based on selected spectral indices and photometric bands (Sect. \ref{sec:sub_sec_benchchmark}) ---using both traditional Bayesian methods (\texttt{BaStA}) and a modified version of \glycinn---shows that exploiting the full spectrum enables significantly more accurate estimates of stellar population parameters, while the use of a cINN does not substantially improve the accuracy relative to traditional Bayesian inference (the latter being marginally better).
\end{enumerate}

In this work we demonstrated that a cINN can effectively leverage the full spectral information to provide physical stellar population estimates with processing speeds that far surpass those of traditional Bayesian codes. This capability is crucial given the advent of new astronomical instruments poised to generate a deluge of spectroscopic data. However, such powerful tools require parallel advances in stellar population modelling. On one hand, exploiting the full spectral information demands that all spectral channels are reliably modelled---not only the regions covered by classical absorption indices---while accounting for the complexity of star formation histories, metal abundance patterns, possible IMF variations, and dust attenuation. On the other hand, even the relatively low level of complexity present in our models reveals important degeneracies that the optical spectrum fails to resolve. This calls for exploring different avenues to effectively complement spectra with multi-wavelength information in order to lift these degeneracies.

\begin{acknowledgements}
We thank Anna Gallazzi and Daniele Mattolini for useful discussion and help with SDSS data and BaStA catalogues.

      This work was supported by the INAF Techno grant 2022 MALSPEC (MAchine Learning for SPECtroscopy, PI: Sacco).
      SZ acknowledges support from the INAF-Minigrant-2023
"Enabling the study of galaxy evolution through unresolved stellar population analysis" 1.05.23.04.01.

\end{acknowledgements}

\bibliographystyle{aa}
\bibliography{biblio}

@ARTICLE{York2000,
       author = {{York}, Donald G. and {Adelman}, J. and {Anderson}, Jr., John E. and {Anderson}, Scott F. and {Annis}, James and {Bahcall}, Neta A. and {Bakken}, J.~A. and {Barkhouser}, Robert and {Bastian}, Steven and {Berman}, Eileen and {Boroski}, William N. and {Bracker}, Steve and {Briegel}, Charlie and {Briggs}, John W. and {Brinkmann}, J. and {Brunner}, Robert and {Burles}, Scott and {Carey}, Larry and {Carr}, Michael A. and {Castander}, Francisco J. and {Chen}, Bing and {Colestock}, Patrick L. and {Connolly}, A.~J. and {Crocker}, J.~H. and {Csabai}, Istv{\'a}n and {Czarapata}, Paul C. and {Davis}, John Eric and {Doi}, Mamoru and {Dombeck}, Tom and {Eisenstein}, Daniel and {Ellman}, Nancy and {Elms}, Brian R. and {Evans}, Michael L. and {Fan}, Xiaohui and {Federwitz}, Glenn R. and {Fiscelli}, Larry and {Friedman}, Scott and {Frieman}, Joshua A. and {Fukugita}, Masataka and {Gillespie}, Bruce and {Gunn}, James E. and {Gurbani}, Vijay K. and {de Haas}, Ernst and {Haldeman}, Merle and {Harris}, Frederick H. and {Hayes}, J. and {Heckman}, Timothy M. and {Hennessy}, G.~S. and {Hindsley}, Robert B. and {Holm}, Scott and {Holmgren}, Donald J. and {Huang}, Chi-hao and {Hull}, Charles and {Husby}, Don and {Ichikawa}, Shin-Ichi and {Ichikawa}, Takashi and {Ivezi{\'c}}, {\v{Z}}eljko and {Kent}, Stephen and {Kim}, Rita S.~J. and {Kinney}, E. and {Klaene}, Mark and {Kleinman}, A.~N. and {Kleinman}, S. and {Knapp}, G.~R. and {Korienek}, John and {Kron}, Richard G. and {Kunszt}, Peter Z. and {Lamb}, D.~Q. and {Lee}, B. and {Leger}, R. French and {Limmongkol}, Siriluk and {Lindenmeyer}, Carl and {Long}, Daniel C. and {Loomis}, Craig and {Loveday}, Jon and {Lucinio}, Rich and {Lupton}, Robert H. and {MacKinnon}, Bryan and {Mannery}, Edward J. and {Mantsch}, P.~M. and {Margon}, Bruce and {McGehee}, Peregrine and {McKay}, Timothy A. and {Meiksin}, Avery and {Merelli}, Aronne and {Monet}, David G. and {Munn}, Jeffrey A. and {Narayanan}, Vijay K. and {Nash}, Thomas and {Neilsen}, Eric and {Neswold}, Rich and {Newberg}, Heidi Jo and {Nichol}, R.~C. and {Nicinski}, Tom and {Nonino}, Mario and {Okada}, Norio and {Okamura}, Sadanori and {Ostriker}, Jeremiah P. and {Owen}, Russell and {Pauls}, A. George and {Peoples}, John and {Peterson}, R.~L. and {Petravick}, Donald and {Pier}, Jeffrey R. and {Pope}, Adrian and {Pordes}, Ruth and {Prosapio}, Angela and {Rechenmacher}, Ron and {Quinn}, Thomas R. and {Richards}, Gordon T. and {Richmond}, Michael W. and {Rivetta}, Claudio H. and {Rockosi}, Constance M. and {Ruthmansdorfer}, Kurt and {Sandford}, Dale and {Schlegel}, David J. and {Schneider}, Donald P. and {Sekiguchi}, Maki and {Sergey}, Gary and {Shimasaku}, Kazuhiro and {Siegmund}, Walter A. and {Smee}, Stephen and {Smith}, J. Allyn and {Snedden}, S. and {Stone}, R. and {Stoughton}, Chris and {Strauss}, Michael A. and {Stubbs}, Christopher and {SubbaRao}, Mark and {Szalay}, Alexander S. and {Szapudi}, Istvan and {Szokoly}, Gyula P. and {Thakar}, Anirudda R. and {Tremonti}, Christy and {Tucker}, Douglas L. and {Uomoto}, Alan and {Vanden Berk}, Dan and {Vogeley}, Michael S. and {Waddell}, Patrick and {Wang}, Shu-i. and {Watanabe}, Masaru and {Weinberg}, David H. and {Yanny}, Brian and {Yasuda}, Naoki and {SDSS Collaboration}},
        title = "{The Sloan Digital Sky Survey: Technical Summary}",
      journal = {\aj},
         year = 2000,
        month = sep,
       volume = {120},
       number = {3},
        pages = {1579-1587},
          doi = {10.1086/301513},
archivePrefix = {arXiv},
       eprint = {astro-ph/0006396},
 primaryClass = {astro-ph},
       adsurl = {https://ui.adsabs.harvard.edu/abs/2000AJ....120.1579Y}
}

@ARTICLE{Kauffmann2003,
       author = {{Kauffmann}, Guinevere and {Heckman}, Timothy M. and {White}, Simon D.~M. and {Charlot}, St{\'e}phane and {Tremonti}, Christy and {Brinchmann}, Jarle and {Bruzual}, Gustavo and {Peng}, Eric W. and {Seibert}, Mark and {Bernardi}, Mariangela and {Blanton}, Michael and {Brinkmann}, Jon and {Castander}, Francisco and {Cs{\'a}bai}, Istvan and {Fukugita}, Masataka and {Ivezic}, Zeljko and {Munn}, Jeffrey A. and {Nichol}, Robert C. and {Padmanabhan}, Nikhil and {Thakar}, Aniruddha R. and {Weinberg}, David H. and {York}, Donald},
        title = "{Stellar masses and star formation histories for {}10$^{5}$ galaxies from the Sloan Digital Sky Survey}",
      journal = {\mnras},
         year = 2003,
        month = may,
       volume = {341},
       number = {1},
        pages = {33-53},
          doi = {10.1046/j.1365-8711.2003.06291.x},
archivePrefix = {arXiv},
       eprint = {astro-ph/0204055},
 primaryClass = {astro-ph},
       adsurl = {https://ui.adsabs.harvard.edu/abs/2003MNRAS.341...33K}
}

@ARTICLE{Brinchmann2004,
       author = {{Brinchmann}, J. and {Charlot}, S. and {White}, S.~D.~M. and {Tremonti}, C. and {Kauffmann}, G. and {Heckman}, T. and {Brinkmann}, J.},
        title = "{The physical properties of star-forming galaxies in the low-redshift Universe}",
      journal = {\mnras},
         year = 2004,
        month = jul,
       volume = {351},
       number = {4},
        pages = {1151-1179},
          doi = {10.1111/j.1365-2966.2004.07881.x},
archivePrefix = {arXiv},
       eprint = {astro-ph/0311060},
 primaryClass = {astro-ph},
       adsurl = {https://ui.adsabs.harvard.edu/abs/2004MNRAS.351.1151B}
}

@ARTICLE{Gallazzi2005,
       author = {{Gallazzi}, Anna and {Charlot}, St{\'e}phane and {Brinchmann}, Jarle and {White}, Simon D.~M. and {Tremonti}, Christy A.},
        title = "{The ages and metallicities of galaxies in the local universe}",
      journal = {\mnras},
         year = 2005,
        month = sep,
       volume = {362},
       number = {1},
        pages = {41-58},
          doi = {10.1111/j.1365-2966.2005.09321.x},
archivePrefix = {arXiv},
       eprint = {astro-ph/0506539},
 primaryClass = {astro-ph},
       adsurl = {https://ui.adsabs.harvard.edu/abs/2005MNRAS.362...41G}
}

@ARTICLE{seven2005,
       author = {{Serven}, Jedidiah and {Worthey}, Guy and {Briley}, Michael M.},
        title = "{The Observability of Abundance Ratio Effects in Dynamically Hot Stellar Systems}",
      journal = {\apj},
         year = 2005,
        month = jul,
       volume = {627},
       number = {2},
        pages = {754-766},
          doi = {10.1086/430400},
       adsurl = {https://ui.adsabs.harvard.edu/abs/2005ApJ...627..754S}}

@ARTICLE{zibetti2017,
       author = {{Zibetti}, Stefano and {Gallazzi}, Anna R. and {Ascasibar}, Y. and {Charlot}, S. and {Galbany}, L. and {Garc{\'\i}a Benito}, R. and {Kehrig}, C. and {de Lorenzo-C{\'a}ceres}, A. and {Lyubenova}, M. and {Marino}, R.~A. and {M{\'a}rquez}, I. and {S{\'a}nchez}, S.~F. and {van de Ven}, G. and {Walcher}, C.~J. and {Wisotzki}, L.},
        title = "{Resolving the age bimodality of galaxy stellar populations on kpc scales}",
      journal = {\mnras},
         year = 2017,
        month = jun,
       volume = {468},
       number = {2},
        pages = {1902-1916},
          doi = {10.1093/mnras/stx251},
archivePrefix = {arXiv},
       eprint = {1701.06570},
 primaryClass = {astro-ph.GA},
       adsurl = {https://ui.adsabs.harvard.edu/abs/2017MNRAS.468.1902Z}
}

@ARTICLE{zibetti2024,
       author = {{Zibetti}, Stefano and {Rossi}, Edoardo and {Gallazzi}, Anna R.},
        title = "{On the maximum age resolution achievable through stellar population synthesis models}",
      journal = {\mnras},
         year = 2024,
        month = feb,
       volume = {528},
       number = {2},
        pages = {2790-2804},
          doi = {10.1093/mnras/stae178},
archivePrefix = {arXiv},
       eprint = {2401.07335},
 primaryClass = {astro-ph.GA},
       adsurl = {https://ui.adsabs.harvard.edu/abs/2024MNRAS.528.2790Z}
}

@ARTICLE{ardizzone2019,
       author = {{Ardizzone}, Lynton and {L{\"u}th}, Carsten and {Kruse}, Jakob and {Rother}, Carsten and {K{\"o}the}, Ullrich},
        title = "{Guided Image Generation with Conditional Invertible Neural Networks}",
      journal = {arXiv e-prints},
         year = 2019,
        month = jul,
          eid = {arXiv:1907.02392},
        pages = {arXiv:1907.02392},
          doi = {10.48550/arXiv.1907.02392},
archivePrefix = {arXiv},
       eprint = {1907.02392},
 primaryClass = {cs.CV},
       adsurl = {https://ui.adsabs.harvard.edu/abs/2019arXiv190702392A}
}

@ARTICLE{kingma2018,
       author = {{Kingma}, Diederik P. and {Dhariwal}, Prafulla},
        title = "{Glow: Generative Flow with Invertible 1x1 Convolutions}",
      journal = {arXiv e-prints},
         year = 2018,
        month = jul,
          eid = {arXiv:1807.03039},
        pages = {arXiv:1807.03039},
          doi = {10.48550/arXiv.1807.03039},
archivePrefix = {arXiv},
       eprint = {1807.03039},
 primaryClass = {stat.ML},
       adsurl = {https://ui.adsabs.harvard.edu/abs/2018arXiv180703039K}
}

@ARTICLE{hendrycks2020,
       author = {{Hendrycks}, Dan and {Mu}, Norman and {Cubuk}, Ekin D. and {Zoph}, Barret and {Gilmer}, Justin and {Lakshminarayanan}, Balaji},
        title = "{AugMix: A Simple Data Processing Method to Improve Robustness and Uncertainty}",
      journal = {arXiv e-prints},
         year = 2019,
        month = dec,
          eid = {arXiv:1912.02781},
        pages = {arXiv:1912.02781},
          doi = {10.48550/arXiv.1912.02781},
archivePrefix = {arXiv},
       eprint = {1912.02781},
 primaryClass = {stat.ML},
       adsurl = {https://ui.adsabs.harvard.edu/abs/2019arXiv191202781H}
}

@misc{freia,
  author = {Ardizzone, Lynton and Bungert, Till and Draxler, Felix and Köthe, Ullrich and Kruse, Jakob and Schmier, Robert and Sorrenson, Peter},
  title = {{Framework for Easily Invertible Architectures (FrEIA)}},
  year = {2018-2022},
  url = {https://github.com/vislearn/FrEIA}
}

@ARTICLE{torch,
       author = {{Paszke}, Adam and {Gross}, Sam and {Massa}, Francisco and {Lerer}, Adam and {Bradbury}, James and {Chanan}, Gregory and {Killeen}, Trevor and {Lin}, Zeming and {Gimelshein}, Natalia and {Antiga}, Luca and {Desmaison}, Alban and {K{\"o}pf}, Andreas and {Yang}, Edward and {DeVito}, Zach and {Raison}, Martin and {Tejani}, Alykhan and {Chilamkurthy}, Sasank and {Steiner}, Benoit and {Fang}, Lu and {Bai}, Junjie and {Chintala}, Soumith},
        title = "{PyTorch: An Imperative Style, High-Performance Deep Learning Library}",
      journal = {arXiv e-prints},
         year = 2019,
        month = dec,
          eid = {arXiv:1912.01703},
        pages = {arXiv:1912.01703},
          doi = {10.48550/arXiv.1912.01703},
archivePrefix = {arXiv},
       eprint = {1912.01703},
 primaryClass = {cs.LG},
       adsurl = {https://ui.adsabs.harvard.edu/abs/2019arXiv191201703P}
}

@inproceedings{optuna_2019,
    title={Optuna: A Next-generation Hyperparameter Optimization Framework},
    author={Akiba, Takuya and Sano, Shotaro and Yanase, Toshihiko and Ohta, Takeru and Koyama, Masanori},
    booktitle={Proceedings of the 25th {ACM} {SIGKDD} International Conference on Knowledge Discovery and Data Mining},
    year={2019}
}

@ARTICLE{candebat2024,
       author = {{Candebat}, N. and {Sacco}, G.~G. and {Magrini}, L. and {Belfiore}, F. and {Van der Swaelmen}, M. and {Zibetti}, S.},
        title = "{Inferring stellar parameters and their uncertainties from high-resolution spectroscopy using invertible neural networks}",
      journal = {\aap},
         year = 2024,
        month = dec,
       volume = {692},
          eid = {A228},
        pages = {A228},
          doi = {10.1051/0004-6361/202451251},
       adsurl = {https://ui.adsabs.harvard.edu/abs/2024A&A...692A.228C}
}

@ARTICLE{bruzual_and_charlot,
       author = {{Bruzual}, G. and {Charlot}, S.},
        title = "{Stellar population synthesis at the resolution of 2003}",
      journal = {\mnras},
         year = 2003,
        month = oct,
       volume = {344},
       number = {4},
        pages = {1000-1028},
          doi = {10.1046/j.1365-8711.2003.06897.x},
archivePrefix = {arXiv},
       eprint = {astro-ph/0309134},
 primaryClass = {astro-ph},
       adsurl = {https://ui.adsabs.harvard.edu/abs/2003MNRAS.344.1000B}
}

@ARTICLE{chabrier_padova,
       author = {{Chabrier}, Gilles},
        title = "{The Galactic Disk Mass Function: Reconciliation of the Hubble Space Telescope and Nearby Determinations}",
      journal = {\apjl},
         year = 2003,
        month = apr,
       volume = {586},
       number = {2},
        pages = {L133-L136},
          doi = {10.1086/374879},
archivePrefix = {arXiv},
       eprint = {astro-ph/0302511},
 primaryClass = {astro-ph},
       adsurl = {https://ui.adsabs.harvard.edu/abs/2003ApJ...586L.133C}
}

@article{sanchez-blazquez_MILES,
    author = {Sánchez-Blázquez, Patricia and Forbes, Duncan A. and Strader, Jay and Brodie, Jean and Proctor, Robert},
    title = {Spatially resolved spectroscopy of early-type galaxies over a range in mass*},
    journal = {Monthly Notices of the Royal Astronomical Society},
    volume = {377},
    number = {2},
    pages = {759-786},
    year = {2007},
    month = {04},
    issn = {0035-8711},
    doi = {10.1111/j.1365-2966.2007.11647.x},
    url = {https://doi.org/10.1111/j.1365-2966.2007.11647.x},
    eprint = {https://academic.oup.com/mnras/article-pdf/377/2/759/3497808/mnras0377-0759.pdf},
}

@ARTICLE{2021johnson,
    author = {{Johnson}, Benjamin D. and {Leja}, Joel and {Conroy}, Charlie and {Speagle}, Joshua S.},
        title = "{Stellar Population Inference with Prospector}",
    journal = {\apjs},
        year = 2021,
        month = jun,
    volume = {254},
    number = {2},
        eid = {22},
        pages = {22},
        doi = {10.3847/1538-4365/abef67},
archivePrefix = {arXiv},
    eprint = {2012.01426},
primaryClass = {astro-ph.GA},
    adsurl = {https://ui.adsabs.harvard.edu/abs/2021ApJS..254...22J}
}

@ARTICLE{2017wilkinson,
       author = {{Wilkinson}, David M. and {Maraston}, Claudia and {Goddard}, Daniel and {Thomas}, Daniel and {Parikh}, Taniya},
        title = "{FIREFLY (Fitting IteRativEly For Likelihood analYsis): a full spectral fitting code}",
      journal = {\mnras},
         year = 2017,
        month = dec,
       volume = {472},
       number = {4},
        pages = {4297-4326},
          doi = {10.1093/mnras/stx2215},
archivePrefix = {arXiv},
       eprint = {1711.00865},
 primaryClass = {astro-ph.GA},
       adsurl = {https://ui.adsabs.harvard.edu/abs/2017MNRAS.472.4297W}

}

@ARTICLE{Cappellari2023,
    author = {{Cappellari}, M.},
    title = "{Full spectrum fitting with photometry in PPXF: stellar population
        versus dynamical masses, non-parametric star formation history and
        metallicity for 3200 LEGA-C galaxies at redshift $z\approx0.8$}",
    journal = {MNRAS},
    eprint = {2208.14974},
    year = 2023,
    volume = 526,
    pages = {3273-3300},
    doi = {10.1093/mnras/stad2597}
}

@ARTICLE{2006ocvirk,
       author = {{Ocvirk}, P. and {Pichon}, C. and {Lan{\c{c}}on}, A. and {Thi{\'e}baut}, E.},
        title = "{STECMAP: STEllar Content from high-resolution galactic spectra via Maximum A Posteriori}",
      journal = {\mnras},
         year = 2006,
        month = jan,
       volume = {365},
       number = {1},
        pages = {46-73},
          doi = {10.1111/j.1365-2966.2005.09182.x},
archivePrefix = {arXiv},
       eprint = {astro-ph/0505209},
 primaryClass = {astro-ph},
       adsurl = {https://ui.adsabs.harvard.edu/abs/2006MNRAS.365...46O}
}

@INPROCEEDINGS{deJong2014,
       author = {{de Jong}, Roelof S. and {Barden}, Sam and {Bellido-Tirado}, Olga and {Brynnel}, Joar and {Chiappini}, Cristina and {Depagne}, {\'E}ric and {Haynes}, Roger and {Johl}, Diana and {Phillips}, Daniel P. and {Schnurr}, Olivier and {Schwope}, Axel D. and {Walcher}, Jakob and {Bauer}, Svend M. and {Cescutti}, Gabriele and {Cioni}, Maria-Rosa L. and {Dionies}, Frank and {Enke}, Harry and {Haynes}, Dionne M. and {Kelz}, Andreas and {Kitaura}, Francisco S. and {Lamer}, Georg and {Minchev}, Ivan and {M{\"u}ller}, Volker and {Nuza}, Sebasti{\'a}n. E. and {Olaya}, Jean-Christophe and {Piffl}, Tilmann and {Popow}, Emil and {Saviauk}, Allar and {Steinmetz}, Matthias and {Ural}, U{\v{g}}ur and {Valentini}, Monica and {Winkler}, Roland and {Wisotzki}, Lutz and {Ansorge}, Wolfgang R. and {Banerji}, Manda and {Gonzalez Solares}, Eduardo and {Irwin}, Mike and {Kennicutt}, Robert C. and {King}, David M.~P. and {McMahon}, Richard and {Koposov}, Sergey and {Parry}, Ian R. and {Sun}, Xiaowei and {Walton}, Nicholas A. and {Finger}, Gert and {Iwert}, Olaf and {Krumpe}, Mirko and {Lizon}, Jean-Louis and {Mainieri}, Vincenzo and {Amans}, Jean-Philippe and {Bonifacio}, Piercarlo and {Cohen}, Matthieu and {Fran{\c{c}}ois}, Patrick and {Jagourel}, Pascal and {Mignot}, Shan B. and {Royer}, Fr{\'e}d{\'e}ric and {Sartoretti}, Paola and {Bender}, Ralf and {Hess}, Hans-Joachim and {Lang-Bardl}, Florian and {Muschielok}, Bernard and {Schlichter}, J{\"o}rg and {B{\"o}hringer}, Hans and {Boller}, Thomas and {Bongiorno}, Angela and {Brusa}, Marcella and {Dwelly}, Tom and {Merloni}, Andrea and {Nandra}, Kirpal and {Salvato}, Mara and {Pragt}, Johannes H. and {Navarro}, Ram{\'o}n and {Gerlofsma}, Gerrit and {Roelfsema}, Ronald and {Dalton}, Gavin B. and {Middleton}, Kevin F. and {Tosh}, Ian A. and {Boeche}, Corrado and {Caffau}, Elisabetta and {Christlieb}, Norbert and {Grebel}, Eva K. and {Hansen}, Camilla J. and {Koch}, Andreas and {Ludwig}, Hans-G. and {Mandel}, Holger and {Quirrenbach}, Andreas and {Sbordone}, Luca and {Seifert}, Walter and {Thimm}, Guido and {Helmi}, Amina and {trager}, Scott C. and {Bensby}, Thomas and {Feltzing}, Sofia and {Ruchti}, Gregory and {Edvardsson}, Bengt and {Korn}, Andreas and {Lind}, Karin and {Boland}, Wilfried and {Colless}, Matthew and {Frost}, Gabriella and {Gilbert}, James and {Gillingham}, Peter and {Lawrence}, Jon and {Legg}, Neville and {Saunders}, Will and {Sheinis}, Andrew and {Driver}, Simon and {Robotham}, Aaron and {Bacon}, Roland and {Caillier}, Patrick and {Kosmalski}, Johan and {Laurent}, Florence and {Richard}, Johan},
        title = "{4MOST: 4-metre Multi-Object Spectroscopic Telescope}",
    booktitle = {Ground-based and Airborne Instrumentation for Astronomy V},
         year = 2014,
       editor = {{Ramsay}, Suzanne K. and {McLean}, Ian S. and {Takami}, Hideki},
       series = {Society of Photo-Optical Instrumentation Engineers (SPIE) Conference Series},
       volume = {9147},
        month = jul,
          eid = {91470M},
        pages = {91470M},
          doi = {10.1117/12.2055826},
       adsurl = {https://ui.adsabs.harvard.edu/abs/2014SPIE.9147E..0MD}
}

@inproceedings{Tamura2022,
title = "Prime Focus Spectrograph (PFS) for the Subaru telescope: Its start of the last development phase",
author = "Naoyuki Tamura and Yuki Moritani and Kiyoto Yabe and Yuki Ishizuka and Yukiko Kamata and Ali Allaoui and Akira Arai and St{\'e}phane Arnouts and Barkhouser, {Robert H.} and Rudy Barette and Patrick Blanchard and Eddie Bergeron and Neven Caplar and Chabaud, {Pierre Yves} and Chang, {Yin Chang} and Chen, {Hsin Yo} and Chou, {Chueh Yi} and Chu, {You Hua} and Cohen, {Judith G.} and Ricardo Costa and Thibaut Crauchet and {de Almeida}, {Rodrigo P.} and {de Oliveira}, {Antonio C.} and {de Oliveira}, {Ligia S.} and Kjetil Dohlen and {dos Santos}, {Leandro H.} and Ellis, {Richard S.} and Maximilian Fabricius and D{\'e}cio Ferreira and Hisanori Furusawa and Jahmour Givans and Javier Garci{\'a}-Carpio and Mirek Golebiowski and Aidan Gray and Gunn, {James E.} and Satoshi Hamano and Randolph Hammond and Albert Harding and Kota Hayashi and Wanqiu He and Heckman, {Timothy M.} and Hope, {Stephen C.} and Hsu, {Shu Fu} and Hu, {Yen Shan} and Huang, {Ping Jie} and Ishigaki, {Miho N.} and Eric Jeschke and Yipeng Jing and Erin Kado-Fong and Karr, {Jennifer L.} and Satoshi Kawanomoto and Masahiko Kimura and Michitaro Koike and Eiichiro Komatsu and Shintaro Koshida and {Le Brun}, Vincent and {Le Fur}, Arnaud and {Le Mignant}, David and Gerald Lemson and {Ben Brahim}, {Romain Lhoussaine} and Lin, {Yen Ting} and Ling, {Hung Hsu} and Loomis, {Craig P.} and Lupton, {Robert H.} and Fabrice Madec and Danilo Marchesini and Edouard Marguerite and Marrara, {Lucas S.} and Dmitry Medvedev and Sogo Mineo and Arik Mitschang and Satoshi Miyazaki and Takahiro Morishima and Kazumi Murata and Hitoshi Murayama and Murray, {Graham J.} and Hirofumi Okita and Masato Onodera and Joshua Peebles and Paul Price and Pyo, {Tae Soo} and Lucio Ramos and Reiley, {Daniel J.} and Martin Reinecke and Mitsuko Roberts and Rosa, {Josimar A.} and Rousselle, {Julien P.} and Mira Sarkis and Seiffert, {Michael D.} and Kiaina Schubert and Hassan Siddiqui and Smee, {Stephen A.} and Laerte Sodr{\'e} and Strauss, {Michael A.} and Christian Surace and Popp, {Manuchehr Taghizadeh} and Tait, {Philip J.} and Masahiro Takada and Yuhei Takagi and Masayuki Tanaka and Yoko Tanaka and Thakar, {Aniruddha R.} and Didier Vibert and Wang, {Shiang Yu} and Wen, {Chih Yi} and Suzanne Werner and Matthew Wung and Takuji Yamashita and Yan, {Chi Hung} and Naoki Yasuda and Hiroshige Yoshida and Michitoshi Yoshida",
note = "Publisher Copyright: {\textcopyright} 2022 SPIE.; Ground-based and Airborne Instrumentation for Astronomy IX 2022 ; Conference date: 17-07-2022 Through 22-07-2022",
year = "2022",
doi = "10.1117/12.2628152",
language = "English (US)",
series = "Proceedings of SPIE - The International Society for Optical Engineering",
publisher = "SPIE",
editor = "Evans, {Christopher J.} and Bryant, {Julia J.} and Kentaro Motohara",
booktitle = "Ground-based and Airborne Instrumentation for Astronomy IX",

}

@article{Maiolino2020,
  TITLE = {{MOONRISE: The Main MOONS GTO Extragalactic Survey}},
  AUTHOR = {Maiolino, Roberto and Cirasuolo, Michele and Afonso, Jos{\'e} and Bauer, Franz E. and Bowler, Rebecca and Cucciati, Olga and Daddi, Emanuele and de Lucia, Gabriella and Evans, Chris and Flores, Hector and Gargiulo, Adriana and Garilli, Bianca and Jablonka, Pascale and Jarvis, Matt and Kneib, Jean-Paul and Lilly, Simon and Looser, Tobias and Magliocchetti, Manuela and Man, Zhongyi and Mannucci, Filippo and Maurogordato, Sophie and Mclure, Ross J. and Norberg, Peder and Oesch, Pascal and Oliva, Ernesto and Paltani, St{\'e}phane and Pappalardo, Ciro and Peng, Yingjie and Pentericci, Laura and Pozzetti, Lucia and Renzini, Alvio and Rodrigues, Myriam and Royer, Fr{\'e}d{\'e}ric and Serjeant, Steve and Vanzi, Leonardo and Wild, Vivienne and Zamorani, Gianni},
  URL = {https://hal.science/hal-02953243},
  JOURNAL = {{Eso Messenger}},
  VOLUME = {180},
  PAGES = {24-29},
  YEAR = {2020},
  DOI = {10.18727/0722-6691/5197},
  HAL_ID = {hal-02953243},
  HAL_VERSION = {v1},
}

@ARTICLE{huertas-lanusse2023,
       author = {{Huertas-Company}, M. and {Lanusse}, F.},
        title = "{The Dawes Review 10: The impact of deep learning for the analysis of galaxy surveys}",
      journal = {\pasa},
         year = 2023,
        month = jan,
       volume = {40},
          eid = {e001},
        pages = {e001},
          doi = {10.1017/pasa.2022.55},
archivePrefix = {arXiv},
       eprint = {2210.01813},
 primaryClass = {astro-ph.IM},
       adsurl = {https://ui.adsabs.harvard.edu/abs/2023PASA...40....1H}
}

@ARTICLE{Stivaktakis2018,
       author = {{Stivaktakis}, Radamanthys and {Tsagkatakis}, Grigorios and {Moraes}, Bruno and {Abdalla}, Filipe and {Starck}, Jean-Luc and {Tsakalides}, Panagiotis},
        title = "{Convolutional Neural Networks for Spectroscopic Redshift Estimation on Euclid Data}",
      journal = {arXiv e-prints},
         year = 2018,
        month = sep,
          eid = {arXiv:1809.09622},
        pages = {arXiv:1809.09622},
          doi = {10.48550/arXiv.1809.09622},
archivePrefix = {arXiv},
       eprint = {1809.09622},
 primaryClass = {astro-ph.IM},
       adsurl = {https://ui.adsabs.harvard.edu/abs/2018arXiv180909622S}
}

@ARTICLE{wang2024,
       author = {{Wang}, Li-Li and {Yang}, Guang-Jun and {Zhang}, Jun-Liang and {Rong}, Li-Xia and {Zheng}, Wen-Yan and {Liu}, Cong and {Chen}, Zong-Yi},
        title = "{Deep learning prediction of galaxy stellar populations in the low-redshift Universe}",
      journal = {\mnras},
         year = 2024,
        month = feb,
       volume = {527},
       number = {4},
        pages = {10557-10563},
          doi = {10.1093/mnras/stad3756},
       adsurl = {https://ui.adsabs.harvard.edu/abs/2024MNRAS.52710557W}
}

@ARTICLE{Bracci2025,
       author = {{Bracci}, Caterina and {Belfiore}, Francesco and {Ginolfi}, Michele and {Feltre}, Anna and {Mannucci}, Filippo and {Marconi}, Alessandro and {Cresci}, Giovanni and {Bertola}, Elena and {Bombini}, Alessandro and {Ceci}, Matteo and {Marconcini}, Cosimo and {Moreschini}, Bianca and {Scialpi}, Martina and {Tozzi}, Giulia and {Ulivi}, Lorenzo and {Venturi}, Giacomo},
        title = "{Classifying spectra of emission-line regions with neural networks: An application to integral field spectroscopic data of M33}",
      journal = {\aap},
         year = 2025,
        month = may,
       volume = {697},
          eid = {A148},
        pages = {A148},
          doi = {10.1051/0004-6361/202554196},
archivePrefix = {arXiv},
       eprint = {2502.20448},
 primaryClass = {astro-ph.GA},
       adsurl = {https://ui.adsabs.harvard.edu/abs/2025A&A...697A.148B}
}

@ARTICLE{navarro2024,
       author = {{Iglesias-Navarro}, Patricia and {Huertas-Company}, Marc and {Mart{\'\i}n-Navarro}, Ignacio and {Knapen}, Johan H. and {Pernet}, Emilie},
        title = "{Deriving the star formation histories of galaxies from spectra with simulation-based inference}",
      journal = {\aap},
         year = 2024,
        month = sep,
       volume = {689},
          eid = {A58},
        pages = {A58},
          doi = {10.1051/0004-6361/202449909},
archivePrefix = {arXiv},
       eprint = {2406.18661},
 primaryClass = {astro-ph.GA},
       adsurl = {https://ui.adsabs.harvard.edu/abs/2024A&A...689A..58I}
}

@ARTICLE{ginolfi2025,
       author = {{Ginolfi}, Michele and {Mannucci}, Filippo and {Belfiore}, Francesco and {Marconi}, Alessandro and {Boardman}, Nicholas and {Pozzetti}, Lucia and {Bolzonella}, Micol and {Di Teodoro}, Enrico and {Cresci}, Giovanni and {Wild}, Vivienne and {Rodrigues}, Myriam and {Maiolino}, Roberto and {Cirasuolo}, Michele and {Oliva}, Ernesto},
        title = "{Inferring redshift and galaxy properties via a multi-task neural net with probabilistic outputs: An application to simulated MOONS spectra}",
      journal = {\aap},
         year = 2025,
        month = jan,
       volume = {693},
          eid = {A73},
        pages = {A73},
          doi = {10.1051/0004-6361/202452799},
archivePrefix = {arXiv},
       eprint = {2410.22420},
 primaryClass = {astro-ph.IM},
       adsurl = {https://ui.adsabs.harvard.edu/abs/2025A&A...693A..73G}
}

@ARTICLE{2023Melchior,
       author = {{Melchior}, Peter and {Liang}, Yan and {Hahn}, ChangHoon and {Goulding}, Andy},
        title = "{Autoencoding Galaxy Spectra. I. Architecture}",
      journal = {\aj},
         year = 2023,
        month = aug,
       volume = {166},
       number = {2},
          eid = {74},
        pages = {74},
          doi = {10.3847/1538-3881/ace0ff},
archivePrefix = {arXiv},
       eprint = {2211.07890},
 primaryClass = {astro-ph.IM},
       adsurl = {https://ui.adsabs.harvard.edu/abs/2023AJ....166...74M}
}

@article{2020Cranmer,
    author = {Kyle Cranmer  and Johann Brehmer  and Gilles Louppe },
    title = {The frontier of simulation-based inference},
    journal = {Proceedings of the National Academy of Sciences},
    volume = {117},
    number = {48},
    pages = {30055-30062},
    year = {2020},
    doi = {10.1073/pnas.1912789117},
    URL = {https://www.pnas.org/doi/abs/10.1073/pnas.1912789117},
    eprint = {https://www.pnas.org/doi/pdf/10.1073/pnas.1912789117}}

@ARTICLE{ltu-ili,
       author = {{Ho}, Matthew and {Bartlett}, Deaglan J. and {Chartier}, Nicolas and {Cuesta-Lazaro}, Carolina and {Ding}, Simon and {Lapel}, Axel and {Lemos}, Pablo and {Lovell}, Christopher C. and {Makinen}, T. Lucas and {Modi}, Chirag and {Pandya}, Viraj and {Pandey}, Shivam and {Perez}, Lucia A. and {Wandelt}, Benjamin and {Bryan}, Greg L.},
        title = "{LtU-ILI: An All-in-One Framework for Implicit Inference in Astrophysics and Cosmology}",
      journal = {The Open Journal of Astrophysics},
         year = 2024,
        month = jul,
       volume = {7},
          eid = {54},
        pages = {54},
          doi = {10.33232/001c.120559},
archivePrefix = {arXiv},
       eprint = {2402.05137},
 primaryClass = {astro-ph.IM},
       adsurl = {https://ui.adsabs.harvard.edu/abs/2024OJAp....7E..54H}
}

@ARTICLE{2023kang,
       author = {{Kang}, Da Eun and {Klessen}, Ralf S. and {Ksoll}, Victor F. and {Ardizzone}, Lynton and {Koethe}, Ullrich and {Glover}, Simon C.~O.},
        title = "{Noise-Net: determining physical properties of H II regions reflecting observational uncertainties}",
      journal = {\mnras},
         year = 2023,
        month = apr,
       volume = {520},
       number = {4},
        pages = {4981-5001},
          doi = {10.1093/mnras/stad072},
archivePrefix = {arXiv},
       eprint = {2301.03014},
 primaryClass = {astro-ph.GA},
       adsurl = {https://ui.adsabs.harvard.edu/abs/2023MNRAS.520.4981K}
}

@ARTICLE{Worthey1994,
       author = {{Worthey}, Guy and {Faber}, S.~M. and {Gonzalez}, J. Jesus and {Burstein}, D.},
        title = "{Old Stellar Populations. V. Absorption Feature Indices for the Complete Lick/IDS Sample of Stars}",
      journal = {\apjs},
         year = 1994,
        month = oct,
       volume = {94},
        pages = {687},
          doi = {10.1086/192087},
       adsurl = {https://ui.adsabs.harvard.edu/abs/1994ApJS...94..687W}
}

@ARTICLE{WortheyOttaviani1997,
       author = {{Worthey}, Guy and {Ottaviani}, D.~L.},
        title = "{H{\ensuremath{\gamma}} and H{\ensuremath{\delta}} Absorption Features in Stars and Stellar Populations}",
      journal = {\apjs},
         year = 1997,
        month = aug,
       volume = {111},
       number = {2},
        pages = {377-386},
          doi = {10.1086/313021},
       adsurl = {https://ui.adsabs.harvard.edu/abs/1997ApJS..111..377W}
}

@ARTICLE{Trager1998,
       author = {{Trager}, S.~C. and {Worthey}, Guy and {Faber}, S.~M. and {Burstein}, David and {Gonz{\'a}lez}, J. Jes{\'u}s},
        title = "{Old Stellar Populations. VI. Absorption-Line Spectra of Galaxy Nuclei and Globular Clusters}",
      journal = {\apjs},
         year = 1998,
        month = jan,
       volume = {116},
       number = {1},
        pages = {1-28},
          doi = {10.1086/313099},
archivePrefix = {arXiv},
       eprint = {astro-ph/9712258},
 primaryClass = {astro-ph},
       adsurl = {https://ui.adsabs.harvard.edu/abs/1998ApJS..116....1T}
}

@article{kang2022,
    author = {Kang, Da Eun and Pellegrini, Eric W and Ardizzone, Lynton and Klessen, Ralf S and Koethe, Ullrich and Glover, Simon C O and Ksoll, Victor F},
    title = {Emission-line diagnostics of Hii regions using conditional invertible neural networks},
    journal = {\mnras},
    volume = {512},
    number = {1},
    pages = {617-647},
    year = {2022},
    month = {01},
    issn = {0035-8711},
    doi = {10.1093/mnras/stac222},
    url = {https://doi.org/10.1093/mnras/stac222},
    eprint = {https://academic.oup.com/mnras/article-pdf/512/1/617/42904480/stac222.pdf},
}

@ARTICLE{Cirasuolo2020,
       author = {{Cirasuolo}, M. and {Fairley}, A. and {Rees}, P. and {Gonzalez}, O.~A. and {Taylor}, W. and {Maiolino}, R. and {Afonso}, J. and {Evans}, C. and {Flores}, H. and {Lilly}, S. and {Oliva}, E. and {Paltani}, S. and {Vanzi}, L. and {Abreu}, M. and {Accardo}, M. and {Adams}, N. and {{\'A}lvarez M{\'e}ndez}, D. and {Amans}, J. -P. and {Amarantidis}, S. and {Atek}, H. and {Atkinson}, D. and {Banerji}, M. and {Barrett}, J. and {Barrientos}, F. and {Bauer}, F. and {Beard}, S. and {B{\'e}chet}, C. and {Belfiore}, A. and {Bellazzini}, M. and {Benoist}, C. and {Best}, P. and {Biazzo}, K. and {Black}, M. and {Boettger}, D. and {Bonifacio}, P. and {Bowler}, R. and {Bragaglia}, A. and {Brierley}, S. and {Brinchmann}, J. and {Brinkmann}, M. and {Buat}, V. and {Buitrago}, F. and {Burgarella}, D. and {Burningham}, B. and {Buscher}, D. and {Cabral}, A. and {Caffau}, E. and {Cardoso}, L. and {Carnall}, A. and {Carollo}, M. and {Castillo}, R. and {Castignani}, G. and {Catelan}, M. and {Cicone}, C. and {Cimatti}, A. and {Cioni}, M. -R.~L. and {Clementini}, G. and {Cochrane}, W. and {Coelho}, J. and {Colling}, M. and {Contini}, T. and {Contreras}, R. and {Conzelmann}, R. and {Cresci}, G. and {Cropper}, M. and {Cucciati}, O. and {Cullen}, F. and {Cumani}, C. and {Curti}, M. and {Da Silva}, A. and {Daddi}, E. and {Dalessandro}, E. and {Dalessio}, F. and {Dauvin}, L. and {Davidson}, G. and {de Laverny}, P. and {Delplancke-Str{\"o}bele}, F. and {De Lucia}, G. and {Del Vecchio}, C. and {Dessauges-Zavadsky}, M. and {Di Matteo}, P. and {Dole}, H. and {Drass}, H. and {Dunlop}, J. and {D{\"u}nner}, R. and {Eales}, S. and {Ellis}, R. and {Enriques}, B. and {Fasola}, G. and {Ferguson}, A. and {Ferruzzi}, D. and {Fisher}, M. and {Flores}, M. and {Fontana}, A. and {Forchi}, V. and {Francois}, P. and {Franzetti}, P. and {Gargiulo}, A. and {Garilli}, B. and {Gaudemard}, J. and {Gieles}, M. and {Gilmore}, G. and {Ginolfi}, M. and {Gomes}, J.~M. and {Guinouard}, I. and {Gutierrez}, P. and {Haigron}, R. and {Hammer}, F. and {Hammersley}, P. and {Haniff}, C. and {Harrison}, C. and {Haywood}, M. and {Hill}, V. and {Hubin}, N. and {Humphrey}, A. and {Ibata}, R. and {Infante}, L. and {Ives}, D. and {Ivison}, R. and {Iwert}, O. and {Jablonka}, P. and {Jakob}, G. and {Jarvis}, M. and {King}, D. and {Kneib}, J. -P. and {Laporte}, P. and {Lawrence}, A. and {Lee}, D. and {Li Causi}, G. and {Lorenzoni}, S. and {Lucatello}, S. and {Luco}, Y. and {Macleod}, A. and {Magliocchetti}, M. and {Magrini}, L. and {Mainieri}, V. and {Maire}, C. and {Mannucci}, F. and {Martin}, N. and {Matute}, I. and {Maurogordato}, S. and {McGee}, S. and {Mcleod}, D. and {McLure}, R. and {McMahon}, R. and {Melse}, B. -T. and {Messias}, H. and {Mucciarelli}, A. and {Nisini}, B. and {Nix}, J. and {Norberg}, P. and {Oesch}, P. and {Oliveira}, A. and {Origlia}, L. and {Padilla}, N. and {Palsa}, R. and {Pancino}, E. and {Papaderos}, P. and {Pappalardo}, C. and {Parry}, I. and {Pasquini}, L. and {Peacock}, J. and {Pedichini}, F. and {Pello}, R. and {Peng}, Y. and {Pentericci}, L. and {Pfuhl}, O. and {Piazzesi}, R. and {Popovic}, D. and {Pozzetti}, L. and {Puech}, M. and {Puzia}, T. and {Raichoor}, A. and {Randich}, S. and {Recio-Blanco}, A. and {Reis}, S. and {Reix}, F. and {Renzini}, A. and {Rodrigues}, M. and {Rojas}, F. and {Rojas-Arriagada}, {\'A}. and {Rota}, S. and {Royer}, F. and {Sacco}, G. and {Sanchez-Janssen}, R. and {Sanna}, N. and {Santos}, P. and {Sarzi}, M. and {Schaerer}, D. and {Schiavon}, R. and {Schnell}, R. and {Schultheis}, M. and {Scodeggio}, M. and {Serjeant}, S. and {Shen}, T. -C. and {Simmonds}, C. and {Smoker}, J. and {Sobral}, D. and {Sordet}, M. and {Sp{\'e}rone}, D.},
        title = "{MOONS: The New Multi-Object Spectrograph for the VLT}",
      journal = {The Messenger},
         year = 2020,
        month = jun,
       volume = {180},
        pages = {10-17},
          doi = {10.18727/0722-6691/5195},
archivePrefix = {arXiv},
       eprint = {2009.00628},
 primaryClass = {astro-ph.IM},
       adsurl = {https://ui.adsabs.harvard.edu/abs/2020Msngr.180...10C}
}

@article{Tojeiro+2007,
	author = {Tojeiro, R and Heavens, A F and Jimenez, R and Panter, B},
	doi = {10.1111/j.1365-2966.2007.12323.x},
	journal = {\mnras},
	month = {11},
	pages = {1252},
	title = {{Recovering galaxy star formation and metallicity histories from spectra using VESPA}},
	url = {http://adsabs.harvard.edu/cgi-bin/nph-data\_query?bibcode=2007MNRAS.381.1252T\&link\_type=ABSTRACT},
	volume = {381},
	year = {2007}}

@article{STARLIGHT,
	adsurl = {https://ui.adsabs.harvard.edu/abs/2005MNRAS.358..363C},
	archiveprefix = {arXiv},
	author = {{Cid Fernandes}, Roberto and {Mateus}, Ab{\'\i}lio and {Sodr{\'e}}, Laerte and {Stasi{\'n}ska}, Gra{\.z}yna and {Gomes}, Jean M.},
	doi = {10.1111/j.1365-2966.2005.08752.x},
	eprint = {astro-ph/0412481},
	journal = {\mnras},
	month = apr,
	number = {2},
	pages = {363-378},
	primaryclass = {astro-ph},
	title = {{Semi-empirical analysis of Sloan Digital Sky Survey galaxies - I. Spectral synthesis method}},
	volume = {358},
	year = 2005}

@article{carnall+2018,
	adsurl = {https://ui.adsabs.harvard.edu/abs/2018MNRAS.480.4379C},
	archiveprefix = {arXiv},
	author = {{Carnall}, A.~C. and {McLure}, R.~J. and {Dunlop}, J.~S. and {Dav{\'e}}, R.},
	doi = {10.1093/mnras/sty2169},
	eprint = {1712.04452},
	journal = {\mnras},
	month = nov,
	number = {4},
	pages = {4379-4401},
	primaryclass = {astro-ph.GA},
	title = {{Inferring the star formation histories of massive quiescent galaxies with BAGPIPES: evidence for multiple quenching mechanisms}},
	volume = {480},
	year = 2018}

@article{conroy_2013,
	author = {{Conroy}, Charlie},
	journal = {\araa},
	month = aug,
	number = {1},
	pages = {393-455},
	title = {{Modeling the Panchromatic Spectral Energy Distributions of Galaxies}},
	volume = {51},
	year = 2013}

@article{tinsley_1980,
	author = {{Tinsley}, B.~M.},
	journal = {\fcp},
	month = jan,
	pages = {287-388},
	title = {{Evolution of the Stars and Gas in Galaxies}},
	volume = {5},
	year = 1980}

@ARTICLE{mattolini+2025,
       author = {{Mattolini}, D. and {Zibetti}, S. and {Gallazzi}, A.~R. and {Scholz-Diaz}, L. and {Pratesi}, J.},
        title = "{Re-assessing the stellar population scaling relations of the galaxies in the Local Universe}",
      journal = {arXiv e-prints},
         year = 2025,
        month = sep,
          eid = {arXiv:2509.04570},
        pages = {arXiv:2509.04570},
          doi = {10.48550/arXiv.2509.04570},
archivePrefix = {arXiv},
       eprint = {2509.04570},
 primaryClass = {astro-ph.GA},
       adsurl = {https://ui.adsabs.harvard.edu/abs/2025arXiv250904570M}
}

@article{WEAVE,
	author = {{Jin}, Shoko and {Trager}, Scott C. and {Dalton}, Gavin B. and {Aguerri}, J. Alfonso L. and {Drew}, J.~E. and {Falc{\'o}n-Barroso}, Jes{\'u}s and {G{\"a}nsicke}, Boris T. and {Hill}, Vanessa and {Iovino}, Angela and {Pieri}, Matthew M. and {Poggianti}, Bianca M. and {Smith}, D.~J.~B. and {Vallenari}, Antonella and {Abrams}, Don Carlos and {Aguado}, David S. and {Antoja}, Teresa and {Arag{\'o}n-Salamanca}, Alfonso and {Ascasibar}, Yago and {Babusiaux}, Carine and {Balcells}, Marc and {Barrena}, R. and {Battaglia}, Giuseppina and {Belokurov}, Vasily and {Bensby}, Thomas and {Bonifacio}, Piercarlo and {Bragaglia}, Angela and {Carrasco}, Esperanza and {Carrera}, Ricardo and {Cornwell}, Daniel J. and {Dom{\'\i}nguez-Palmero}, Lilian and {Duncan}, Kenneth J. and {Famaey}, Benoit and {Fari{\~n}a}, Cecilia and {Gonzalez}, Oscar A. and {Guest}, Steve and {Hatch}, Nina A. and {Hess}, Kelley M. and {Hoskin}, Matthew J. and {Irwin}, Mike and {Knapen}, Johan H. and {Koposov}, Sergey E. and {Kuchner}, Ulrike and {Laigle}, Clotilde and {Lewis}, Jim and {Longhetti}, Marcella and {Lucatello}, Sara and {M{\'e}ndez-Abreu}, Jairo and {Mercurio}, Amata and {Molaeinezhad}, Alireza and {Mongui{\'o}}, Maria and {Morrison}, Sean and {Murphy}, David N.~A. and {Peralta de Arriba}, Luis and {P{\'e}rez}, Isabel and {P{\'e}rez-R{\`a}fols}, Ignasi and {Pic{\'o}}, Sergio and {Raddi}, Roberto and {Romero-G{\'o}mez}, Merc{\`e} and {Royer}, Fr{\'e}d{\'e}ric and {Siebert}, Arnaud and {Seabroke}, George M. and {Som}, Debopam and {Terrett}, David and {Thomas}, Guillaume and {Wesson}, Roger and {Worley}, C. Clare and {Alfaro}, Emilio J. and {Prieto}, Carlos Allende and {Alonso-Santiago}, Javier and {Amos}, Nicholas J. and {Ashley}, Richard P. and {Balaguer-N{\'u} nez}, Lola and {Balbinot}, Eduardo and {Bellazzini}, Michele and {Benn}, Chris R. and {Berlanas}, Sara R. and {Bernard}, Edouard J. and {Best}, Philip and {Bettoni}, Daniela and {Bianco}, Andrea and {Bishop}, Georgia and {Blomqvist}, Michael and {Boeche}, Corrado and {Bolzonella}, Micol and {Bonoli}, Silvia and {Bosma}, Albert and {Britavskiy}, Nikolay and {Busarello}, Gianni and {Caffau}, Elisabetta and {Cantat-Gaudin}, Tristan and {Castro-Ginard}, Alfred and {Couto}, Guilherme and {Carbajo-Hijarrubia}, Juan and {Carter}, David and {Casamiquela}, Laia and {Conrado}, Ana M. and {Corcho-Caballero}, Pablo and {Costantin}, Luca and {Deason}, Alis and {de Burgos}, Abel and {De Grandi}, Sabrina and {Di Matteo}, Paola and {Dom{\'\i}nguez-G{\'o}mez}, Jes{\'u}s and {Dorda}, Ricardo and {Drake}, Alyssa and {Dutta}, Rajeshwari and {Erkal}, Denis and {Feltzing}, Sofia and {Ferr{\'e}-Mateu}, Anna and {Feuillet}, Diane and {Figueras}, Francesca and {Fossati}, Matteo and {Franciosini}, Elena and {Frasca}, Antonio and {Fumagalli}, Michele and {Gallazzi}, Anna and {Garc{\'\i}a-Benito}, Rub{\'e}n and {Fusillo}, Nicola Gentile and {Gebran}, Marwan and {Gilbert}, James and {Gledhill}, T.~M. and {Gonz{\'a}lez Delgado}, Rosa M. and {Greimel}, Robert and {Guarcello}, Mario Giuseppe and {Guerra}, Jose and {Gullieuszik}, Marco and {Haines}, Christopher P. and {Hardcastle}, Martin J. and {Harris}, Amy and {Haywood}, Misha and {Helmi}, Amina and {Hernandez}, Nauzet and {Herrero}, Artemio and {Hughes}, Sarah and {Irsic}, Vid and {Jablonka}, Pascale and {Jarvis}, Matt J. and {Jordi}, Carme and {Kondapally}, Rohit and {Kordopatis}, Georges and {Krogager}, Jens-Kristian and {La Barbera}, Francesco and {Lam}, Man I. and {Larsen}, S{\o}ren S. and {Lemasle}, Bertrand and {Lewis}, Ian J. and {Lhom{\'e}}, Emilie and {Lind}, Karin and {Lodi}, Marcello and {Longobardi}, Alessia and {Lonoce}, Ilaria and {Magrini}, Laura and {Ma{\'\i}z Apell{\'a}niz}, Jes{\'u}s and {Marchal}, Olivier and {Marco}, Amparo and {Martin}, Nicolas F. and {Matsuno}, Tadafumi and {Maurogordato}, Sophie and {Merluzzi}, Paola and {Miralda-Escud{\'e}}, Jordi and {Molinari}, Emilio and {Monari}, Giacomo and {Morelli}, Lorenzo and {Mottram}, Christopher J. and {Naylor}, Tim and {Negueruela}, Ignacio and {Onorbe}, Jose and {Pancino}, Elena and {Peirani}, S{\'e}bastien and {Peletier}, Reynier F. and {Pozzetti}, Lucia and {Rainer}, Monica and {Ramos}, Pau and {Read}, Shaun C. and {Rossi}, Elena Maria and {R{\"o}ttgering}, Huub J.~A. and {Rubi{\~n}o-Mart{\'\i}n}, Jose Alberto and {Sabater Montes}, Jose and {San Juan}, Jos{\'e} and {Sanna}, Nicoletta and {Schallig}, Ellen and {Schiavon}, Ricardo P. and {Schultheis}, Mathias and {Serra}, Paolo and {Shimwell}, Timothy W. and {Sim{\'o}n-D{\'\i}az}, Sergio and {Smith}, Russell J. and {Sordo}, Rosanna and {Sorini}, Daniele and {Soubiran}, Caroline and {Starkenburg}, Else and {Steele}, Iain A. and {Stott}, John and {Stuik}, Remko and {Tolstoy}, Eline and {Tortora}, Crescenzo and {Tsantaki}, Maria and {Van der Swaelmen}, Mathieu and {van Weeren}, Reinout J. and {Vergani}, Daniela and {Verheijen}, Marc A.~W. and {Verro}, Kristiina and {Vink}, Jorick S. and {Vioque}, Miguel and {Walcher}, C. Jakob and {Walton}, Nicholas A. and {Wegg}, Christopher and {Weijmans}, Anne-Marie and {Williams}, Wendy L. and {Wilson}, Andrew J. and {Wright}, Nicholas J. and {Xylakis-Dornbusch}, Theodora and {Youakim}, Kris and {Zibetti}, Stefano and {Zurita}, Cristina},
	journal = {\mnras},
	month = mar,
	title = {{The wide-field, multiplexed, spectroscopic facility WEAVE: Survey design, overview, and simulated implementation}},
	year = 2023}

@article{Iovino+2023,
	author = {{Iovino}, A. and {Poggianti}, B.~M. and {Mercurio}, A. and {Longhetti}, M. and {Bolzonella}, M. and {Busarello}, G. and {Gullieuszik}, M. and {La Barbera}, F. and {Merluzzi}, P. and {Morelli}, L. and {Tortora}, C. and {Vergani}, D. and {Zibetti}, S. and {Haines}, C.~P. and {Costantin}, L. and {Ditrani}, F.~R. and {Pozzetti}, L. and {Angthopo}, J. and {Balcells}, M. and {Bardelli}, S. and {Benn}, C.~R. and {Bianconi}, M. and {Cassar{\`a}}, L.~P. and {Corsini}, E.~M. and {Cucciati}, O. and {Dalton}, G. and {Ferr{\'e}-Mateu}, A. and {Fossati}, M. and {Gallazzi}, A. and {Garc{\'\i}a-Benito}, R. and {Granett}, B. and {Gonz{\'a}lez Delgado}, R.~M. and {Ikhsanova}, A. and {Iodice}, E. and {Jin}, S. and {Knapen}, J.~H. and {McGee}, S. and {Moretti}, A. and {Murphy}, D.~N.~A. and {Peralta de Arriba}, L. and {Pizzella}, A. and {S{\'a}nchez-Bl{\'a}zquez}, P. and {Spiniello}, C. and {Talia}, M. and {Trager}, S.~C. and {Vazdekis}, A. and {Vulcani}, B. and {Zucca}, E.},
	journal = {\aap},
	month = apr,
	pages = {A87},
	title = {{WEAVE-StePS: A stellar population survey using WEAVE at WHT}},
	volume = {672},
	year = 2023}

@article{4MOST-StePS,
	author = {{Iovino}, A. and {Mercurio}, A. and {Gallazzi}, A.~R. and {La Barbera}, F. and {Longhetti}, M. and {Tortora}, C. and {Zibetti}, S. and {Belfiore}, F. and {Bianconi}, M. and {Busarello}, G. and {Corsini}, E.~M. and {Costantin}, L. and {De Lucia}, G. and {De Propris}, R. and {D'Eugenio}, F. and {Fontanot}, F. and {Garc{\'\i}a-Benito}, R. and {Hirschmann}, M. and {Haines}, C. and {Mannucci}, F. and {McGee}, S. and {Merluzzi}, P. and {Morelli}, L. and {Moretti}, A. and {Pasquali}, A. and {Poggianti}, B. and {Pozzetti}, L. and {Rodighiero}, G. and {S{\'a}nchez-Bl{\'a}zquez}, P. and {van der Wel}, A. and {Vazdekis}, A. and {Vulcani}, B. and {Zanella}, A. and {Annunziatella}, M. and {Concas}, A. and {Cassar{\`a}}, L.~P. and {Cresci}, G. and {Curti}, M. and {de Lorenzo-C{\'a}ceres}, A. and {Mateu}, A.~F. and {Delgado}, R.~M.~G. and {Mancini}, C. and {Pacifici}, C. and {Perez-Montero}, E. and {Pizzella}, A. and {Perez-Gonzalez}, P.~G. and {Trager}, S.~C. and {Vergani}, D.},
	journal = {The Messenger},
	month = mar,
	pages = {22-24},
	title = {{Stellar Population Survey Using 4MOST (4MOST-StePS)}},
	volume = {190},
	year = 2023}

@article{4MOST-WAVES,
	author = {{Driver}, S.~P. and {Liske}, J. and {Davies}, L.~J.~M. and {Robotham}, A.~S.~G. and {Baldry}, I.~K. and {Brown}, M.~J.~I. and {Cluver}, M. and {Kuijken}, K. and {Loveday}, J. and {McMahon}, R. and et al.},
	journal = {The Messenger},
	month = mar,
	pages = {46-49},
	title = {{4MOST Consortium Survey 7: Wide-Area VISTA Extragalactic Survey (WAVES)}},
	volume = {175},
	year = 2019}

@article{WST-whitepaper,
	author = {{Mainieri}, Vincenzo and {Anderson}, Richard I. and {Brinchmann}, Jarle and {Cimatti}, Andrea and {Ellis}, Richard S. and {Hill}, Vanessa and {Kneib}, Jean-Paul and {McLeod}, Anna F. and {Opitom}, Cyrielle and {Roth}, Martin M. and et al.},
	journal = {arXiv e-prints},
	month = mar,
	pages = {arXiv:2403.05398},
	title = {{The Wide-field Spectroscopic Telescope (WST) Science White Paper}},
	year = 2024}

@article{Panter+2008,
	author = {{Panter}, Benjamin and {Jimenez}, Raul and {Heavens}, Alan F. and {Charlot}, Stephane},
	journal = {\mnras},
	month = dec,
	number = {3},
	pages = {1117-1126},
	title = {{The cosmic evolution of metallicity from the SDSS fossil record}},
	volume = {391},
	year = 2008}

@article{Trussler:2020aa,
	author = {Trussler, James and Maiolino, Roberto and Maraston, Claudia and Peng, Yingjie and Thomas, Daniel and Goddard, Daniel and Lian, Jianhui},
	journal = {\mnras},
	number = {4},
	pages = {5406 -- 5434},
	title = {{Both starvation and outflows drive galaxy quenching}},
	volume = {491},
	year = {2020}}

@article{strauss_etal02,
	author = {{Strauss}, M.~A. and others},
	journal = {\aj},
	month = sep,
	pages = {1810-1824},
	title = {{Spectroscopic Target Selection in the Sloan Digital Sky Survey: The Main Galaxy Sample}},
	volume = 124,
	year = 2002}

@ARTICLE{magris_2015,
       author = {{Magris C.}, Gladis and {Mateu P.}, Juan and {Mateu}, Cecilia and {Bruzual A.}, Gustavo and {Cabrera-Ziri}, Ivan and {Mej{\'\i}a-Narv{\'a}ez}, Alfredo},
        title = "{On the Recovery of Galaxy Properties from SED Fitting Solutions}",
      journal = {\pasp},
         year = 2015,
        month = jan,
       volume = {127},
       number = {947},
        pages = {16},
          doi = {10.1086/679742},
archivePrefix = {arXiv},
       eprint = {1411.7029},
 primaryClass = {astro-ph.GA},
       adsurl = {https://ui.adsabs.harvard.edu/abs/2015PASP..127...16M}
}

@article{parsec,
    author = {Bressan, Alessandro and Marigo, Paola and Girardi, Léo and Salasnich, Bernardo and Dal Cero, Claudia and Rubele, Stefano and Nanni, Ambra},
    title = {PARSEC: stellar tracks and isochrones with the PAdova and TRieste Stellar Evolution Code},
    journal = {\mnras},
    volume = {427},
    number = {1},
    pages = {127-145},
    year = {2012},
    month = {11},
    issn = {0035-8711},
    doi = {10.1111/j.1365-2966.2012.21948.x},
    url = {https://doi.org/10.1111/j.1365-2966.2012.21948.x},
    eprint = {https://academic.oup.com/mnras/article-pdf/427/1/127/18231042/427-1-127.pdf},
}

@ARTICLE{Leja2019,
       author = {{Leja}, Joel and {Johnson}, Benjamin D. and {Conroy}, Charlie and {van Dokkum}, Pieter and {Speagle}, Joshua S. and {Brammer}, Gabriel and {Momcheva}, Ivelina and {Skelton}, Rosalind and {Whitaker}, Katherine E. and {Franx}, Marijn and {Nelson}, Erica J.},
        title = "{An Older, More Quiescent Universe from Panchromatic SED Fitting of the 3D-HST Survey}",
      journal = {\apj},
         year = 2019,
        month = jun,
       volume = {877},
       number = {2},
          eid = {140},
        pages = {140},
          doi = {10.3847/1538-4357/ab1d5a},
archivePrefix = {arXiv},
       eprint = {1812.05608},
 primaryClass = {astro-ph.GA},
       adsurl = {https://ui.adsabs.harvard.edu/abs/2019ApJ...877..140L}
}

@ARTICLE{haldemann_2023,
       author = {{Haldemann}, Jonas and {Ksoll}, Victor and {Walter}, Daniel and {Alibert}, Yann and {Klessen}, Ralf S. and {Benz}, Willy and {Koethe}, Ullrich and {Ardizzone}, Lynton and {Rother}, Carsten},
        title = "{Exoplanet characterization using conditional invertible neural networks}",
      journal = {\aap},
         year = 2023,
        month = apr,
       volume = {672},
          eid = {A180},
        pages = {A180},
          doi = {10.1051/0004-6361/202243230},
archivePrefix = {arXiv},
       eprint = {2202.00027},
 primaryClass = {astro-ph.EP},
       adsurl = {https://ui.adsabs.harvard.edu/abs/2023A&A...672A.180H}
}

@ARTICLE{1984Burstein,
       author = {{Burstein}, D. and {Faber}, S.~M. and {Gaskell}, C.~M. and {Krumm}, N.},
        title = "{Old stellar populations. I. A spectroscopic comparison of galactic globular clusters, M 31 globular clusters, and elliptical galaxies.}",
      journal = {\apj},
         year = 1984,
        month = dec,
       volume = {287},
        pages = {586-609},
          doi = {10.1086/162718},
       adsurl = {https://ui.adsabs.harvard.edu/abs/1984ApJ...287..586B}
}

@ARTICLE{sandage1986,
       author = {{Sandage}, A.},
        title = "{Star formation rates, galaxy morphology and the Hubble sequence.}",
      journal = {\aap},
         year = 1986,
        month = jun,
       volume = {161},
        pages = {89-101},
       adsurl = {https://ui.adsabs.harvard.edu/abs/1986A&A...161...89S}
}

@ARTICLE{charlot2000,
       author = {{Charlot}, St{\'e}phane and {Fall}, S. Michael},
        title = "{A Simple Model for the Absorption of Starlight by Dust in Galaxies}",
      journal = {\apj},
         year = 2000,
        month = aug,
       volume = {539},
       number = {2},
        pages = {718-731},
          doi = {10.1086/309250},
archivePrefix = {arXiv},
       eprint = {astro-ph/0003128},
 primaryClass = {astro-ph},
       adsurl = {https://ui.adsabs.harvard.edu/abs/2000ApJ...539..718C}
}

@article{ csizi_2024,
	author = {{Csizi, B.} and {Tortorelli, L.} and {Siudek, M.} and {Grün, D.} and {Renard, P.} and {Tallada-Crespí, P.} and {Sánchez, E.} and {Miquel, R.} and {Padilla, C.} and {García-Bellido, J.} and {Gaztañaga, E.} and {Casas, R.} and {Serrano, S.} and {De Vicente, J.} and {Fernandez, E.} and {Eriksen, M.} and {Manzoni, G.} and {Baugh, C. M.} and {Carretero, J.} and {Castander, F. J.}},
	title = {The PAU Survey: Galaxy stellar population properties estimates with narrowband data},
	DOI= "10.1051/0004-6361/202449838",
	url= "https://doi.org/10.1051/0004-6361/202449838",
	journal = {\aap},
	year = 2024,
	volume = 689,
	pages = "A37",
}

@misc{simonyan2014,
      title={Deep Inside Convolutional Networks: Visualising Image Classification Models and Saliency Maps}, 
      author={Karen Simonyan and Andrea Vedaldi and Andrew Zisserman},
      year={2014},
      eprint={1312.6034},
      archivePrefix={arXiv},
      primaryClass={cs.CV},
      url={https://arxiv.org/abs/1312.6034}, 
}

@article{walter,
	author = {{Walter, Daniel} and {Ksoll, Victor F.} and {Klessen, Ralf S.} and {Boquien, Médéric} and {Wofford, Aida} and {Belfiore, Francesco} and {Dale, Daniel A.} and {Grasha, Kathryn} and {Thilker, David A.} and {Úbeda, Leonardo} and {Williams, Thomas G.}},
	title = {A normalizing flow approach for the inference of star cluster properties from unresolved broadband photometry - I. Comparison to spectral energy distribution fitting},
	DOI= "10.1051/0004-6361/202556710",
	url= "https://doi.org/10.1051/0004-6361/202556710",
	journal = {A\&A},
	year = 2026,
	volume = 706,
	pages = "A201",
}

@ARTICLE{eisert,
       author = {{Eisert}, Lukas and {Pillepich}, Annalisa and {Nelson}, Dylan and {Klessen}, Ralf S. and {Huertas-Company}, Marc and {Rodriguez-Gomez}, Vicente},
        title = "{ERGO-ML I: inferring the assembly histories of IllustrisTNG galaxies from integral observable properties via invertible neural networks}",
      journal = {\mnras},
         year = 2023,
        month = feb,
       volume = {519},
       number = {2},
        pages = {2199-2223},
          doi = {10.1093/mnras/stac3295},
archivePrefix = {arXiv},
       eprint = {2202.06967},
 primaryClass = {astro-ph.GA},
       adsurl = {https://ui.adsabs.harvard.edu/abs/2023MNRAS.519.2199E}
}

@ARTICLE{ksoll,
       author = {{Ksoll}, Victor F. and {Storm}, Nicholas and {Bergemann}, Maria and {Lee}, Katherine and {Klessen}, Ralf S. and {Albarrac{\'\i}n}, R. and {Guiglion}, Guillaume and {Tautvai{\v{s}}ien{\.{e}}}, Gra{\v{z}}ina},
        title = "{A method to derive self-consistent NLTE astrophysical parameters for four million high-resolution 4MOST stellar spectra in half a day with invertible neural networks}",
      journal = {\aap},
         year = 2026,
        month = apr,
       volume = {708},
          eid = {A118},
        pages = {A118},
          doi = {10.1051/0004-6361/202558595},
archivePrefix = {arXiv},
       eprint = {2602.18340},
 primaryClass = {astro-ph.SR},
       adsurl = {https://ui.adsabs.harvard.edu/abs/2026A&A...708A.118K}
}

@misc{rezende2016,
      title={Variational Inference with Normalizing Flows}, 
      author={Danilo Jimenez Rezende and Shakir Mohamed},
      year={2016},
      eprint={1505.05770},
      archivePrefix={arXiv},
      primaryClass={stat.ML},
      url={https://arxiv.org/abs/1505.05770}, 
}

@misc{ho2020,
      title={Denoising Diffusion Probabilistic Models}, 
      author={Jonathan Ho and Ajay Jain and Pieter Abbeel},
      year={2020},
      eprint={2006.11239},
      archivePrefix={arXiv},
      primaryClass={cs.LG},
      url={https://arxiv.org/abs/2006.11239}, 
}

@ARTICLE{scourfield2023,
       author = {{Scourfield}, M. and {Saintonge}, A. and {de Mijolla}, D. and {Viti}, S.},
        title = "{De-noising of galaxy optical spectra with autoencoders}",
      journal = {\mnras},
         year = 2023,
        month = dec,
       volume = {526},
       number = {2},
        pages = {3037-3050},
          doi = {10.1093/mnras/stad2709},
archivePrefix = {arXiv},
       eprint = {2309.02315},
 primaryClass = {astro-ph.GA},
       adsurl = {https://ui.adsabs.harvard.edu/abs/2023MNRAS.526.3037S}
}

@ARTICLE{popcosmos,
       author = {{Van den Bussche}, Benedict and {Deger}, Sinan and {Peiris}, Hiranya V. and {Thorp}, Stephen and {Mortlock}, Daniel J. and {Leistedt}, Boris and {Halder}, Anik and {Tudorache}, Madalina N. and {Jagwani}, Gurjeet},
        title = "{pop-cosmos: Disentangling galaxy properties from observables using data-driven approaches}",
      journal = {arXiv e-prints},
         year = 2026,
        month = jun,
          eid = {arXiv:2606.11308},
        pages = {arXiv:2606.11308},
          doi = {10.48550/arXiv.2606.11308},
archivePrefix = {arXiv},
       eprint = {2606.11308},
 primaryClass = {astro-ph.GA},
       adsurl = {https://ui.adsabs.harvard.edu/abs/2026arXiv260611308V}
}

@misc{iwasaki2023,
      title={Extracting an Informative Latent Representation of High-Dimensional Galaxy Spectra}, 
      author={Daiki Iwasaki and Suchetha Cooray and Tsutomu T. Takeuchi},
      year={2023},
      eprint={2311.17414},
      archivePrefix={arXiv},
      primaryClass={astro-ph.GA},
      url={https://arxiv.org/abs/2311.17414}, 
}

@ARTICLE{aion-1,
       author = {{Parker}, Liam and {Lanusse}, Francois and {Shen}, Jeff and {Liu}, Ollie and {Hehir}, Tom and {Sarra}, Leopoldo and {Meyer}, Lucas and {Bowles}, Micah and {Wagner-Carena}, Sebastian and {Qu}, Helen and {Golkar}, Siavash and {Bietti}, Alberto and {Bourfoune}, Hatim and {Casserau}, Nathan and {Cornette}, Pierre and {Hirashima}, Keiya and {Krawezik}, Geraud and {Ohana}, Ruben and {Lourie}, Nicholas and {McCabe}, Michael and {Morel}, Rudy and {Mukhopadhyay}, Payel and {Pettee}, Mariel and {Regaldo-Saint Blancard}, Bruno and {Cho}, Kyunghyun and {Cranmer}, Miles and {Ho}, Shirley},
        title = "{AION-1: Omnimodal Foundation Model for Astronomical Sciences}",
      journal = {arXiv e-prints},
         year = 2025,
        month = oct,
          eid = {arXiv:2510.17960},
        pages = {arXiv:2510.17960},
          doi = {10.48550/arXiv.2510.17960},
archivePrefix = {arXiv},
       eprint = {2510.17960},
 primaryClass = {astro-ph.IM},
       adsurl = {https://ui.adsabs.harvard.edu/abs/2025arXiv251017960P}
}

@ARTICLE{vanderwel,
       author = {{van der Wel}, Arjen and {Bezanson}, Rachel and {D'Eugenio}, Francesco and {Straatman}, Caroline and {Franx}, Marijn and {van Houdt}, Josha and {Maseda}, Michael V. and {Gallazzi}, Anna and {Wu}, Po-Feng and {Pacifici}, Camilla and {Barisic}, Ivana and {Brammer}, Gabriel B. and {Munoz-Mateos}, Juan Carlos and {Vervalcke}, Sarah and {Zibetti}, Stefano and {Sobral}, David and {de Graaff}, Anna and {Calhau}, Joao and {Kaushal}, Yasha and {Muzzin}, Adam and {Bell}, Eric F. and {van Dokkum}, Pieter G.},
        title = "{The Large Early Galaxy Astrophysics Census (LEGA-C) Data Release 3: 3000 High-quality Spectra of K$_{s}$-selected Galaxies at z > 0.6}",
      journal = {\apjs},
         year = 2021,
        month = oct,
       volume = {256},
       number = {2},
          eid = {44},
        pages = {44},
          doi = {10.3847/1538-4365/ac1356},
archivePrefix = {arXiv},
       eprint = {2108.00744},
 primaryClass = {astro-ph.GA},
       adsurl = {https://ui.adsabs.harvard.edu/abs/2021ApJS..256...44V}
}

@ARTICLE{audenaert,
       author = {{Audenaert}, Jeroen and {Muthukrishna}, Daniel and {Gregory}, Paul F. and {Hogg}, David W. and {Villar}, V. Ashley},
        title = "{Causal Foundation Models: Disentangling Physics from Instrument Properties}",
      journal = {arXiv e-prints},
         year = 2025,
        month = jul,
          eid = {arXiv:2507.05333},
        pages = {arXiv:2507.05333},
          doi = {10.48550/arXiv.2507.05333},
archivePrefix = {arXiv},
       eprint = {2507.05333},
 primaryClass = {stat.ML},
       adsurl = {https://ui.adsabs.harvard.edu/abs/2025arXiv250705333A}
}

\FloatBarrier
\begin{appendix}
\section{Composite stellar population spectral model library}\label{sec:app:mod_library}
\subsection{Star formation and chemical enrichment histories}

\begin{figure*}[tbp]
    \centering
    \includegraphics[width=0.98\textwidth]{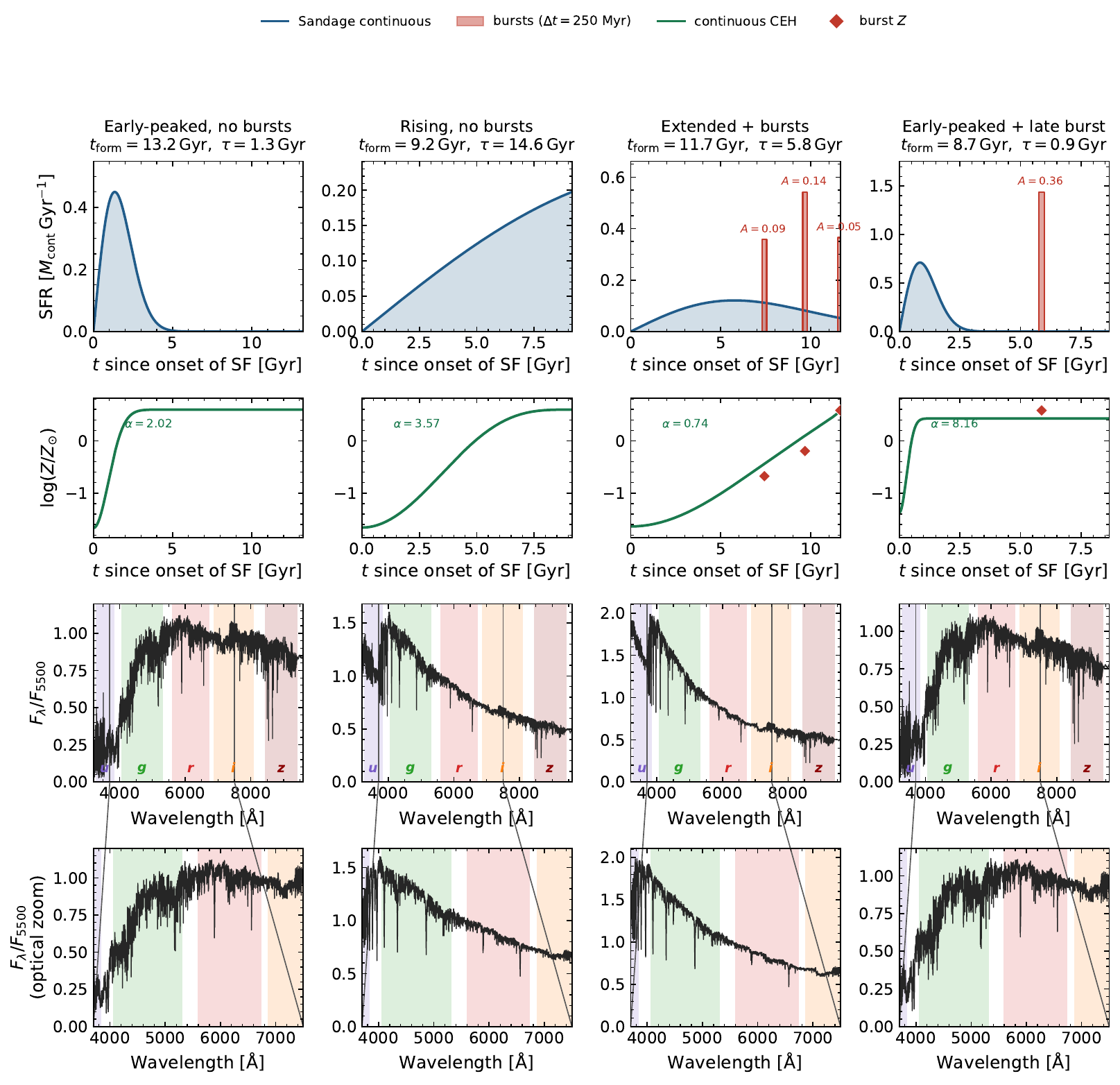}
    \caption{Representative star-formation histories, chemical-enrichment histories, and the corresponding library spectra.
First row: secular Sandage component (blue; $0 \le t \le t_{\mathrm{form}}$) plus stochastic bursts, shown as finite-width top-hats ($\Delta t = 250$~Myr; true bursts are Dirac deltas).
$A$ is the burst mass relative to the continuous mass.
Second row: metallicity of stars newly formed in the continuous component, $Z(t) = Z(f_M(<t))$, with burst metallicities as red diamonds.
Third row: CSP spectrum over the full SDSS $ugriz$ range, normalised at 5500~\AA; shaded bands mark the $ugriz$ FWHM windows. Fourth row: optical zoom of the same spectrum to 3700--7500~\AA\ (dashed box on the row above), the spectral domain processed by \glycinn. Time runs from the onset of star formation to $t_{\mathrm{form}}$ (the time of observation).}
    \label{fig:sfh_ceh}
\end{figure*}

Figure~\ref{fig:sfh_ceh} illustrates four representative realisations drawn from the training library's star-formation history (SFH) parametrisation, spanning the range of behaviours allowed by the model.

The star formation history (SFH) of each model is described by a two-component
parametrisation combining a smooth, secular evolution with stochastic bursts
of star formation. The continuous component follows the \cite{sandage1986}
functional form,
\begin{equation}
\mathrm{SFR}(t)=\frac{C\,t}{\tau^{2}}\,\exp\!\left(-\frac{t^{2}}{2\tau^{2}}\right),
\qquad 0\le t\le t_{\mathrm{form}},
\end{equation}
where $C$ normalises the continuous component to unit stellar mass, and the
linear prefactor in $t$ allows the shape to range continuously from
early-peaked, rapidly declining histories ($\tau \ll t_{\mathrm{form}}$) to slowly
rising ones ($\tau \gtrsim t_{\mathrm{form}}$), depending on the ratio between the
timescale $\tau$ and the total formation duration $t_{\mathrm{form}}$. Superimposed
on this continuous component, up to six stochastic bursts are added as narrow
episodes of enhanced star formation, each characterised by a look-back age
$t_{\mathrm{form}}-10^{\mathrm{LOGTBURST}}$ and a burst mass fraction $A_{\mathrm{burst}}$
relative to the continuous component.

The chemical enrichment history (CEH) associated with the continuous star
formation is derived directly from the fractional stellar mass formed at each
epoch,
\begin{equation}
f_{M}(<t)=\frac{\int_{0}^{t}\mathrm{SFR}_{\mathrm{cont}}(t')\,\mathrm{d}t'}
{\int_{0}^{t_{\mathrm{form}}}\mathrm{SFR}_{\mathrm{cont}}(t')\,\mathrm{d}t'},
\end{equation}
which is mapped onto a monotonically increasing metallicity track via
\begin{equation}
\log(Z/Z_{\odot})(t)=Z_{\mathrm{end}}-(Z_{\mathrm{end}}-Z_{0})\bigl(1-f_{M}(<t)\bigr)^{\alpha},
\end{equation}
where $Z_0$ and $Z_{\mathrm{end}}$ set the initial and final metallicities, and the
exponent $\alpha$ controls the enrichment rate as a function of formed mass
fraction. This formulation ensures that the metallicity increases
monotonically as stars form, consistent with the progressive chemical
enrichment of the interstellar medium, while allowing flexibility in the
enrichment efficiency through $\alpha$. Stochastic bursts, by contrast, are
each assigned an independent metallicity $Z_{\mathrm{burst}}$, decoupled from the
continuous enrichment track, reflecting the possibility that bursts are fed
by gas of different chemical composition (e.g.\ through accretion or mergers).

\subsection{Distribution of physical parameters and spectral diversity in the training set}
\label{distri_params}
The intrinsic multi-dimensional distribution of stellar population integral parameters for the 417,074 model stellar populations utilised in this work is presented in the corner plot of Fig.~\ref{fig:corner_plot}. The models are generated without any built-in correlations between the generative parameters \citep[][Appendix~A]{zibetti2017,mattolini+2025}. In fact, our library displays no significant correlation between age (\agelwr\ or, almost equivalently, \ageL), metallicity (\Zlwr), and dust attenuation ($A_g$), which can be considered primary parameters. Note that in the real Universe, galaxies exhibit significant correlations between these primary parameters, but since these are relations we aim to measure in order to understand galaxy evolution, it is essential that they are not built in ab initio within an SBI framework. On the other hand, correlations arise between other parameters because of fundamental astrophysical mechanisms. The correlations of $M/L$ with age (primarily), dust attenuation, and metallicity follow from the basic physical properties of stellar populations and dust absorption. The anti-correlation between age and relative SFH duration \dagen\ arises from the fact that, for a given SFH, increasing the duration reduces the overall mean or median age. This anti-correlation is inherited by the mild correlation between $M/L$ and \dagen.

\begin{figure*}[tbp]
    \centering
    \includegraphics[height=0.39\textheight]{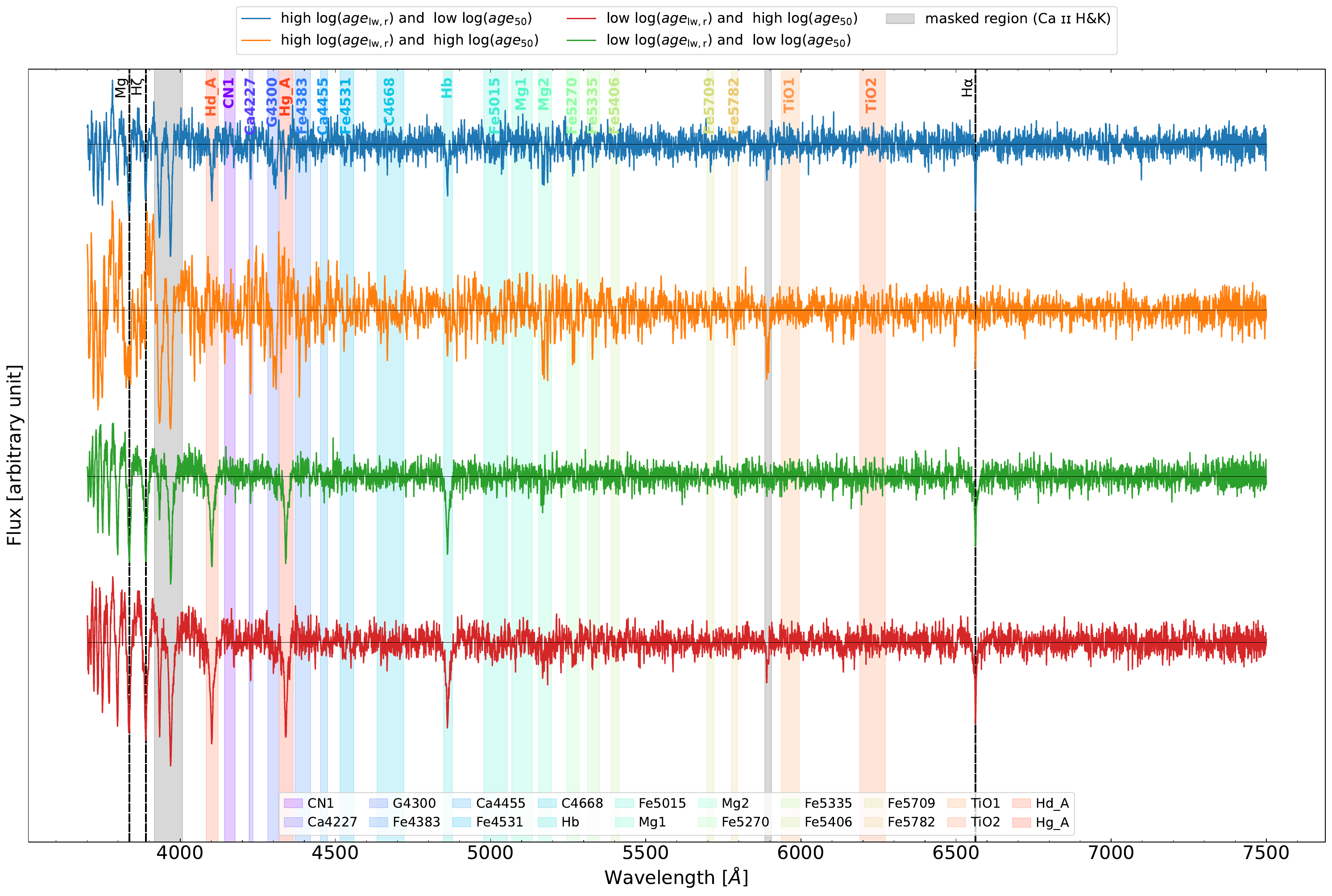}
    \caption{
        Four representative simulated galaxy spectra at S/N\,=\,20, illustrating spectral characteristics for extreme combinations of stellar light-weighted age and metallicity. The full range of these parameters is presented in Fig.~\ref{fig:corner_plot}.
    }
    \label{fig:extreme_spectra_sn20}
\end{figure*}

In order to illustrate the diversity of the spectral features across the physical parameter space, in Fig.~\ref{fig:extreme_spectra_sn20} we plot four spectra selected from the corners of the \agelwr--\Zlwr\ plane. The physical parameters of these selected galaxies are indicated by corresponding coloured crosses in Fig.~\ref{fig:corner_plot}. The spectra are continuum-normalised (as explained in Sect.~\ref{subsec:data_preproc}). The grey shaded ranges identify the regions of \CaHK\ and \NaD\ absorptions, which are not used as constraints (see Sect.~\ref{subsec:data_preproc} and Appendix~\ref{sec:app:saliency_map_CaNa}). The coloured shades indicate the central bands of standard absorption indices. Focusing on the most prominent Balmer and metal absorptions, we have a clear illustration of how age and metallicity impact on different spectral features.

\begin{figure*}[tbp]
    \sidecaption
    \includegraphics[height=0.39\textheight]{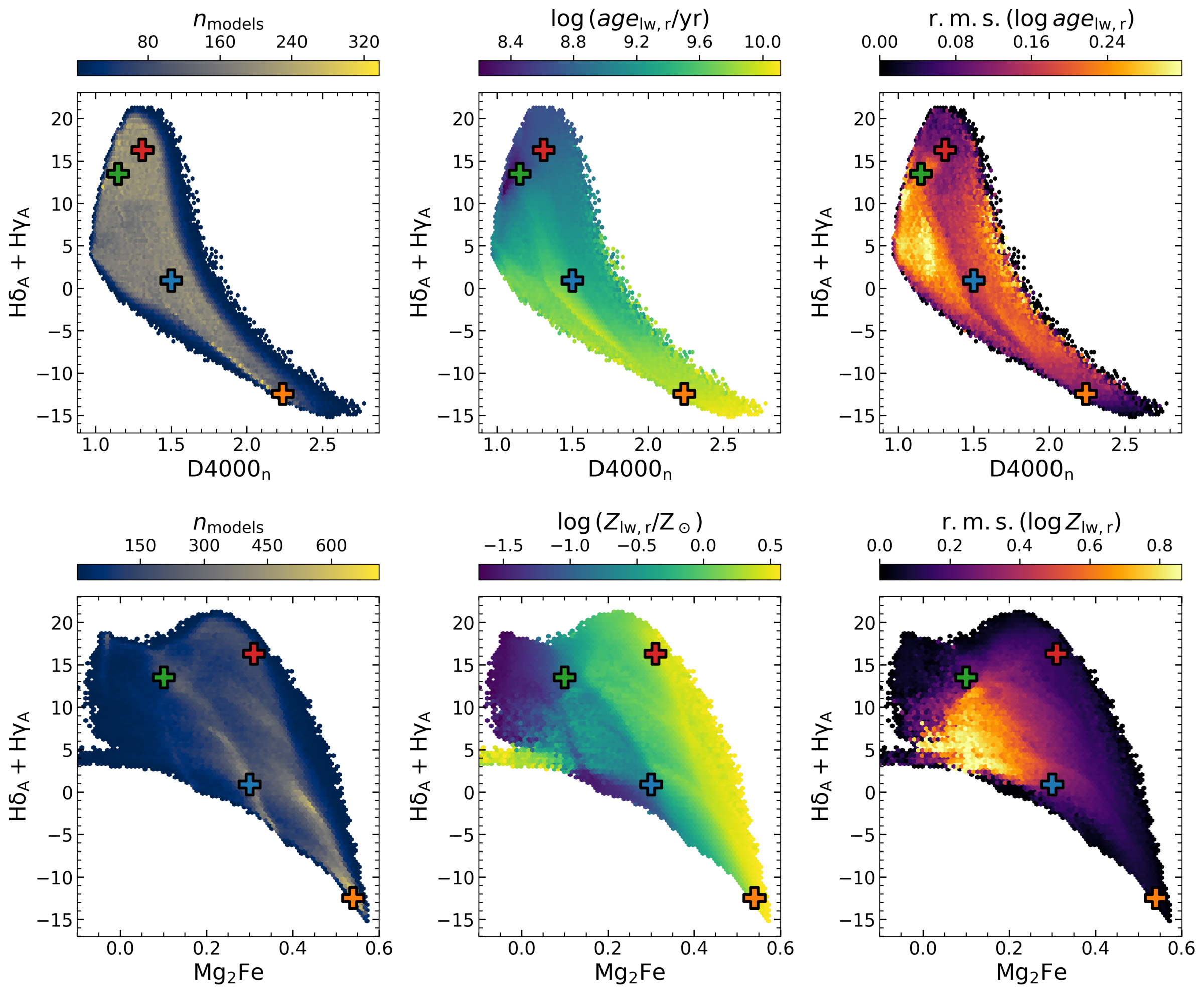}
    \caption{Simulated training data (label) distributions across the \HdHg--\Dfourthn\ (top row, illustrating the case of light-weighted age \agelwr) and \HdHg--\MgtwoFe\ planes (bottom row, illustrating the case of light-weighted metallicity \Zlwr). The three columns, from left to right, represent: the model number distribution showing global homogeneity of the training data; the median parameter values on the index planes; the r.m.s. scatter per bin illustrating the heterogeneity within bins. Coloured crosses mark the positions of the models from Fig.~\ref{fig:extreme_spectra_sn20} on the index plane.}
    \label{fig:idx_label}
\end{figure*}

Figure~\ref{fig:idx_label} illustrates the distribution of models in two widely used index-index diagnostic planes, \Dfourthn--\HdHg\ and \MgtwoFe--\HdHg, which are sensitive to stellar age and metallicity. By construction, the model number density (first column) is approximately uniform across the populated parameter space, ensuring broad coverage for training. The second column reveals the systematic trends of age and metallicity across these planes, which underlies their use as proxies for the underlying physical parameters. The third column highlights the substantial scatter in physical properties at fixed index pairs, particularly at young ages and low metallicities, reflecting significant parameter degeneracies. These degeneracies pose the greatest challenge for physical parameter inference, both in classical Bayesian approaches and for \glycinn.

\FloatBarrier
\onecolumn
\begin{multicols}{2}
\section{\glycinn\ performance across index planes for different S/N}
\label{sec:app:idxplanes_rms_SN}
\label{sec:app:idx}
\begin{figure}[!hp]
    \centering
    \includegraphics[width=0.90\textwidth]{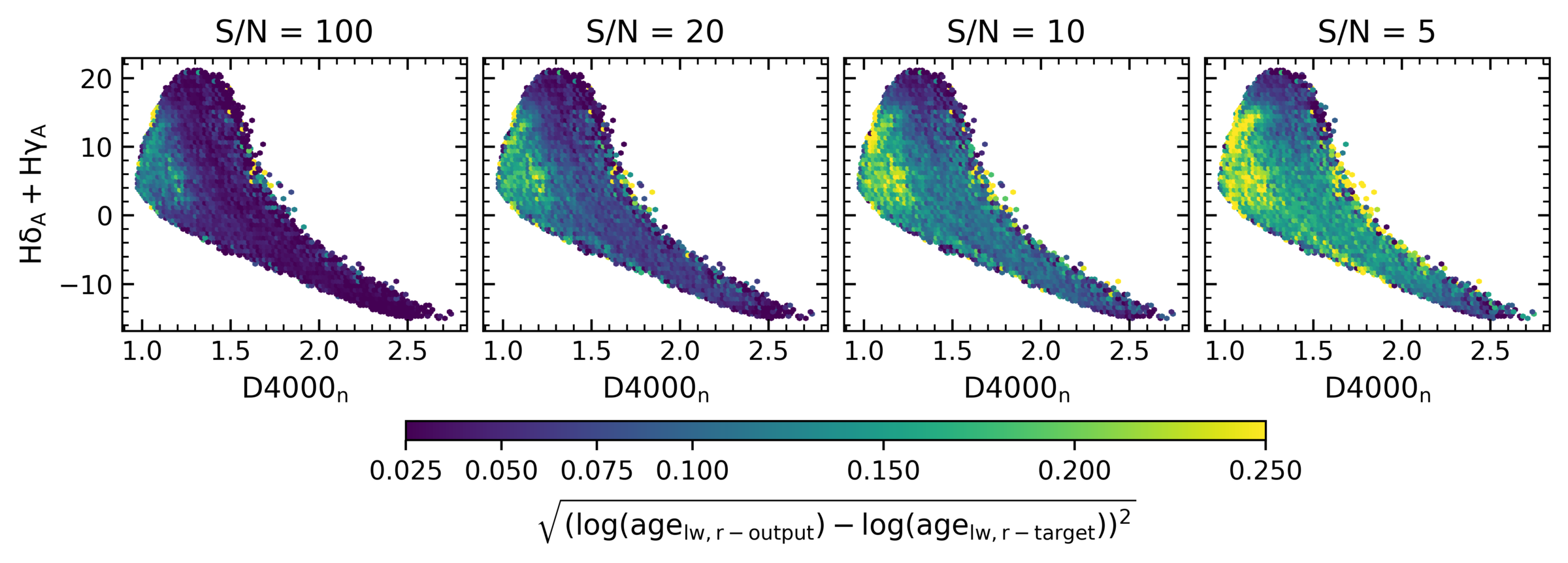}
    \caption{
        Total a-posteriori \glycinn\ errors on the light-weighted age \agelwr\ (in dex) bin-averaged across the \HdHg--\Dfourthn\ plane for S/N\,=\,5, 10, 20, and 100 (one per panel).
    }
    \label{fig:idx_age_snr}
\end{figure}

\begin{figure}[!hp]
    \centering
    \includegraphics[width=0.90\textwidth]{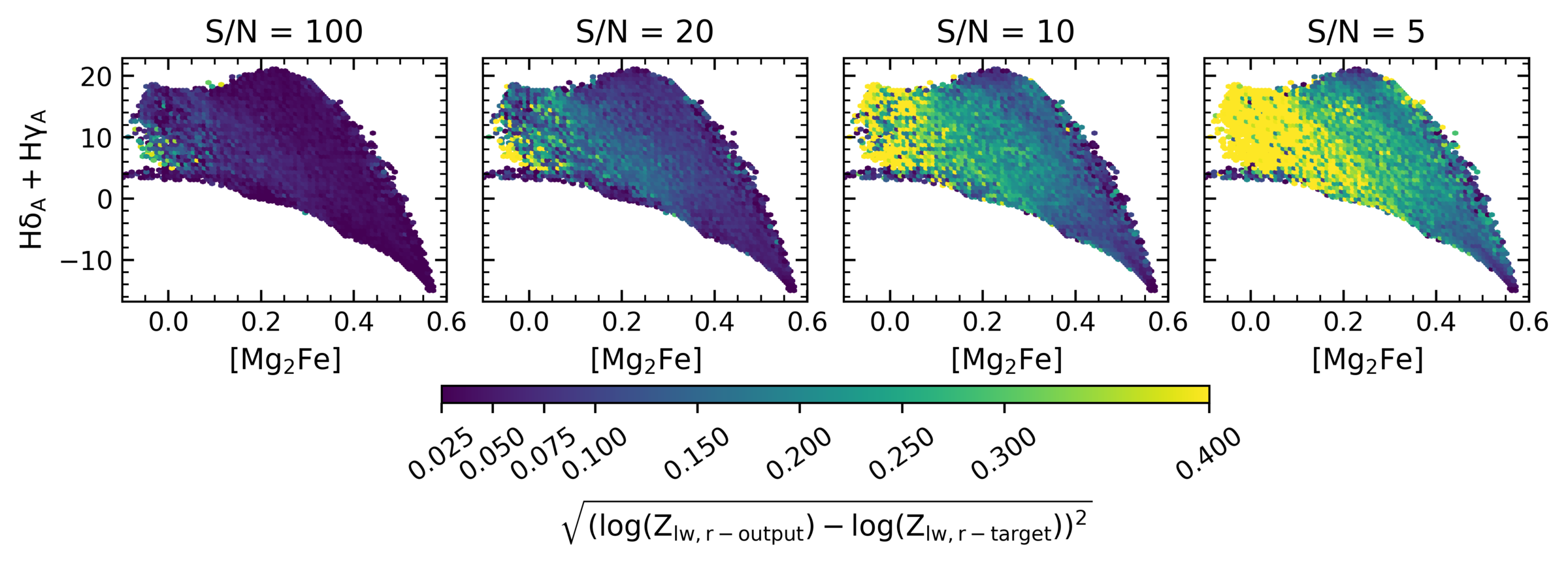}
    \caption{
        Total a-posteriori \glycinn\ errors on the light-weighted metallicity \Zlwr\ (in dex) bin-averaged across the \HdHg--\MgtwoFe\ plane for S/N\,=\,5, 10, 20, and 100 (one per panel).
    }
    \label{fig:idx_z_snr}
\end{figure}

This section complements Sect.~\ref{sec:results_perf_idxplanes} by showing the median errors on \agelwr\ (Fig.~\ref{fig:idx_age_snr}) and \Zlwr\ (Fig.~\ref{fig:idx_z_snr}) as a function of position in the corresponding diagnostic planes, \HdHg--\Dfourthn\ and \HdHg--\MgtwoFe, for three S/N values beyond the fiducial S/N\,=\,20 shown in Fig.~\ref{fig:indices_diagram}. The errors are defined a posteriori as $\epsilon_X \equiv \sqrt{\left\langle\left(X_\mathrm{output}-X_\mathrm{target}\right)^2\right\rangle}$. The improvement in inference performance with increasing S/N is clear and consistent across both index planes, with the spatial error patterns being preserved across S/N regimes.
\end{multicols}

\FloatBarrier
\begin{multicols}{2}
\section{Inferring the star formation history from mass fraction ages}
\label{app:age}

In an extended version of \glycinn, we explore the feasibility of inferring
additional information about the age distribution of composite stellar
populations, i.e.\ a more detailed characterisation of the SFH. To this
end, we define a set of parameters $\mathit{age}_f$ as the look-back time by
which a fraction $f$ of the total stellar mass had already formed, and focus
on $f = 10\%, 25\%, 50\%, 75\%$, and $90\%$.

In a first experiment, we designed the cINN architecture to simultaneously
infer these $\mathit{age}_f$ values alongside the standard parameters
presented in the main text. This proved to be an excessive number of
parameters for a single inference task, and training failed to converge
reliably. We therefore restricted the network to inferring the
$\mathit{age}_f$ parameters alone, following the same training procedure
described in the main text for the standard parameter set.

The results of this dedicated task are generally very good. At S/N\,=\,20,
we report an accuracy of 0.22~dex for both \ageX\ and \ageXC, while
\ageXXV\ and \ageLXXV\ reach 0.21 and 0.18~dex, respectively. At
S/N\,=\,100, all accuracies fall in the range 0.15~dex (\ageLXXV) to
0.19~dex (\ageXC). At S/N\,=\,5, they span from 0.24~dex (\ageLXXV)
to 0.29~dex (\ageXC). The improvement over the combined inference setup
likely reflects the removal of highly degenerate and poorly constrained
parameters such as \dagen, which probably perturbed the gradient descent
optimisation in the joint task.

The best-recovered parameters are \ageLXXV\ and \ageXC, followed by
\ageL, \ageXXV, and \ageX. This ranking is physically intuitive: early
$\mathit{age}_f$ values are intrinsically harder to constrain because the
oldest stellar populations are underluminous relative to more recently
formed ones, and because time resolution degrades at old look-back times
\citep{zibetti2024}.

The most telling diagnostic, however, is how inference quality degrades
with decreasing S/N. For \ageL\ and \ageLXXV,
the degradation is slow and contained, with $R^2$ values of 0.74 and 0.75
at S/N\,=\,5. For earlier mass fractions, performance drops more
substantially, reaching $R^2 = 0.61$ for \ageXXV\ and 0.57
for \ageX\ at the same S/N. Finally, we find that \dagen\
derived indirectly from pairs of inferred mass-weighted ages
(e.g.\ $\ageLXXV - \ageXXV$) is more accurate and
robust than its direct inference in the combined task, particularly at
low S/N.

\section{Saliency map analysis: S/N dependence and spectral masking}
\label{sec:sub_sec_saliency_snr5}

In this section we further investigate how S/N and the inclusion of prominent features---\CaHK\ and \NaD, which are masked in the standard network---affect the saliency assigned by the network to spectral and photometric inputs, and demonstrate how the network is able to adapt its feature extraction strategy.

\subsection{Impact of noise level}
\begin{figure}[!hp]
    \centering
    \includegraphics[width=0.74\textwidth]{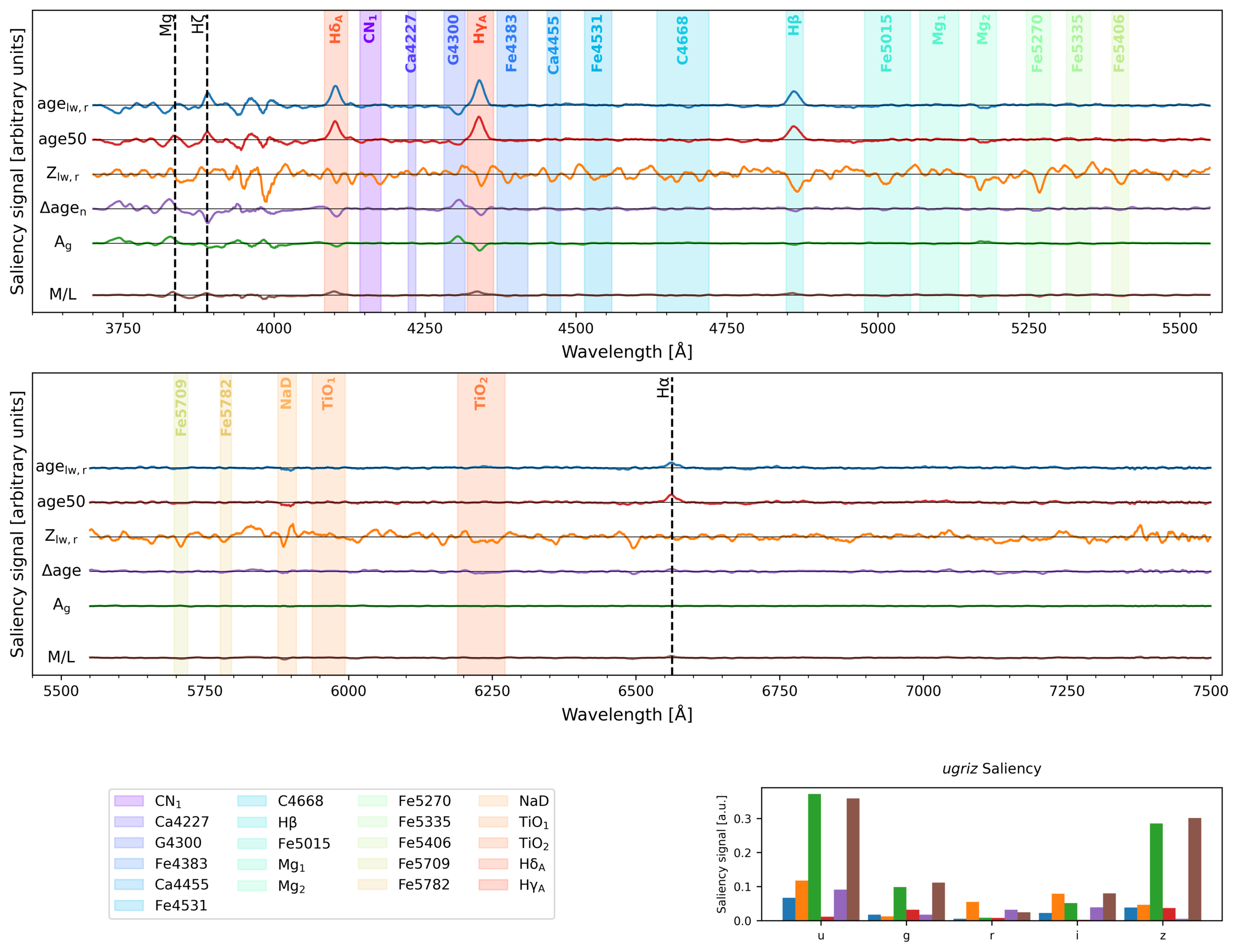}
    \caption{
        Interpretability analysis of \glycinn's inference process via
        saliency maps (similar to Fig.~\ref{fig:saliency_map}), for S/N\,=\,5. The top and middle panels show the saliency of individual
        spectral pixels for the inference of each of the six SP parameters (coloured
        lines, see legend), with shaded vertical regions highlighting the spectral
        windows of selected Lick indices. The bottom right panel shows the relative
        importance of the broadband photometric bands ($u$, $g$, $r$, $i$, $z$).
    }
    \label{fig:saliency_map_snr5}
\end{figure}

Figure~\ref{fig:saliency_map_snr5} shows the median saliency map for input data with S/N\,=\,5. Note that the S/N is varied for the spectral component only, while the errors for the photometric inputs are left unchanged to the standard values. Compared to Fig.~\ref{fig:saliency_map}, the spectral saliency map is significantly trimmed, with only a few prominent spikes persisting for the age parameters, corresponding to the hydrogen Balmer lines H$\alpha$, H$\beta$, H$\gamma$, and H$\delta$. On the other hand, the saliency map for \Zlwr\ appears highly noisy, with no clearly defined features. This is consistent with Fig.~\ref{fig:sigma_wrt_snr}, which shows that the recovery of \Zlwr\ degrades rapidly with decreasing S/N. At low S/N, the saliency map reveals no distinct spectral features that can be leveraged to extract metallicity; instead, the neural network is influenced by noise across the entire spectrum, leading to poor inference performance. Furthermore, at S/N\,=\,5, the broadband photometry gains greater importance, with the $u$, $g$, $i$, and $z$ bands contributing more significantly to the determination of both ages and metallicities.

\subsection{Impact of the \CaHK\ and \NaD\ doublets}
\label{sec:app:saliency_map_CaNa}

\begin{figure}[!hp]
    \centering
    \includegraphics[width=0.74\textwidth]{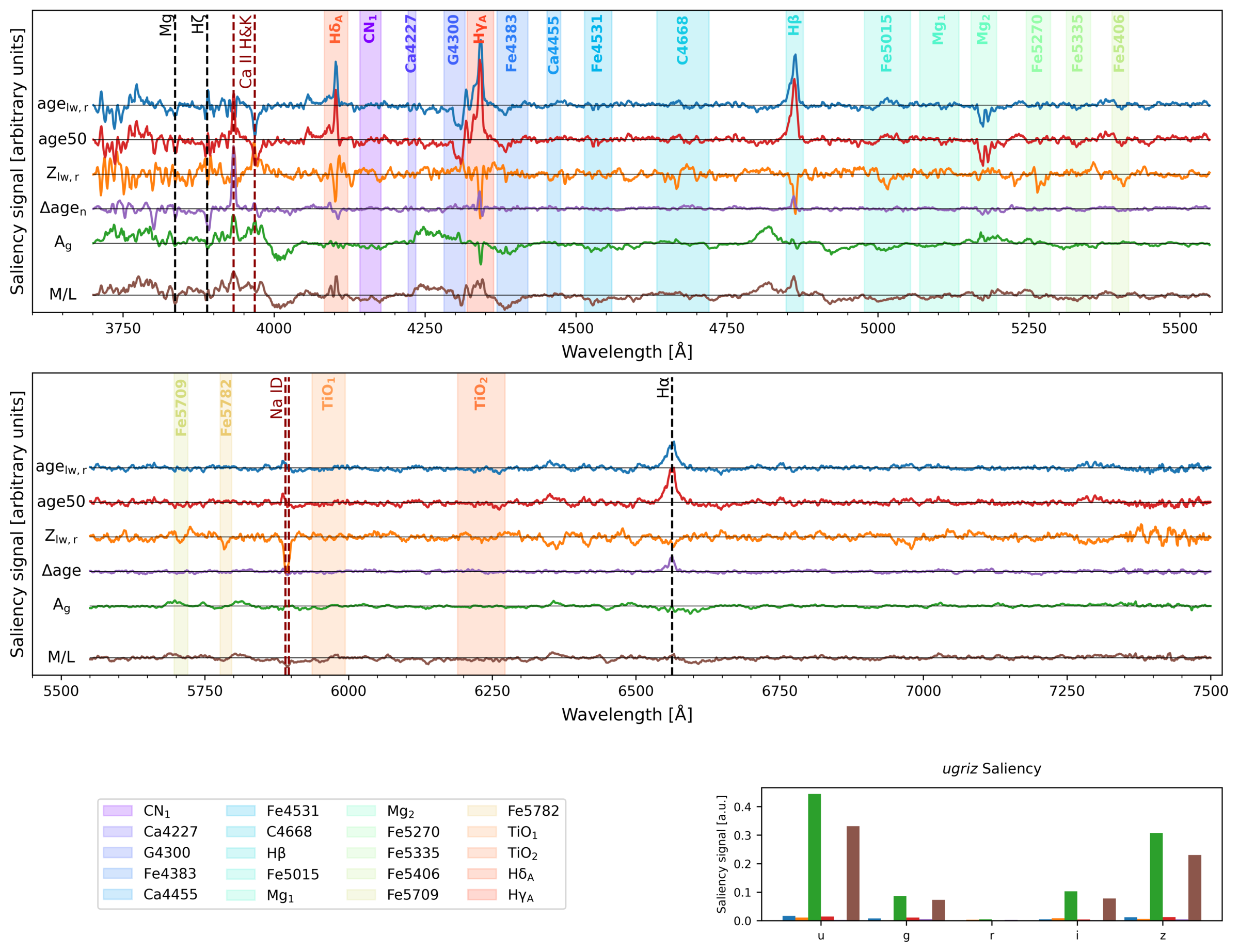}
    \caption{Same as Fig.~\ref{fig:saliency_map}, but for a version of \glycinn\
    trained without masking the \CaHK\ (3933, 3968~\AA) and \NaD\ (5890,
    5896~\AA) doublets, at S/N\,=\,50, with zero velocity dispersion. When included, both doublets
    acquire dominant saliency across all inferred age and metallicity parameters.}
    \label{fig:saliency_map_nomask}
\end{figure}

As explained in Sect.~\ref{subsec:data_preproc}, the spectral regions
corresponding to the \CaHK\ doublet (3933, 3968~\AA) and the \NaD\ doublet
(5890, 5896~\AA) were excluded from the \glycinn\ network despite their
prominence in the spectra (see also Fig.~\ref{fig:extreme_spectra_sn20}).
Here we demonstrate, through saliency maps (Sect.~\ref{subsec:saliency}),
that including these features would cause the inference of \glycinn\ to be
strongly driven by spectral regions that are uncertainly modelled.
Figure~\ref{fig:saliency_map_nomask} presents the saliency maps
obtained when the \CaHK\ and \NaD\ doublets are restored to the input
spectra. The \CaHK\ doublet emerges as a dominant feature for all derived
parameters---including $M/L$ and $A_g$, which appeared
spectrally insensitive in the fiducial configuration. Notably, for \ageL,
the \ion{Ca}{ii}~H line contributes positively to the age determination
while the K line contributes negatively. However, the reliability of
these inferences critically depends on the models accurately reproducing
the observations. This assumption cannot be made for \CaHK, given the
known limitations in stellar atmosphere modelling and possible significant
contamination by ISM absorption.

Similarly, the \NaD\ doublet ranks as the third most important feature for
\Zlwr, but its possibly heavy contamination by interstellar absorption renders it
unsuitable as a stellar population tracer. Beyond their individual
contributions, the inclusion of these doublets substantially redistributes
the saliency across other wavelengths: most notably, the importance of
H$\gamma$ increases dramatically for \agelwr, \ageL, and \Zlwr.
\end{multicols}

\FloatBarrier
\end{appendix}
\end{document}